\documentclass[a4paper]{article}
\pdfoutput=1
\usepackage{ae,aecompl}
\usepackage{jheppub} 
\usepackage{float}
\usepackage[T1]{fontenc}
\usepackage[none]{hyphenat}
\usepackage[italian,english]{babel}
\usepackage{hyperref}
\usepackage{changepage}
\usepackage{ifpdf}
\usepackage{subfigure}
\usepackage{amssymb}
\usepackage{upgreek}
\usepackage{amsfonts}
\usepackage{epsf}
\usepackage{rotating}
\usepackage{graphicx}
\usepackage{amsmath}
\usepackage{fancyhdr}
\usepackage{lineno}
\usepackage{dutchcal}
\usepackage{babel}
\usepackage{graphics}
\usepackage{pstricks}
\usepackage{color}
\usepackage{multirow}
\usepackage{slashed}
\usepackage{physics}
\usepackage{caption}
\usepackage{cancel}
\usepackage{array,booktabs, makecell}
\usepackage[toc,page]{appendix}
\usepackage{pifont}
\usepackage[section]{placeins}
\usepackage[compat=1.1.0]{tikz-feynman}
\usepackage{tikz}
\usepackage{tikz-feynman}
\tikzfeynmanset{compat=1.1.0}
\definecolor{pantoneCB}{rgb}{0.0588235, 0.298039, 0.505882}
\definecolor{citegreen}{rgb}{0.0, 0.5, 0.0}
\definecolor{refblue}{rgb}{0.0, 0.2, 0.7}
\hypersetup{bookmarks=true,unicode=true,pdftoolbar=true,pdfmenubar=true,
	pdffitwindow=false,
	pdfnewwindow=true,colorlinks=true,allcolors=pantoneCB, pagebackref=true,
	citecolor=citegreen, linkcolor=refblue}
\newcommand{\lsim}{\mathrel{\mathop{\kern 0pt \rlap
			{\raise.2ex\hbox{$<$}}}
		\lower.9ex\hbox{\kern-.190em $\sim$}}}
\newcommand{\gsim}{\mathrel{\mathop{\kern 0pt \rlap
			{\raise.2ex\hbox{$>$}}}
		\lower.9ex\hbox{\kern-.190em $\sim$}}}

\newcolumntype{P}[1]{>{\centering\arraybackslash}p{#1}}
\newcolumntype{M}[1]{>{\centering\arraybackslash}m{#1}}

\title{\textbf{Revisiting Inert Doublet in the Light of Dark Matter, Collider and Gravitational Waves}}
\preprint{IITH-PH-0003/26}
\author[a]{Priyotosh Bandyopadhyay,}
\author[b]{Disha Ghosh}

\affiliation[a, b]{Indian Institute of Technology Hyderabad, Kandi,  Sangareddy-502285, Telangana, India}

\emailAdd{bpriyo@phy.iith.ac.in}
\emailAdd{ph25resch11003@iith.ac.in}

\abstract{The inert $SU(2)$ doublet extension of the Standard Model is a popular scenario that can provide a dark matter candidate, help stabilise the electroweak vacuum and allow a first-order phase transition (FOPT). However, theoretical bounds such as perturbative unitarity and vacuum stability, together with collider and dark matter constraints, limit the Higgs quartic couplings, which need to be large enough for a strong FOPT. In particular, the latest results of the direct detection experiment LZ rule out a large dark matter-Higgs portal coupling, which makes a strong FOPT unfavourable in most minimal Higgs extensions. In this work, we show that the inert doublet has several portal couplings, so the effective dark matter-Higgs coupling can remain small enough to satisfy LZ while the other couplings still drive a strong FOPT. We carry out a detailed analysis that includes electroweak precision data, the Higgs to diphoton rate, other collider bounds, and direct and indirect dark matter searches. A global $\chi^2$ fit then identifies the allowed parameter points. We find that only a sub-dominant dark matter component is consistent with a strong FOPT, and we calculate the gravitational wave signals for the corresponding benchmark points. A strong FOPT requires large portal couplings of the heavier inert scalars, a small dark-sector self-coupling and a large mass splitting among the inert scalars. Additionally, we find that the nuclear recoil event recently reported by LZ is inconsistent with a strong FOPT in this model.}

\begin{document}
	
	\maketitle
	
	
	\section{Introduction}\label{Intro}
	
	Discovery of the Higgs boson at around $125$ GeV was the last key stone of the Standard Model (SM) and confirmed the mechanism of electroweak symmetry breaking (EWSB) \cite{CMS:2012qbp,ATLAS:2012yve}. While a single scalar doublet is sufficient for EWSB, whether additional scalars exist is still an open question. Despite the huge success of SM, there are plenty of issues where SM fails to provide explanations like existence of dark matter (DM), stability of electroweak vacuum, neutrino mass, first order phase transitions (FOPT), matter-antimatter asymmetry etc. With a $125$ GeV Higgs boson the phase transition in SM is always a smooth crossover. The two-Higgs doublet model (2HDM) \cite{Gunion:2002zf, Eriksson:2009ws} in general invokes additional $SU(2)$ doublet with same hypercharge ($Y=1$), is one minimal but non-trivial extension of SM. Though there are different versions of 2HDM which are popular in their own rights, however, the inert Higgs doublet model (IDM) with an additional $Z_2$-odd symmetry naturally provides a dark matter candidate. In this work this role is played by the CP even neutral scalar $H^0$. In general two-Higgs doublet model, the coupling of the second doublet to quarks induce flavour changing effects and the charged scalar contributes at one loop to the radiative $\bar B\to X_s\gamma$ \cite{Branco:2011iw,Misiak:2017bgg}. But in the IDM, the $\mathbb{Z}_2$ symmetry removes all such couplings and there are no tree level flavour changing neutral currents. Since the inert scalars are produced at the LHC only through electroweak processes, light inert spectra remain only weakly constrained by collider searches \cite{Lundstrom:2008ai,Belyaev:2016lok,Dercks:2018wch}. Additionally, the inert doublet can keep the electroweak vacuum stable at the quantum level~\cite{Jangid:2020qgo,Bandyopadhyay:2020djh}, and with an under-abundant dark matter component it can lead to a FOPT that produces a stochastic gravitational wave (GW) background~\cite{Benincasa:2022elt,Blinov:2015vma}. However, these studies did not include the latest collider constraints, in particular the Higgs to di-photon measurement by ATLAS~\cite{ATLAS:2022tnm}, or the recent direct detection results from LUX-ZEPLIN (LZ) \cite{LZ:2025DM}. Thus, the inert doublet is one of the minimal extensions of the SM that is well motivated from both cosmology and collider physics, and it needs to be revisited in the light of these new data. The predictions of this model for dark matter, Higgs physics, electroweak precision data and collider searches are closely linked and each of these has been studied separately in detail \cite{Lundstrom:2008ai,Arhrib:2013ela,Swiezewska:2012eh,Goudelis:2013uca,Ilnicka:2015jba,Belyaev:2016lok,Kalinowski:2018ylg,Dercks:2018wch,Ghosh:2025dcv,Jangid:2020qgo}.

	However, a comprehensive analysis allowing IDM portal couplings to be as large as possible but satisfying the main direct dark matter bound of LUX-ZEPLIN \cite{LZ:2025DM} along with other collider bounds and precision measurements was still due. Most minimal inert extensions of the SM, especially those with a single dark matter--Higgs portal coupling, are ruled out as a source of a FOPT with dark matter making up the full relic abundance. For the inert singlet \cite{Beniwal:2017eik}, this follows from direct detection at LUX-ZEPLIN (LZ)~\cite{LZ:2025DM}, while the inert triplet is also constrained by the Higgs to diphoton measurement at ATLAS~\cite{ATLAS:2022tnm,Bandyopadhyay:2021ipw,Bandyopadhyay:2025jlg}. In contrast, the IDM has several Higgs portal couplings, $\lambda_3$, $\lambda_4$ and $\lambda_5$, which gives more freedom to achieve a FOPT. A single portal coupling can drive the transition, or several can share the load. As a result, the effective dark matter-Higgs coupling $\lambda_L = \lambda_3+\lambda_4+2\lambda_5$ can remain small enough to satisfy the recent LZ bound~\cite{LZ:2025DM}, because the individual portal couplings can partly cancel each other. Such a cancellation is not possible in the inert singlet or inert triplet extensions.

	At finite temperature the inert scalars add a large cubic term to the effective potential which increases the barrier between the symmetric and the broken phase, giving a strong electroweak phase transition \cite{Chowdhury:2011ga,Borah:2012pu,Gil:2012ya,Blinov:2015vma,Benincasa:2022elt}. But, strong  FOPT demands large portal couplings and large mass splitting which makes $H^0$ (DM) annihilate very efficiently in the early Universe. So the relic abundance usually ends up way below the observed value 	$\Omega_{\rm DM}h^2=0.120\pm0.001$~\cite{Planck:2018vyg}. It is observed in this works that only in the region below Higgs resonance ($m_{H^0}\simeq m_h/2$) a strong FOPT point can give correct relic abundance as well. But this tension disappears if we simply allow $H^0$ to be only part of the total DM and the rest made up of some other components.

	In this paper we have taken a fresh look at the IDM  as a source of a strong first order electroweak phase transition by revisiting the scenario as we apply all relevant current constraints from several experiments while allowing $H^0$ to be a subdominant DM component. We have scanned the masses of the scalars from $50$ GeV to multi-TeV scale and bring together several pieces of the analysis that are often treated separately. As a theoretical constraint we have considered stability and perturbative unitarity bounds. From the experimental side we have considered bounds from the electroweak precision data \cite{PDG2026}, the LEP-II searches \cite{Lundstrom:2008ai}, the invisible Higgs decay width \cite{ATLAS:2023tkt} and the Higgs to di-photon signal strength \cite{ATLAS:2022tnm}, etc. For each point we have studied the thermal history of the scalar potential using \texttt{PhaseTracer} \cite{Athron:2020sbe,PhaseTracer2}, computed the relic abundance and the direct and indirect detection rates using \texttt{micrOMEGAs 6.2.4} \cite{micrOMEGAs6}. These rates are then scaled with the relic fraction of $H^0$ and compared with the limits from LZ, H.E.S.S. and FermiLAT \cite{LZ:2025DM,HESS:2022ygk,Boddy:2024MADHATv2,McDaniel:2024FermiLAT}. For the bounds from LHC run-2 searches we have used \texttt{SModelS 3.2.1} \cite{Altakach:2024jwk} and \texttt{CheckMATE2} \cite{Drees:2013wra,Dercks:2016npn}. A particular attention is given to analyse the compressed spectra for which the charged scalar can be long-lived and searches for disappearing tracks and heavy stable charged particles become relevant. Consequently, all observables were taken for a global $\chi^2$ fit to see which parts of the parameter space are preferred by the data. Finally, we compute the GW signals from the strong transitions using \texttt{BubbleProfiler} \cite{Athron2019BubbleProfiler} for some selected benchmark points and compare it with the expected sensitivities of the future space based detectors.

	Finally, it has been observed that a strong FOPT needs large portal couplings and a small self coupling along with a large mass splitting among the inert scalars. In most of the regions $H^0$ makes up only a fraction of the DM. The full DM relic abundance can only be reached below the Higgs resonance region. As for Gravitational Waves signals, LISA \cite{LISA:2017pwj} can only see the most strongly supercooled transitions, which come with a very small DM fraction, whereas the transitions that are compatible with a sizeable relic abundance are within reach of next-generation detectors such as DECIGO and BBO \cite{Thrane:2013oya,Schmitz:2020syl}. A separate study of the region of the IDM that can explain the recent LZ high-recoil event at $E_R\simeq248$ keV \cite{LZ:2026axp} through inelastic scattering $H^0N\to A^0N$, which requires $m_{A^0}-m_{H^0}$ of a few hundred keV \cite{Wang:2026ytg} is done and we have found that it is not compatible with a strong electroweak phase transition.

	The rest of the paper is organized as follows. \autoref{model} introduces the model IDM along with the masses, and the stability, perturbative unitarity bounds. Then \autoref{STU} introduces the S,T and U parameter along with the experimental bound from PDG. After that \autoref{hgg} introduces the Higgs to di-photon constraint along with the LEP-II bound. \autoref{DM} explains the DM phenomenology of this model including our treatment of a sub-dominant dark matter component in the direct and indirect detection. In \autoref{FOPT} we have described how we computed electroweak phase transition for our parameter space. Then, in \autoref{Coli} the bounds from the LHC run-2 searches are considered. Finally in \autoref{results} we have discussed the combined result and the allowed parameter space and the global fit of out data. In this section we have also studies the resulting GW spectrum for our benchmark points \autoref{GWV}. We summarized our findings in \autoref{concl}.

	
	\section{The Model}\label{model}
	
	In this model, we have extended the Standard Model (SM) with an additional $SU(2)$ Inert Doublet \cite{Belyaev:2016lok,Blinov:2015vma} $\Phi_2$. An exact discrete $\mathbb{Z}_2$ symmetry is imposed, under which the scalar doublets transform as, 
	$
	\Phi_1 \longrightarrow \Phi_1,\quad
	\Phi_2 \longrightarrow -\Phi_2,
	$
	while all SM fields are even under this symmetry. The $\mathbb{Z}_2$ symmetry forbids Yukawa interactions involving the inert doublet and makes its dark sector field a viable charged neutral dark matter. The most general renormalizable potential is given by,
	
	\begin{equation}
	\begin{split}
	V &=  m_{11}^2\Phi_1^\dagger\Phi_1 + m_{22}^2\Phi_2^\dagger\Phi_2+\lambda_1(\Phi_1^\dagger\Phi_1)^2
	+\lambda_2(\Phi_2^\dagger\Phi_2)^2
	+\lambda_3(\Phi_1^\dagger\Phi_1)(\Phi_2^\dagger\Phi_2)\\
	&\quad+\lambda_4(\Phi_1^\dagger\Phi_2)(\Phi_2^\dagger\Phi_1)
	+\left\{\lambda_5(\Phi_1^\dagger\Phi_2)^2
	+{\rm h.c.}\right\}
	\end{split}
	\label{potential IDM}
	\end{equation}
	
	where,
	
	$$\Phi_1 = \left(
	\begin{array}{cc}
	\phi_{1}^{+}\\
	\phi_{1}^{0}
	\end{array}\right)
	\hspace{1 cm} 
	\Phi_2 = \left(
	\begin{array}{cc}
	\phi_{2}^{+}\\
	\phi_{2}^{0}
	\end{array}\right)$$
	
	and $m_{11}^2,m_{22}^2$ and $\lambda_{1,2,3,4,5}$ are real parameters. After Electroweak Symmetry Breaking (EWSB) only the SM field obtain VEV,
	
	\begin{equation*}
	\left\langle\Phi_1\right\rangle=\frac{1}{\sqrt2}\begin{pmatrix}0\\v\end{pmatrix},
	\qquad \left\langle\Phi_2\right\rangle=\begin{pmatrix}0\\0\end{pmatrix}
	\label{EWSB}
	\end{equation*}
	
	where,$v \simeq 246$ GeV. Expanding around the vacuum, 
	
	\begin{equation*}
	\Phi_1=\begin{pmatrix}G^\pm\\\dfrac{v+h+iG^0}{\sqrt2}\end{pmatrix},\qquad
	\Phi_2=\begin{pmatrix}H^\pm\\\dfrac{H^0+iA^0}{\sqrt2}\end{pmatrix}.
	\label{field_decomposition}
	\end{equation*}
	
	Out of the eight degrees of freedom three Goldstone Bosons ($G^\pm,G^0$) are absorbed by the $W^\pm$ and $Z$ bosons, respectively. The remaining five physical Higgs bosons are: two CP-even Higgses $h$, $H^0$, one CP-odd Higgs $A^0$ and one charged Higgs pair $H^\pm$, where $h$ is the SM Higgs boson.

	Using the minimization condition the mass parameter $m_{11}$ can be expressed as, 
	
	\begin{equation}
	m_{11}^2=-\lambda_1v^2.
	\end{equation}
	
	After EWSB, the masses of the scalar particles are given by,
	
	\begin{equation}
	m_h^2 =\, 2\lambda_1 v^2,
	\label{higgs mass}
	\end{equation}
	
	\begin{equation}
	m_{H^0}^2 =\, m_{22}^2 + \frac{v^2}{2}(\lambda_3+\lambda_4+2\lambda_5) = m_{22}^2 + \frac{v^2}{2}\lambda_L,
	\label{H mass}
	\end{equation}
	
	\begin{equation}
	m_{A^0}^2 =\, m_{22}^2 + \frac{v^2}{2}(\lambda_3+\lambda_4-2\lambda_5) = m_{22}^2 + \frac{v^2}{2}\lambda_S,
	\label{A mass}
	\end{equation}
	
	\begin{equation}
	m_{H^{\pm}}^2 =\, m_{22}^2 + \frac{v^2}{2}\lambda_3,
	\label{charged mass}
	\end{equation}
	
	where, $\lambda_{L/S} = \lambda_3+\lambda_4 \pm 2\lambda_5$. Since, $\Phi_2$ doesn't couple to fermions, the Yukawa Lagrangian stays as the SM one,
	\begin{equation}
	\mathcal{L}_{\text{Yukawa}} = 
	- \overline{Q}_L \Phi_1 Y^1_d d_R 
	- \overline{Q}_L \tilde{\Phi}_1 Y^1_u u_R 
	- \overline{L}_L \Phi_1 Y^1_l l_R 
	+ \text{h.c.}.
	\end{equation}
	
	The masses for $H^0$, $A^0$ and $H^\pm$, as shown in \autoref{H mass}, \autoref{A mass} and \autoref{charged mass}, are almost degenerate and the $\lambda_5$ term lifts the degeneracy and depending on the sign of $\lambda_5$, either $H^0$ or $A^0$ can be lighter, and it can be a cold dark matter candidate. In this work we have considered $H^0$ as dark matter.


	\subsection{Stability and Perturbative Unitarity Bounds}\label{unitarity}
	
	To ensure that the scalar potential remains bounded from below (BFB), its quartic part must be non-negative in all directions of the scalar field space. For the IDM scalar potential the tree-level vacuum stability conditions are given by,
	
	\begin{align}
	\lambda_1 &> 0, \nonumber\\
	\lambda_2 &> 0, \nonumber\\
	\lambda_3 &> -2\sqrt{\lambda_1\lambda_2}, \nonumber\\
	\lambda_3+\lambda_4-|\lambda_5|
	&> -2\sqrt{\lambda_1\lambda_2}.
	\label{eq:IDM_BFB}
	\end{align}
	
	Furthermore, we require the scalar potential to have an inert electroweak vacuum, as its global minimum, which preserves both the electromagnetic $U(1)_{\mathrm{EM}}$ gauge symmetry and the discrete $\mathbb{Z}_2$ symmetry.

	Tree-level perturbative unitarity imposes additional constraints on the quartic couplings of the scalar potential. It requires the eigenvalues of the two-to-two scattering matrix satisfy $|e_i| < 8\pi$. To construct the full $25 \times 25$ scattering matrix the basis are :
	
	For $Q = 0$,
	\begin{align}
	&
	\ket{G^{+}G^{-}},
	\frac{1}{\sqrt{2}}\ket{G^0G^0},
	\frac{1}{\sqrt{2}}\ket{hh},
	\ket{hG^0},
	\nonumber\\
	&
	\ket{H^{+}H^{-}},
	\frac{1}{\sqrt{2}}\ket{A^0A^0},
	\frac{1}{\sqrt{2}}\ket{H^0H^0},
	\ket{H^0A^0},
	\nonumber\\
	&
	\ket{G^{+}H^{-}},
	\ket{H^{+}G^{-}},
	\ket{G^0A^0},
	\ket{hH^0},
	\ket{hA^0},
	\ket{H^0G^0}.
	\end{align}
	
	For $Q = 1$,
	\begin{align}
	&
	\ket{G^{+}h},
	\ket{G^{+}G^0},
	\ket{H^{+}H^0},
	\ket{H^{+}A^0},
	\nonumber\\
	&
	\ket{G^{+}H^0},
	\ket{G^{+}A^0},
	\ket{H^{+}h},
	\ket{H^{+}G^0}.
	\end{align}
	
	For $Q = 2$,
	\begin{align}
	&
	\frac{1}{\sqrt{2}}\ket{G^{+}G^{+}},
	\frac{1}{\sqrt{2}}\ket{H^{+}H^{+}},
	\ket{G^{+}H^{+}}.
	\end{align}
	
	The independent eigenvalues are:
	
	\begin{align}
	e_{1,2} &= \lambda_3 \pm \lambda_4, \\
	e_{3,4} &= \lambda_3 \pm 2\lambda_5, \\
	e_{5,6} &= \lambda_3 + 2\lambda_4 \pm 6\lambda_5, \\
	e_{7,8} &=
	-\lambda_1-\lambda_2
	\pm
	\sqrt{(\lambda_1-\lambda_2)^2+\lambda_4^2},
	\\
	e_{9,10} &=
	-3\lambda_1-3\lambda_2
	\pm
	\sqrt{
		9(\lambda_1-\lambda_2)^2
		+(2\lambda_3+\lambda_4)^2
	},
	\\
	e_{11,12} &=
	-\lambda_1-\lambda_2
	\pm
	\sqrt{(\lambda_1-\lambda_2)^2+4\lambda_5^2}.
	\end{align}
	The strongest constraints comes from, 
	\begin{equation}
	|\lambda_2| < \frac{4\pi}{3},
	\qquad
	|\lambda_{L}| < 4\pi.
	\end{equation}


	\section{Constraints from Electroweak Precision Measurements}\label{STU}
	
	Electroweak precision observables (EWPO) gives stronger constraints on extensions of the SM. In the case of IDM, the additional scalar states $H^0$, $A^0$, and $H^\pm$ contribute to the electroweak gauge-boson self-energies at one-loop. These contributions can be characterized by the Peskin-Takeuchi oblique parameters $S$, $T$, and $U$ \cite{Peskin:1990zt,Peskin:1991sw}. The oblique parameters are particularly sensitive to the mass splitting among the inert scalars. The $T$ parameter probes the custodial symmetry breaking and therefore imposes significant constraints on the allowed mass spectrum. The one-loop contributions of the inert scalars to the $S$ and $T$ parameters in the $U=0$ correlated case are given by,
	
	\begin{align}
	S &= \frac{1}{2\pi}\left[\frac{1}{6}\ln\left(\frac{m_{H^0}^{2}}{m_{H^\pm}^{2}}\right)-\frac{5}{36}+\frac{m_{H^0}^{2}m_{A^0}^{2}}{3\left(m_{A^0}^{2}-m_{H^0}^{2}\right)^{2}}+\frac{m_{A^0}^{4}\left(m_{A^0}^{2}-3m_{H^0}^{2}\right)}{6\left(m_{A^0}^{2}-m_{H^0}^{2}\right)^{3}}\ln\left(\frac{m_{A^0}^{2}}{m_{H^0}^{2}}\right)\right]\\
	T &= \frac{1}{16\pi s_W^{2}m_W^{2}}\left[\mathcal{F}\left(m_{H^\pm}^{2},m_{H^0}^{2}\right)+\mathcal{F}\left(m_{H^\pm}^{2},m_{A^0}^{2}\right)-\mathcal{F}\left(m_{H^0}^{2},m_{A^0}^{2}\right)\right]
	\label{STU-equations}
	\end{align}
	
	where $s_W=\sin\theta_W$ denotes the sine of the weak mixing angle and $m_W$ is the mass of the $W$ boson. The loop function $\mathcal{F}(x,y)$ is defined as,
	
	\begin{equation}
	\mathcal{F}(a,b)=\begin{cases}\displaystyle \frac{a+b}{2}-\frac{ab}{a-b}\ln\left(\frac{a}{b}\right), & \text{for } a\neq b, \\[2ex] 0, & \text{for } a=b.\end{cases}
	\end{equation}
	
	The experimental constraint from the PDG electroweak precision data in the $U=0$ case \cite{PDG2026} is given by,
	
	\begin{equation*}
	\begin{aligned}
	S_{\mathrm{exp}} &= 0.008\pm0.071,\\
	T_{\mathrm{exp}} &= 0.021\pm0.055,
	\end{aligned}
	\end{equation*}
	
	with a correlation coefficient $\rho_{ST}=0.92$.


	\section{Constraints from Higgs to di-photon}\label{hgg}
	
	The loop induced decay of the SM-like Higgs boson $h\rightarrow\gamma\gamma$ is sensitive to the presence of additional electrically charged particles. So, the di-photon decay rate depends on the charged scalar mass $m_{H^\pm}$ and the quartic coupling $\lambda_3$. The corresponding Feynman diagram of the one-loop production of SM-like Higgs and its decay to di-photon is shown in \autoref{diagram-hgg}. The partial decay width is given by \cite{Abouabid2024},
	
	\begin{equation}
	\Gamma(h\rightarrow\gamma\gamma) = \frac{G_F \alpha^2 m_h^3}{128\sqrt{2}\pi^3}
	\left|\sum_{f} N_c Q_f^2\mathcal{A}_{1/2}(\tau_f)+\mathcal{A}_1(\tau_W)
	+\frac{\lambda_3 v^2}{2m_{H^\pm}^2}\mathcal{A}_0(\tau_{H^{\pm}})\right|^2,
	\end{equation}
	
	where $G_F$ is the Fermi constant, $\alpha$ denotes the electromagnetic fine-structure constant, and $N_c$ and $Q_f$ are the colour multiplicity and electric charge of the fermion $f$, respectively. The dimensionless parameter $\tau_i$ is defined as,
	
	\begin{equation}
	\tau_i=\frac{4m_i^2}{m_h^2}.
	\label{eq:tau_hgg}
	\end{equation}
	
	The loop functions associated with spin-zero, spin-$1/2$, and spin-one particles are,
	
	\begin{equation}
	A_0(\tau)=-\tau\left[1-\tau f(\tau)\right]
	\end{equation}
	\begin{equation}
	A_{1/2}(\tau)=2\tau\left[1+(1-\tau)f(\tau)\right]
	\end{equation}
	\begin{equation}
	A_1(\tau)=-\left[2+3\tau+3\tau(2-\tau)f(\tau)\right]
	\end{equation}
	
	with,
	
	\begin{equation}
	f(\tau)=
	\begin{cases}
	\displaystyle \arcsin^2\left(\tau^{-1/2}\right), & \text{if }\tau\geq 1, \\[2ex]
	\displaystyle -\frac{1}{4}\left[\ln\left(\frac{1+\sqrt{1-\tau}}{1-\sqrt{1-\tau}}\right)-i\pi\right]^2, & \text{if }\tau<1.
	\end{cases}
	\end{equation}
	
	The signal strength is defined as the ratio between the decay width of the model with respect to the SM one $\Gamma(h\rightarrow\gamma\gamma)_{\rm SM}$ ,
	
	\begin{equation}
	\mu_{\gamma\gamma}=\frac{\Gamma(h\rightarrow\gamma\gamma)}{\Gamma(h\rightarrow\gamma\gamma)_{\rm SM}}
	\end{equation}
	
	The predicted di-photon signal strength is constrained by the recent measurement from  ATLAS \cite{ATLAS:2022tnm} as $\mu_{\gamma \gamma}= 1.04^{+0.1}_{-0.09}$ $(1 \sigma)$. In \autoref{lep2} we also discuss the constraints on the lower mass spectrum from LEP-II \cite{Lundstrom:2008ai} and then summarise the scan considering tree-level vacuum stability, perturbative unitarity, EWPO and $h\rightarrow\gamma\gamma$.


	\subsection{Constraint from LEP-II Searches}\label{lep2}
	
	Direct searches for new scalar particles at the Large Electron-Positron Collider (LEP) impose additional constraints on the masses of the inert scalars \cite{Lundstrom:2008ai} as,
	
	\begin{equation}
	\begin{aligned}
	m_{H^0}> 80 \text{ GeV or } m_{A^0}>100 \text{ GeV or } m_{A^0}-m_{H^0}<8 \text{ GeV }
	\text{ and } m_{H^\pm} > 70 \text{ GeV }.
	\end{aligned}\label{LEP-II}
	\end{equation}
	
	The ranges of parameters we have taken for this scan considering all the bounds discussed earlier are given by,
	
	\begin{align}
	m_{H^0} &: [50,1500] \,\text{ GeV}, 
	&\qquad m_{A^0} &: [50,1500]\, \text{ GeV},
	&\qquad m_{H^\pm} &: [50,1500] \,\text{ GeV}, \\[4pt]
	\lambda_1 &: 0.13,
	&\qquad \lambda_L &: [-1.47,\,4\pi],
	&\qquad \lambda_2 &: \left[0.001,\,\frac{4\pi}{3}\right].
	\end{align}
	
\begin{figure}[H]
		\centering
		\mbox{\subfigure[]{\raisebox{0.7\height}{\includegraphics[width=0.45\textwidth]{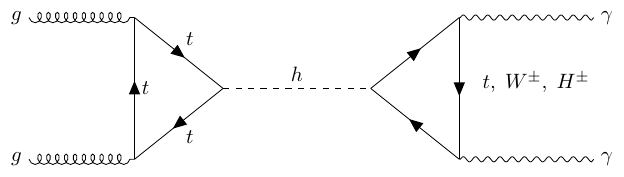}}\label{diagram-hgg}}
			\quad
			\subfigure[]{\includegraphics[width=0.45\textwidth]{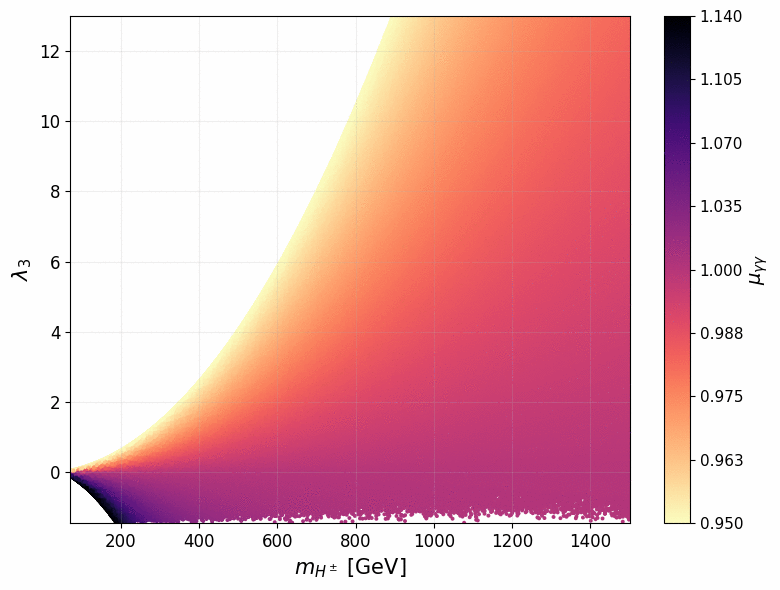}\label{hgg-plot}}}
		\caption{(a) Charged-scalar contribution to the one-loop $h\to\gamma\gamma$ amplitude in the IDM. (b) Region of the $(m_{H^\pm},\lambda_3)$ plane allowed by the ATLAS measurement $\mu_{\gamma\gamma}=1.04^{+0.10}_{-0.09}$~\cite{ATLAS:2022tnm}.}
		\label{hggATLAS}
	\end{figure}

	In \autoref{hgg-plot} we have shown the allowed parameter space by Higgs to di-photon and LEP-II search in the $m_{H^\pm}-\lambda_3$ plane where the colour bar shows the variation of the signal strength $\mu_{\gamma \gamma}$ which are within the allowed region by the ATLAS measurement $\mu_{\gamma\gamma}=1.04^{+0.10}_{-0.09}$~\cite{ATLAS:2022tnm}.
	
\begin{figure}[H]
		\centering
		\mbox{
			\subfigure[]{\includegraphics[width=0.48\textwidth]{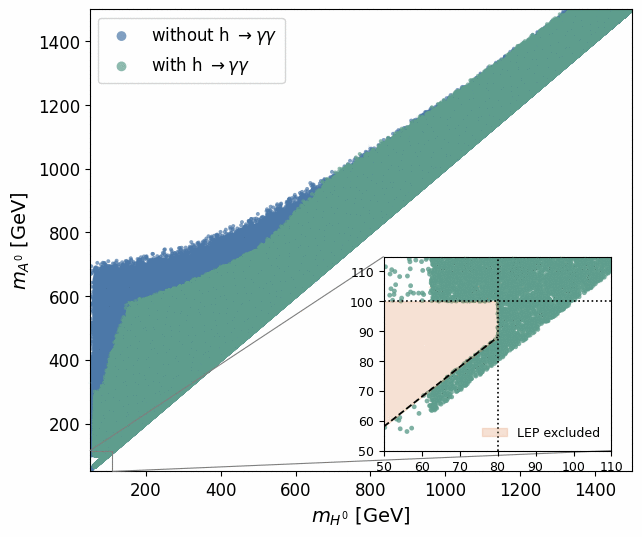}} \quad 
			\subfigure[]{\includegraphics[width=0.48\textwidth]{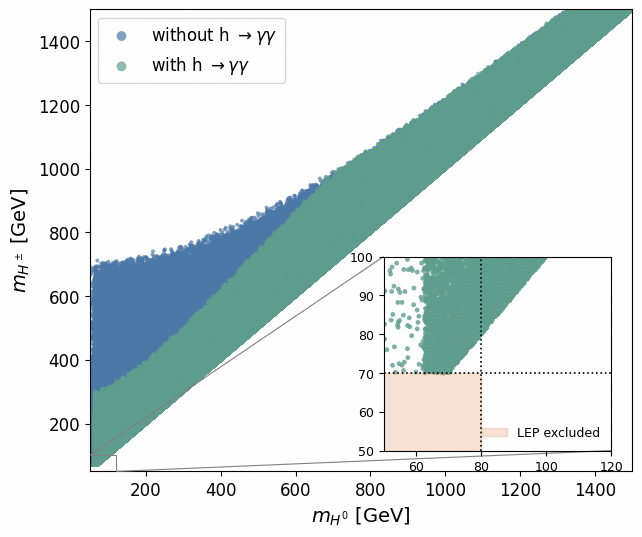}}
		}
		\caption{Inert scalar mass correlations considering stability, perturbative unitarity and LEP bounds. The blue and seagreen points are without are with Higgs to di-photon constraints, respectively. The light yellow region in the inset is ruled out by the LEP II data \cite{Lundstrom:2008ai}.}
		\label{mass_spectrum}
	\end{figure}

	The impact of the Higgs to di-photon and LEP-II constraints in the inert scalar mass spectrum is illustrated in \autoref{mass_spectrum} considering stability and perturbative unitarity as defined in \autoref{unitarity}. The distributions are presented in the $(m_{H^0},m_{A^0})$ and $(m_{H^0},m_{H^\pm})$ planes. The blue and sea-green points are without and with the Higgs to di-photon constraints respectively. The LEP-II exclusion regions (light yellow) are highlighted in the insets. 
	
	\section{Dark Matter Relic Abundance and Constraints}\label{DM}
	
\begin{figure}[H]
		\centering
		\mbox{\subfigure[]{\includegraphics[width=0.3\textwidth]{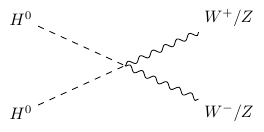}}
			\quad
			\subfigure[]{\includegraphics[width=0.3\textwidth]{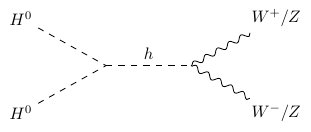}}
			\quad
			\subfigure[]{\includegraphics[width=0.3\textwidth]{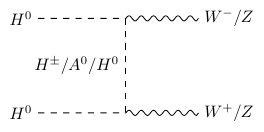}}}
		\vspace{0.5 cm}
		\mbox{\subfigure[]{\includegraphics[width=0.3\textwidth]{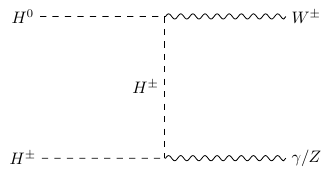}}}
		\caption{Dominant annihilation(a), (b), (c) and co-annihilation (d) channels of the Dark Matter candidate $H^0$.}	
		\label{DM_diagrams}
	\end{figure}

	The exact $\mathbb{Z}_2$ symmetry of the IDM ensures the stability of the lightest inert scalar, making it a viable dark matter candidate. Throughout this work, we consider the neutral CP-even scalar $H^0$ to be the lightest scalar. In the IDM, the relic abundance of $H^0$ is determined by the thermal freeze-out mechanism. In the early universe, the inert scalars remain in thermal equilibrium with the SM plasma. As the temperature decreases, the interaction rate becomes smaller than the expansion rate of the universe, leading to the decoupling of the DM particles. The dominant annihilation and co-annihilation channels of $H^0$ is shown in \autoref{DM_diagrams}.
	
	The combined effects of annihilation and co-annihilation are incorporated through the thermally averaged effective cross section,
	
	\begin{equation}
	\langle\sigma_{\mathrm{eff}}v\rangle =\sum_{i,j}\langle\sigma_{ij}v_{ij}\rangle r_i(x)r_j(x),
	\end{equation}
	
	where $i,j$ run over the co-annihilating inert scalar states and
	
	\begin{equation}
	r_i(x)=
	\frac{
		g_i(1+\Delta_i)^{3/2}
		e^{-x\Delta_i}
	}{
		g_{\mathrm{eff}}(x)
	},
	\end{equation}
	
	with,
	
	\begin{align}
	g_{\mathrm{eff}}(x)
	&=
	\sum_i g_i(1+\Delta_i)^{3/2}
	e^{-x\Delta_i},
	\nonumber\\
	\Delta_i
	&=
	\frac{m_i-m_{H^0}}{m_{H^0}},
	\qquad
	x=\frac{m_{H^0}}{T}.
	\label{eq:DM_geff}
	\end{align}
	
	Here, $g_i$ is the number of internal degrees of freedom of species $i$, with $g_{H^0}=g_{A^0}=1$ and $g_{H^\pm}=2$. We evaluated the relic density numerically using \texttt{micrOMEGAs 6.2.4} \cite{micrOMEGAs6}. The cosmological DM relic density measured by the Planck Collaboration \cite{Planck:2018vyg} is,
	
	\begin{equation}
	\Omega_{\mathrm{DM}}h^2
	=
	0.12\pm0.001.
	\end{equation}
	
\begin{figure}[H]
		\centering
		\mbox{%
			\subfigure[]{\includegraphics[width=0.48\textwidth]{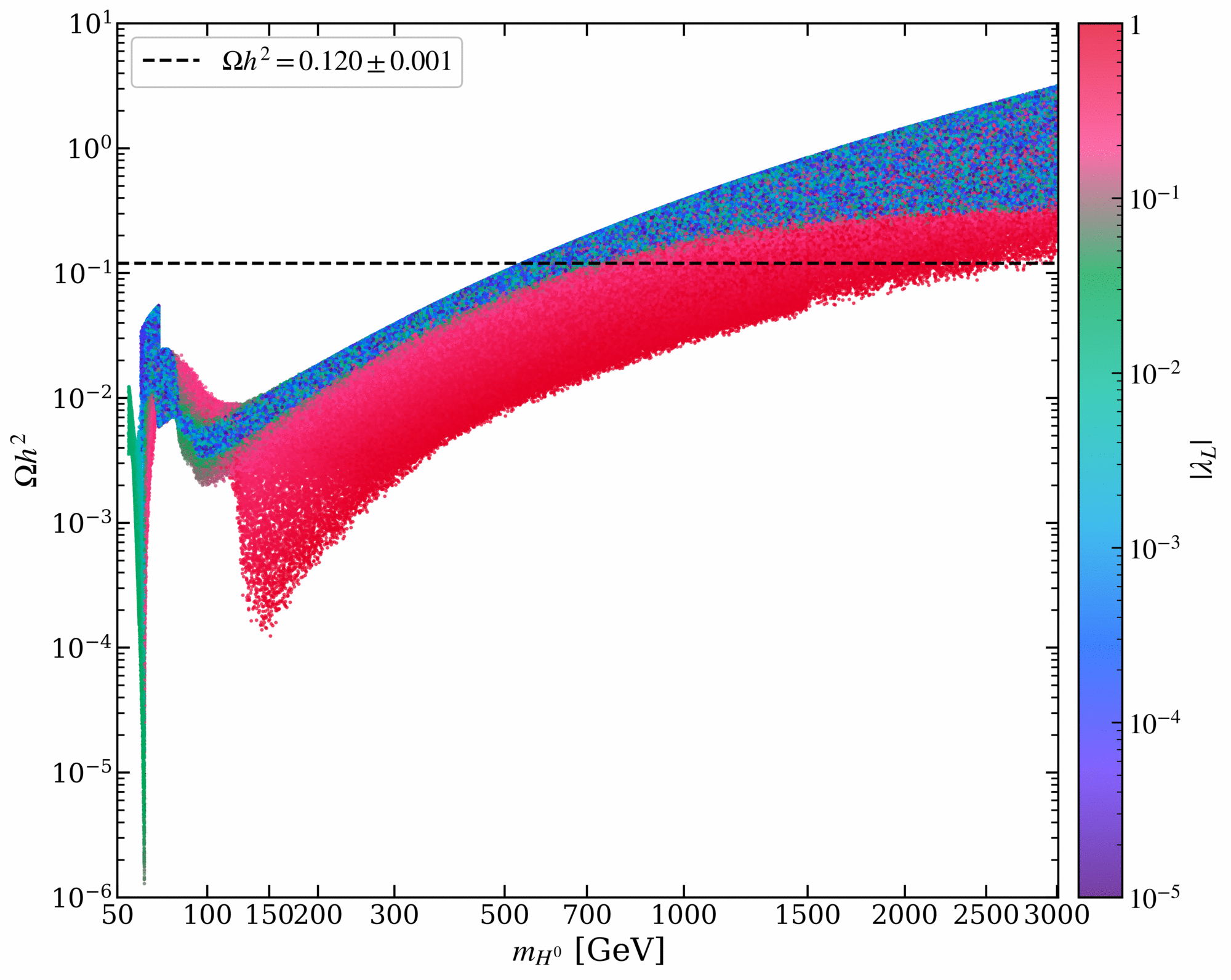}\label{DMreic:full}}%
			\hfill
			\subfigure[]{\includegraphics[width=0.48\textwidth]{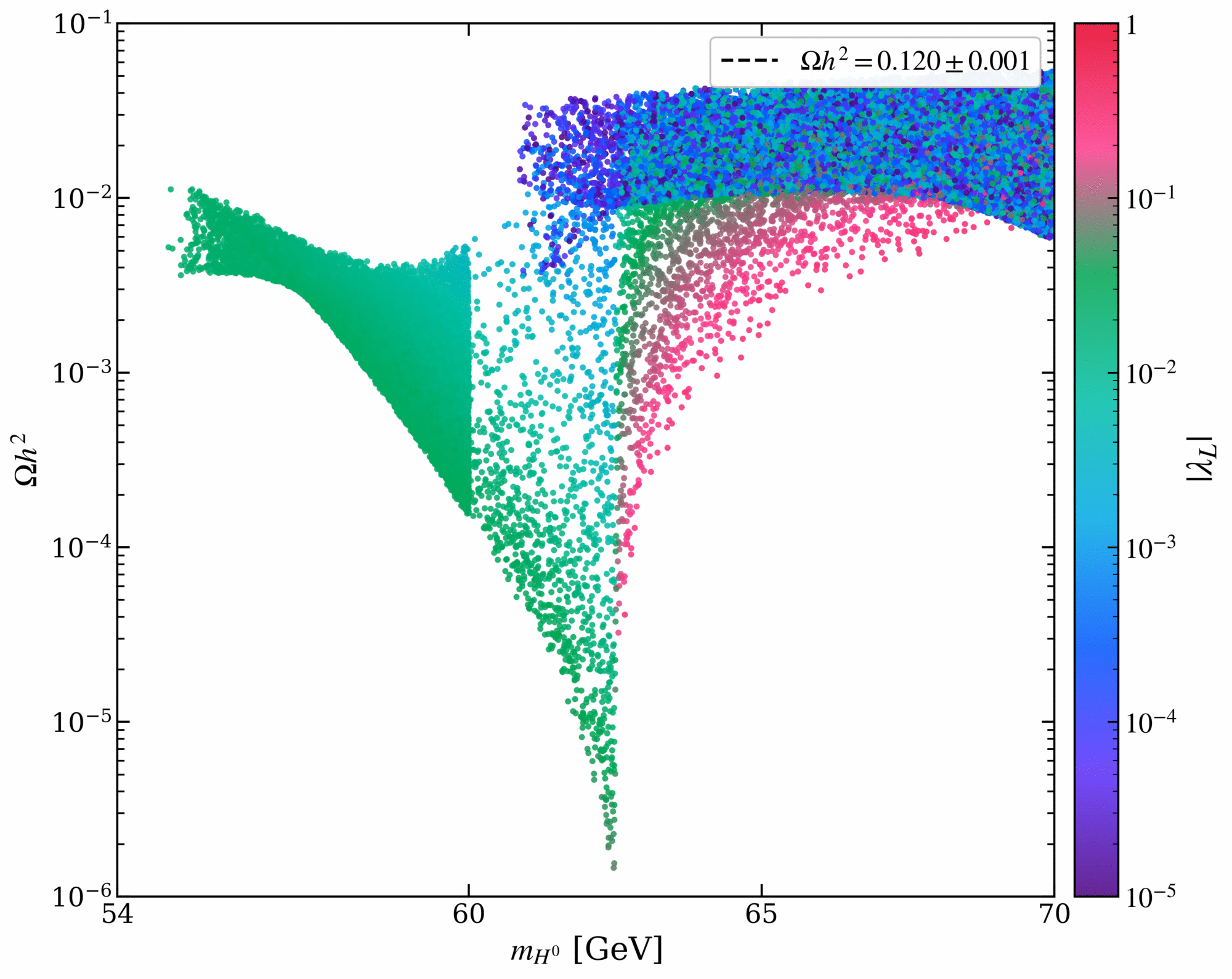}\label{DMreic:lowmass}}%
		}
		\caption{Relic density $\Omega_{H^0}h^2$ as a function of the dark-matter mass $m_{H^0}$, colour-coded by $\lambda_L$. The dashed black line marks the observed relic density, $\Omega h^2=0.120\pm0.001$~\cite{Planck:2018vyg}. (a) For $70\leq m_{H^0}\leq3000$~GeV the mass splittings are $\Delta m_0=m_{A^0}-m_{H^0}\in[0.1,5]$~GeV and $\Delta m_\pm=m_{H^\pm}-m_{H^0}\in[0.1,5]$~GeV. (b) For $50\leq m_{H^0}\leq70$~GeV we use $\Delta m_\pm\in[0.1,20]$~GeV, to satisfy the LEP-II bound $m_{H^\pm}>70$~GeV.}
		\label{DDM-relic}
	\end{figure}

	The predicted DM relic abundance $\Omega h^2$ as a function of DM mass $m_{H^0}$ for IDM is shown in \autoref{DDM-relic}. The mass splitting between the charged-neutral Higgs bosons($H^0$-$H^\pm$) and the neutral Higgs bosons($H^0$-$A^0$) have been taken as $\Delta m_{0} = [0.1,5]$ GeV and $\Delta m_{\pm} = [0.1,5]$ GeV, respectively for $m_{H^0}=[70,3000]$ GeV, as shown in \autoref{DMreic:full}. For low mass region, $m_{H^0}=[50,70]$ GeV, the charged Higgs mass splitting is extended to $\Delta m_{\pm}\in[5,20]$ GeV, while maintaining $\Delta m_0\in[0.1,5]$ GeV. This extended range allows us to explore the mass region compatible with the LEP-II bound ($m_{H^\pm}>70$ GeV), as shown in \autoref{DMreic:lowmass}.
	
	\subsection{Direct Detection Bounds}\label{DDM}
	
	Direct detection experiments search for DM particles through their elastic scattering off atomic nuclei. In the IDM, the dominant tree-level spin-independent (SI) interaction of $H^0$ with nucleons is mediated by $t$-channel exchange of the SM-like Higgs boson. The cross-section is given by,
	
	\begin{equation}
	\sigma_{\mathrm{SI}}
	=
	\frac{
		\lambda_L^2 f_N^2\mu_N^2m_N^2
	}{
		\pi m_h^4m_{H^0}^2
	}
	\label{eq:DM_sigma_SI}
	\end{equation}
	
	where $m_N$ denotes the nucleon mass, $f_N\simeq0.3$ parametrizes the effective Higgs-nucleon coupling, and $\mu_N = m_N m_{H^0}/(m_N+m_{H^0})$ is the reduced mass of the DM-nucleon system. The scattering cross-section is therefore controlled by $\lambda_L^2$. Now, the experimental data are collected considering the particle under test make up all the local dark matter. But for a  large part of our parameter space, the thermal relic abundance of $H^0$ lies below the observed value $\Omega_{\rm DM}h^2 = 0.120 \pm 0.001$ \cite{Planck:2018vyg}, i.e, underabundant. So, $H^0$ forms only a fraction,
	
	\begin{equation}
	\xi_H \equiv \min\!\left(\frac{\Omega_{H^0}h^2}{\Omega_{\rm DM}h^2},\,1\right)
	\label{eq:xiH}
	\end{equation}
	of the dark matter. Hence to understand this behavior we use the scaled cross-section,
	
	\begin{equation}
	\sigma_{\rm SI}^{\text{scaled}} = \xi_H\,\sigma_{\rm SI} .
	\label{eq:sigma_SI_scaled}
	\end{equation}
	
\begin{figure}[H]
		\centering
		\includegraphics[width=0.75\textwidth]{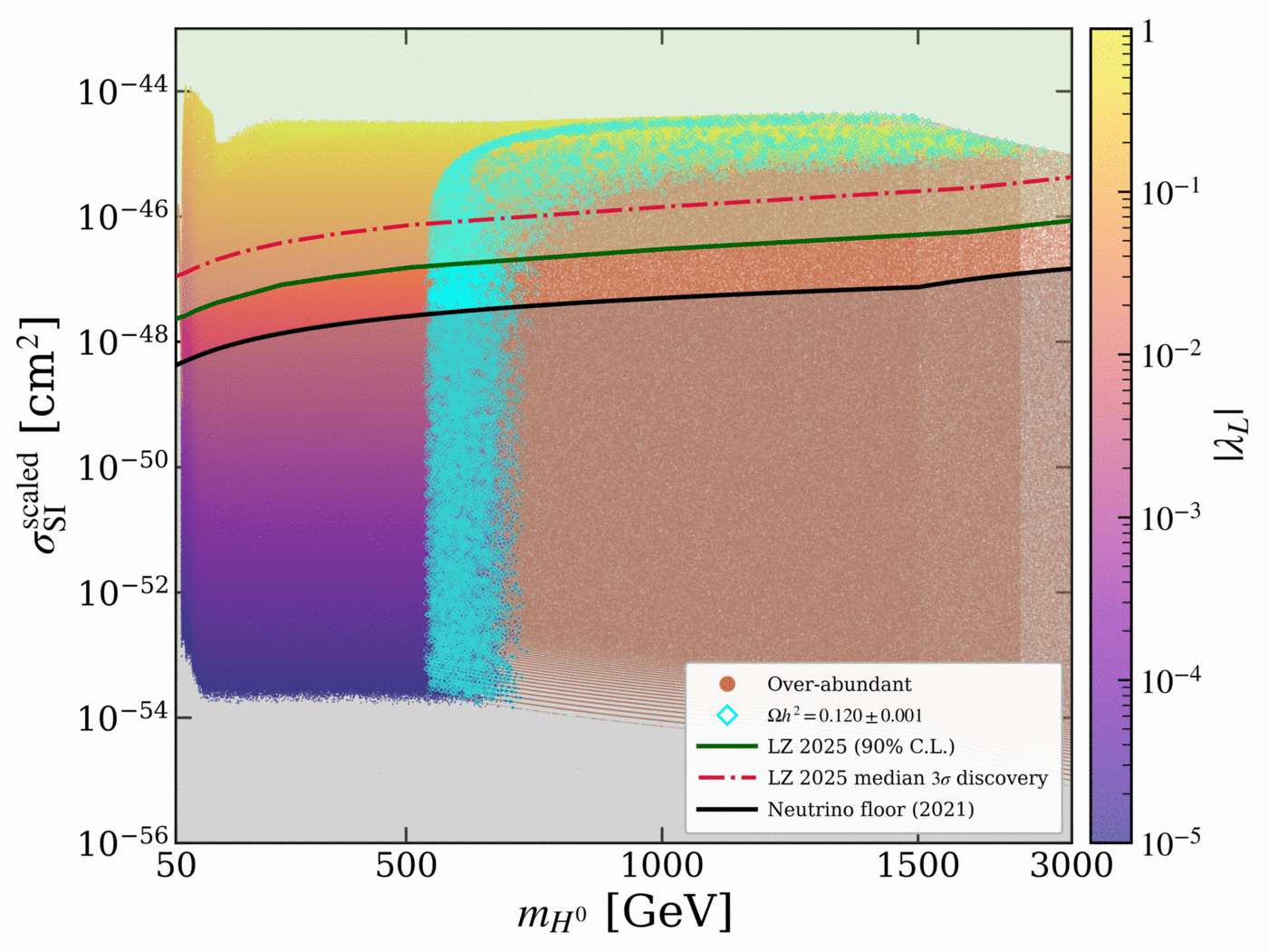}
		\caption{Rescaled spin-independent $H^0$-nucleon cross-section $\xi_H\,\sigma_{\rm SI}$, with $\xi_H=\min(\Omega_{H^0}h^2/0.120,1)$ the fraction of the dark matter made of $H^0$, as a function of $m_{H^0}$. The LUX-ZEPLIN 2025 limits~\cite{LZ:2025DM} are shown as the green solid line (90\% C.L. exclusion) and the crimson dash-dotted line ($3\sigma$ discovery). The regions above these lines are disfavoured. The black line is the neutrino floor~\cite{OHare:2021NeutrinoFloor}, below which a signal cannot be distinguished from the neutrino background. Cyan points have the correct relic density, $\Omega h^2=0.120\pm0.001$ ($\xi_H\simeq1$). The grey and light-green shaded regions are excluded, leaving the window between the LZ limit and the neutrino floor as the region accessible to direct detection.}
		\label{DDM-plot}
	\end{figure}

	For the overabundant points ($\Omega_{H^0}h^2>0.121$) $\xi_H = 1$. In \autoref{DDM-plot}, we have shown the scaled SI cross-section as a function of the DM mass $m_{H^0}$, together with the 90\% confidence level exclusion limit (green solid line) and the $3\sigma$ discovery curve (dash-dotted crimson line) of the LUX-ZEPLIN (LZ) collaboration~\cite{LZ:2025DM}. The region above the green solid line is excluded by the experimental data. The black line shows the neutrino floor~\cite{OHare:2021NeutrinoFloor}, below which the coherent elastic scattering of solar, atmospheric and diffuse supernova neutrinos produces a background that limits the sensitivity of direct-detection experiments. The cyan dots are the points that satisfy the observed DM relic density, $\Omega h^2 = 0.120 \pm 0.001$ and the orange points are the overabundant points, and thus ruled out. From this figure we can say that the correct relic can be obtained with the already mentioned mass gap, considering the LZ 90\% CL for the mass range $540 - 760$ GeV.
	
	\subsection{Indirect Detection Bounds}\label{IDDM}
	
	Indirect detection experiments provide complementary constraints on dark matter through searches for SM particles produced by DM annihilation in astrophysical environments. In the IDM, the neutral scalar $H^0$ can annihilate into several SM final states, including $W^+W^-$, $ZZ$, $b\bar{b}$, and $\tau^+\tau^-$. For $m_{H^0}>m_W$ the annihilation is dominated by the gauge-boson channels, $H^0H^0\to W^+W^-,\,ZZ$, which proceed through the gauge interactions and the quartic couplings and are therefore unsuppressed. We investigate the indirect detection constraints using gamma-ray observations from the Fermi Large Area Telescope (Fermi-LAT) \cite{Boddy:2024MADHATv2,McDaniel:2024FermiLAT} and the High Energy Stereoscopic System (H.E.S.S.) \cite{HESS:2022ygk}, which provide complementary sensitivity in different DM mass ranges: Fermi-LAT observations of Milky Way dwarf spheroidal galaxies are most sensitive up to a few hundred GeV, while the ground-based H.E.S.S.\ telescopes, take over in the TeV range. The published limits assume that the annihilating particle makes up all of the dark matter, $\rho_{H^0}=\rho_{\rm DM}$. If $H^0$ is only the fraction $\xi_H=\min(\Omega_{H^0}h^2/\Omega_{\rm DM}h^2,1)$ of the dark matter \autoref{eq:xiH}, then $\rho_{H^0}=\xi_H\,\rho_{\rm DM}$ and the flux is reduced by $\xi_H^2$. The quadratic dependence arises because annihilation requires two $H^0$ particles to meet, the rate per unit volume scales as $\rho_{H^0}^2/m_{H^0}^2$. In contrast, the direct-detection rate involves a single $H^0$ scattering off a nucleus which is why the spin-independent cross section is rescaled by $\xi_H$ only. The quantity to be compared with the limits is therefore,
	
	\begin{equation}
	\langle\sigma v\rangle^{\rm scaled}_{VV}
	= \xi_H^2\,\langle\sigma v\rangle\,{\rm BR}(H^0H^0\to VV),
	\qquad VV=W^+W^-,\,ZZ .
	\label{eq:sigv_eff}
	\end{equation}
	
	\begin{figure}[H]
		\centering
		\mbox{\subfigure[]{\includegraphics[width=0.45\textwidth]{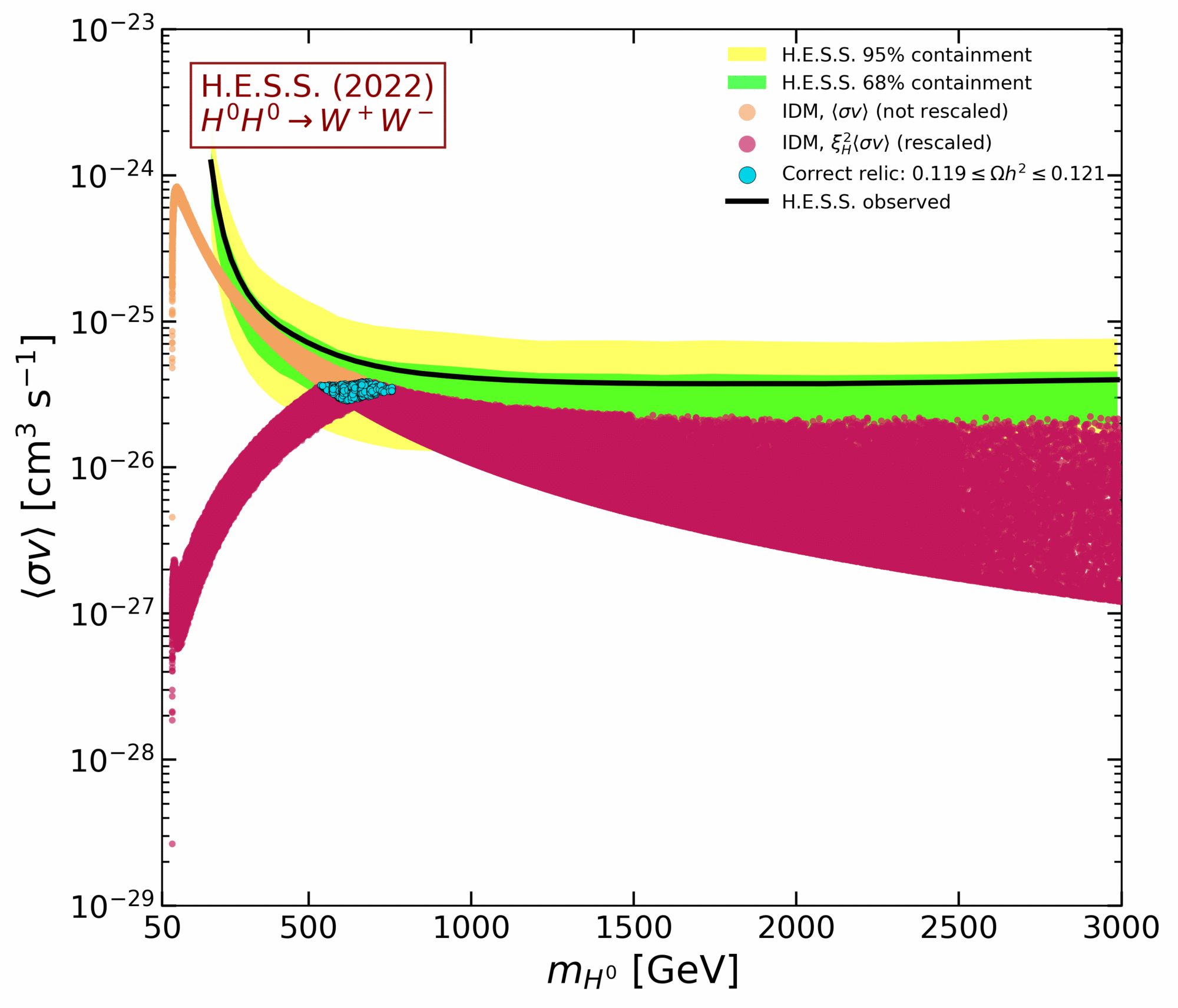}\label{IDDM-HESS-WW}}
			\quad
			\subfigure[]{\includegraphics[width=0.45\textwidth]{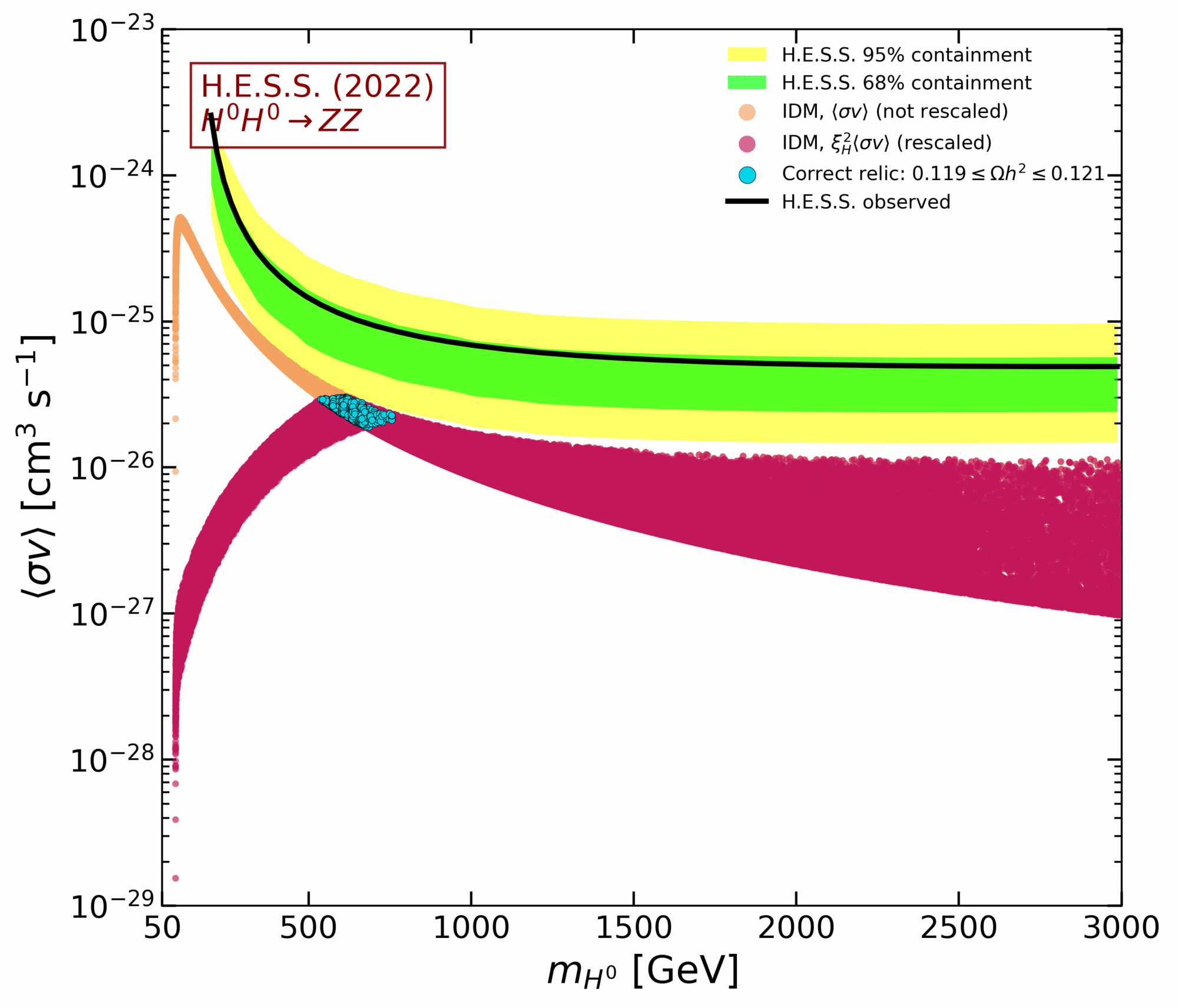}\label{IDDM-HESS-ZZ}}}
		\hspace{0.5 cm}
		\mbox{\subfigure[]{\includegraphics[width=0.5\textwidth]{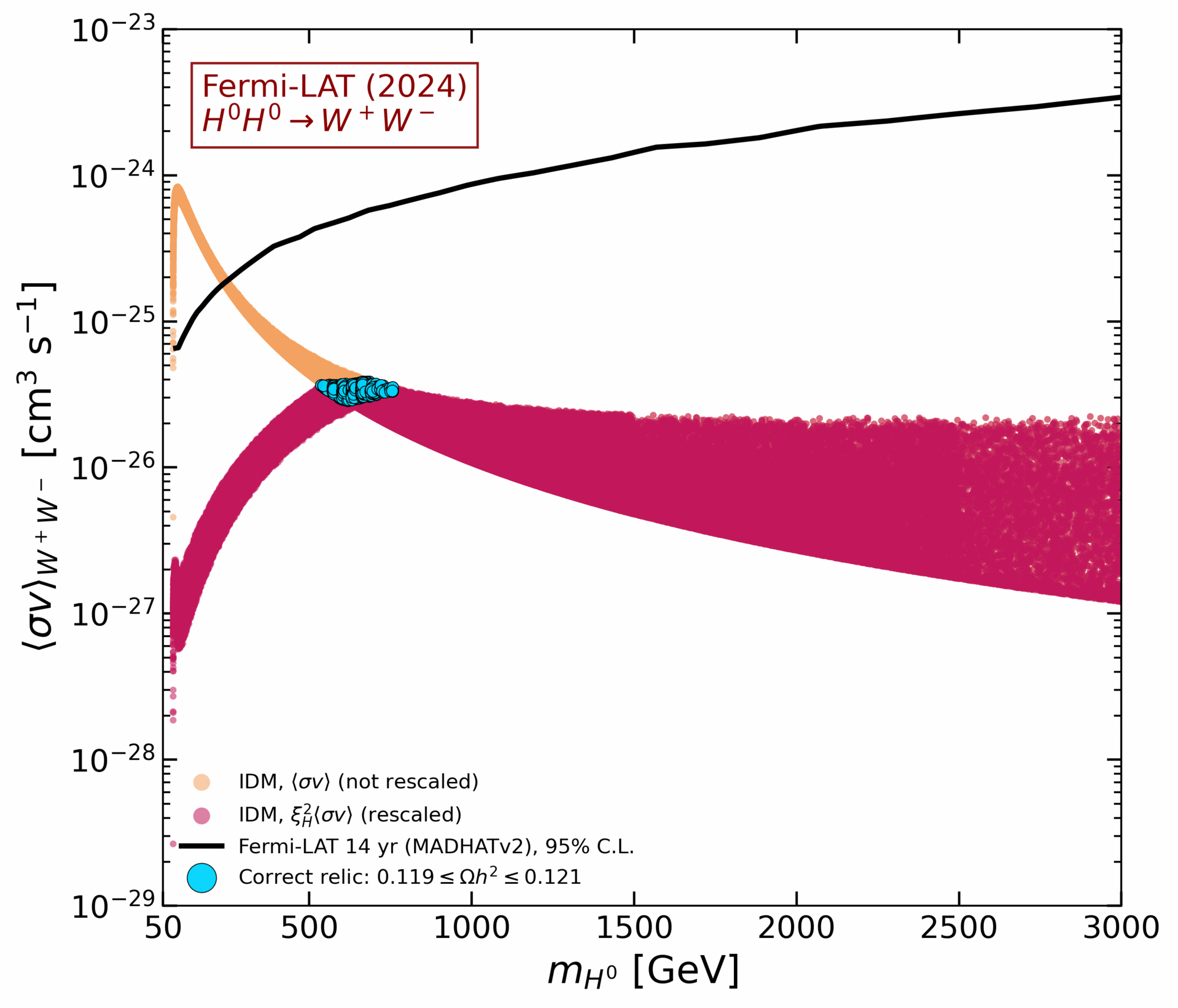}\label{IDDM-Fermilat-WW}}}
		\caption{Indirect-detection bounds on the annihilation of $H^0$ into $W^+W^-$ and $ZZ$: (a), (b) H.E.S.S. ~\cite{HESS:2022ygk} (black line: observed 95\% C.L.\ limit, green/yellow bands: 68\%/95\% containment of the expected limit) and (c) Fermi-LAT dwarf spheroidal galaxies, 14 years, analysed with MADHAT-v2~\cite{Boddy:2024MADHATv2,McDaniel:2024FermiLAT} (observed 95\% C.L.\ limit). The Orange points are the $\langle\sigma v\rangle\,{\rm BR}$ without rescaling ($H^0$ as all of the DM) and the magenta points are $\xi_H^2\langle\sigma v\rangle\,{\rm BR}$ with $\xi_H=\min(\Omega_{H^0}h^2/0.120,1)$ ($H^0$ as a sub-dominant DM component). The cyan dots are correct relic density, $\Omega h^2=0.120\pm0.001$.}
		\label{IDDM-plots}
	\end{figure}
	
	In \autoref{IDDM-HESS-WW} and \autoref{IDDM-HESS-ZZ} we show the bounds from the H.E.S.S.\ inner-Galactic-halo survey ~\cite{HESS:2022ygk} on the $W^+W^-$ and $ZZ$ annihilation channels, and in \autoref{IDDM-Fermilat-WW} the bound on the $W^+W^-$ channel obtained with MADHAT-v2~\cite{Boddy:2024MADHATv2} from 14 years of publicly available Fermi-LAT observations of Milky Way dwarf spheroidal galaxies~\cite{McDaniel:2024FermiLAT}. Each panel shows the IDM points twice: the orange points give $\langle\sigma v\rangle\,{\rm BR}$ without rescaling, i.e.\ if $H^0$ made up all of the dark matter, and the magenta points give the rescaled $\xi_H^2\langle\sigma v\rangle\,{\rm BR}$ of \autoref{eq:sigv_eff}. The cyan points have the correct relic density, $\Omega h^2=0.120\pm0.001$, for them $\xi_H\simeq1$ and both clouds coincide. For H.E.S.S., the black line is the observed 95\% C.L.\ upper limit and the green (yellow) band the 68\% (95\%) containment of the expected limit, for Fermi-LAT the black line is the observed 95\% C.L.\ limit.


	\section{Finite-Temperature Effective Potential and Electroweak Phase Transition}\label{FOPT}
	
	The nature of electroweak phase transition (EWPT) plays an important role in understanding the thermal history of the early Universe. In the case of SM, this transition is a smooth crossover for the experimentally measured Higgs mass \cite{Kajantie1996}. This extension to SM, the IDM, can modify the effective scalar potential through quantum and thermal corrections, which can give rise to a first order electroweak phase transition (FOPT) crucial for electroweak baryogenesis  and can be seen by gravitational wave signals in the future interferometers.

	\subsection{One-loop Quantum Correction}
	
	The one-loop quantum correction at zero temperature to the tree-level scalar potential \autoref{potential IDM} is given by the Coleman-Weinberg effective potential \cite{ColemanWeinberg1973}. To study the vacuum structure, we introduce two real background fields $\phi_1$ and $\phi_2$ along the neutral directions of the two scalar
	doublets,
	
	\begin{equation}
	\Phi_1=
	\frac{1}{\sqrt{2}}
	\begin{pmatrix}
	0\\
	\phi_1
	\end{pmatrix},
	\qquad
	\Phi_2=
	\frac{1}{\sqrt{2}}
	\begin{pmatrix}
	0\\
	\phi_2
	\end{pmatrix}.
	\label{eq:IDM_background_fields}
	\end{equation}
	
	The tree-level scalar potential hence takes the form,
	
	\begin{align}
	V_0 (\phi_1, \phi_2) &=  \frac{m_{11}^2}{2}\phi_1^2+\frac{m_{22}^2}{2}\phi_2^2+\frac{\lambda_1}{4}\phi_1^4
	+\frac{\lambda_2}{4}\phi_2^4 \\
	&+\frac{\lambda_3}{4}\phi_1^2\phi_2^2 +\frac{\lambda_4}{4}\phi_1^2\phi_2^2
	+\frac{\lambda_5}{4}\phi_1^2\phi_2^2.
	\label{eq:IDM_tree_background}
	\end{align}
	
	Therefore, including the one-loop quantum corrections, the zero-temperature effective potential can be written as,
	
	\begin{equation}
	V_{\mathrm{eff}}(\phi_1,\phi_2,0)=V_0(\phi_1,\phi_2)+V_{\mathrm{CW}}(\phi_1,\phi_2)+ V_{\mathrm{CT}}(\phi_1,\phi_2)
	\label{eq:IDM_Veff_zero}
	\end{equation}
	
	where, the one-loop Coleman-Weinberg potential in the $\overline{\mathrm{MS}}$ scheme is given by,
	
	\begin{equation}
	V_{\mathrm{CW}}(\phi_1,\phi_2)
	=
	\frac{1}{64\pi^2}\sum_i
	n_i
	m_i^4(\phi_1,\phi_2)
	\left[
	\ln\left(
	\frac{m_i^2(\phi_1,\phi_2)}{Q^2}
	\right)
	-c_i
	\right],
	\label{eq:IDM_CW_potential}
	\end{equation}
	
	where, $Q$ is the renormalization scale (typically chosen as $ Q = v = 246$ GeV), $m_i(\phi_1,\phi_2)$ denotes the field-dependent mass of particle species $i = W, Z, t, h, H^0, G^0, A^0, G^\pm, H^\pm$ and $n_i$  are the degrees of freedom of each field,
	
	\begin{equation*}
	\begin{aligned}
	n_{W_L} &= 2, \quad n_{Z_L} = 1, \quad n_t = -12, \quad n_{W_T} = 4, \quad n_{Z_T} = 2,\\
	n_h &= n_H = n_{G^0} = n_A = 1, \quad  n_{H^\pm} = n_{G^\pm} = 2.
	\end{aligned}
	\end{equation*}
	
	and, the constants $c_i=3/2$ for scalars and fermions, while $c_i=5/6$ for gauge bosons. The field-dependent masses of the gauge bosons and top quark are respectively,
	
	\begin{align}
	m_W^2(\phi_1,\phi_2)
	&=
	\frac{g_2^2}{4}(\phi_1^2+\phi_2^2),
	\nonumber\\
	m_Z^2(\phi_1,\phi_2)
	&=
	\frac{g_1^2+g_2^2}{4}
	(\phi_1^2+\phi_2^2), 
	\nonumber\\
	m_t^2(\phi_1,\phi_2)
	&=
	\frac{y_t^2}{2}\phi_1^2.
	\label{eq:IDM_field_dependent_masses}
	\end{align}
	
	The field dependent mass matrices of the neutral and the charged scalars are given by,
	
	\begin{equation}
	\begin{aligned}
	M_{\text{neu}}^2 = \begin{pmatrix}
	m_{11}^2 + 3 \lambda_1 \phi_1^2 + \frac{1}{2} \phi_2^2 (\lambda_3 + \lambda_4 + 2 \lambda_5) & \phi_1 \phi_2 (\lambda_3 + \lambda_4 + 2 \lambda_5) \\
	\phi_1 \phi_2 (\lambda_3 + \lambda_4 + 2 \lambda_5) & m_{22}^2 + 3 \lambda_2 \phi_2^2 + \frac{1}{2} \phi_1^2 (\lambda_3 + \lambda_4 + 2 \lambda_5)
	\end{pmatrix},
	\end{aligned}
	\label{neutral mass}
	\end{equation}
	
	\begin{equation}
	\begin{aligned}
	M_{\text{psudo}}^2 = \begin{pmatrix}
	m_{11}^2 + \lambda_1 \phi_1^2 + \frac{1}{2} \phi_2^2 (\lambda_3 + \lambda_4 - 2 \lambda_5) & 2 \phi_1 \phi_2 \lambda_5 \\
	2 \phi_1 \phi_2 \lambda_5 & m_{22}^2 + \lambda_2 \phi_2^2 + \frac{1}{2} \phi_1^2 (\lambda_3 + \lambda_4 - 2 \lambda_5)
	\end{pmatrix},
	\end{aligned}
	\label{pseudo mass}
	\end{equation}
	
	\begin{equation}
	\begin{aligned}
	M_{\pm}^2 = \begin{pmatrix}
	m_{11}^2 + \lambda_1 \phi_1^2 + \frac{1}{2} \phi_2^2 \lambda_3  & \frac{1}{2} \phi_1 \phi_2 (\lambda_4 + 2 \lambda_5) \\
	\frac{1}{2} \phi_1 \phi_2 (\lambda_4 + 2 \lambda_5) & m_{22}^2 + \lambda_2 \phi_2^2 + \frac{1}{2} \phi_1^2 \lambda_3 
	\end{pmatrix},
	\end{aligned}
	\label{charged}
	\end{equation}
	
	where $g_1$ and $g_2$ denote the electroweak gauge couplings and $y_t$ is the top-quark Yukawa coupling. But these corrections can lead to shifts in the vacuum expectation values (VEVs) and the scalar masses. To ensure that the physical properties of the model, such as the VEV of the SM Higgs boson and the Higgs boson mass, remain consistent with their tree-level values, we introduce counterterms. They cancel the unwanted radiative corrections and maintain the stability of the vacuum. The counterterm potential is written as,
	
	\begin{equation}
	V_{CT}(\phi_1,\phi_2) = \delta m_{\phi_1}^2 \phi_1^2 + \delta m_{\phi_2}^2 \phi_2^2 + \delta \lambda_1 \phi_1^4,
	\end{equation}
	
	where $ \delta m_{\phi_1}^2, \delta m_{\phi_2}^2,$ and $\delta \lambda_1$ are the counterterms. These counterterms are determined by renormalization conditions that ensure the tree-level values of the VEV and the scalar masses are preserved,
	
	\begin{equation}
	\frac{\partial V_{CT}}{\partial \phi_1}\bigg|_{\text{VEV}} = - \frac{\partial V_{CW}}{\partial \phi_1}\bigg|_{\text{VEV}}
	\end{equation}
	
	\begin{equation}
	\frac{\partial^2 V_{CT}}{\partial \phi_1^2} \bigg|_{\text{VEV}} = 
	- \left( 
	\frac{\partial^2 V_{CW} \big|_{G^0, G^\pm = 0}}{\partial \phi_1^2} 
	+ \frac{1}{32 \pi^2} \sum_{G = G^0, G^\pm} 
	\left( \frac{\partial m_G^2}{\partial \phi_1} \right)^2 
	\ln \left( \frac{m_{\mathrm{IR}}^2}{Q^2} \right)
	\right) \bigg|_{\text{VEV}},
	\end{equation}
	
	\begin{equation}
	\frac{\partial^2 V_{CT}}{\partial \phi_2^2} \bigg|_{\text{VEV}} = 
	- \left( 
	\frac{\partial^2 V_{CW} \big|_{G^0, G^\pm = 0}}{\partial \phi_2^2} 
	+ \frac{1}{32 \pi^2} \sum_{G = G^0, G^\pm} 
	\left( \frac{\partial m_G^2}{\partial \phi_2} \right)^2 
	\ln \left( \frac{m_{\mathrm{IR}}^2}{Q^2} \right)
	\right) \bigg|_{\text{VEV}},
	\end{equation}

	where $m_{\rm IR}^2$ is an infrared regulator. In Landau gauge the Goldstone masses vanish at the zero-temperature minimum, so their contribution to the second derivatives of $V_{\rm CW}$, proportional to $(\partial m_G^2/\partial\phi_i)^2\ln m_G^2$, is logarithmically divergent. We therefore evaluate $\partial^2 V_{\rm CW}/\partial\phi_i^2$ with the Goldstone modes removed and add their contribution back with $m_G^2$ replaced by $m_{\rm IR}^2$ inside the logarithm. Following \cite{Cline:2011mm}, we set $m_{\rm IR}^2 = m_h^2$.

	\subsection{Finite Temperature Corrections}
	
	At non-zero temperature, interactions of the scalar fields with the surrounding thermal plasma generate additional corrections to the effective potential. The finite-temperature effective potential can be written as,
	
	\begin{equation}
	V_{\text{eff}}(\phi_1, \phi_2, T) = V_0(\phi_1, \phi_2) + V_{\text{CW}}(\phi_1, \phi_2) + V_{CT}(\phi_1, \phi_2) + V_T(\phi_1, \phi_2, T).
	\label{total pot}
	\end{equation}
	
	The one-loop thermal contribution is given by \cite{DolanJackiw1974,Quiros1999},
	
	\begin{equation}
	V_T(\phi_1,\phi_2,T)
	=
	\frac{T^4}{2\pi^2}
	\Bigg[
	\sum_{i\in B}
	n_i J_B
	\left(
	\frac{m_i^2(\phi_1,\phi_2)}{T^2}
	\right)
	-
	\sum_{i\in F}
	n_i J_F
	\left(
	\frac{m_i^2(\phi_1,\phi_2)}{T^2}
	\right)
	\Bigg],
	\label{eq:IDM_thermal_potential}
	\end{equation}
	
	where $J_B$ and $J_F$ are the bosonic and fermionic thermal functions, respectively,
	
	\begin{align}
	J_{B/F}(y)
	&=
	\int_0^\infty dx\,x^2
	\ln\left(
	1\mp e^{-\sqrt{x^2+y}}
	\right).
	\label{eq:IDM_thermal_functions}
	\end{align}
	
	An important feature of the bosonic thermal function is the cubic term in the high-temperature expansion, which is absent in the fermionic function. 
	
	\begin{equation}
	J_B(y)
	=
	-\frac{\pi^4}{45}
	+
	\frac{\pi^2}{12}y
	-
	\frac{\pi}{6}y^{3/2}
	+
	\mathcal{O}(y^2\ln y).
	\label{eq:IDM_highT_expansion}
	\end{equation}
	
	This term causes the second minima at high temperature and eventually creates one of the degenerate minima at non-zero field values at the critical temperature $T_c$. Thus the cubic-term generates a barrier between competing minima of the potential and cause a first order phase transition.

	\subsubsection*{Daisy Resummation}
	
	At high temperature, perturbative calculations fails due to infrared enhancements associated with bosonic Matsubara modes. These contributions are considered through the resummation of ring (daisy) diagrams. In this work, we have considered the \textit{Parwani} prescription \cite{Parwani1992} for the resummation. Resummation of the leading thermal self-energy contributions shifts the field-dependent masses in \autoref{charged}, \autoref{neutral mass} and \autoref{pseudo mass} as:
	
	\begin{equation}
	m^2_{11}(T) = m^2_{11} + c_1 T^2, \quad  m^2_{22}(T) = m^2_{22} + c_2 T^2
	\end{equation}
	
	where the coefficients are\cite{RevModPhys.53.43},
	
	\begin{align}
	c_1 &= \frac{1}{16} (g_1^2 + 3 g_2^2) + \frac{1}{4} y_t^2 + \frac{1}{16}(6 \lambda_1+2\lambda_3+\lambda_4) \nonumber \\
	c_2 &= \frac{1}{16} (g_1^2 + 3 g_2^2) + \frac{1}{4} y_t^2 + \frac{1}{16}(6 \lambda_2+2\lambda_3+\lambda_4).
	\end{align}
	
	For gauge bosons only the longitudinal components gets corrected,
	
	\begin{equation}
	\begin{aligned}
	m_{W_L}^2 &= \frac{g_2^2}{4} (\phi_1^2 + \phi_2^2)+ 2 g_2^2 T^2, \\
	m_{Z_L}^2 &= \frac{g_1^2 + g_2^2}{8} (\phi_1^2 + \phi_2^2) + (g_1^2 + g_2^2)T^2 + \Delta,\\
	m_{\gamma_L}^2 &= \frac{g_1^2 + g_2^2}{8} (\phi_1^2 + \phi_2^2) + (g_1^2 + g_2^2)T^2 - \Delta ,
	\end{aligned}
	\end{equation}
	
	where,
	
	\begin{equation}
	\Delta^2 = \frac{(\phi_1^2 + \phi_2^2 + 8T^2)^2}{64}(g_1^2+g_2^2)^2 - g_1^2 g_2^2 T^2 (\phi_1^2 + \phi_2^2 + 4T^2).
	\end{equation}
	
	At very high temperature the potential is symmetric but as temperature decreses additional minima started developing which leads to a transition towards the electroweak symmetry breaking vacuum at zero temperature. A FOPT occurs when there are two distinct but degenerate minimas of the potential and there is a barrier between the two minimas. At critical temperature, $T_c$,
	
	\begin{equation}
	V_{\mathrm{eff}}
	\left(
	\boldsymbol{\phi}_{\mathrm{false}},T_c
	\right)
	=
	V_{\mathrm{eff}}
	\left(
	\boldsymbol{\phi}_{\mathrm{true}},T_c
	\right), \quad \text{with} \quad 	\boldsymbol{\phi}_{\mathrm{false}}(T_c)
	\neq
	\boldsymbol{\phi}_{\mathrm{true}}(T_c).
	\label{eq:IDM_critical_temp}
	\end{equation}
	
	Here, $\boldsymbol{\phi}_{\mathrm{false}}$ and $\boldsymbol{\phi}_{\mathrm{true}}$ represent the minima associated with the higher and lower temperature phases, respectively. The order parameter associated with this transitions is given by,
	
	\begin{equation}
	v_{\mathrm{EW}}(T)
	=
	\sqrt{\phi_1^2(T)+\phi_2^2(T)}.
	\label{eq:IDM_EW_order_parameter}
	\end{equation}
	
	We can define the transition strength as, 
	
	\begin{equation}
	\xi_c
	=
	\frac{v_c}{T_c},
	\qquad
	v_c=
	v_{\mathrm{EW}}^{\mathrm{true}}(T_c).
	\label{eq:IDM_FOPT_strength}
	\end{equation}
	
	For Strong first order phase transition (SFOPT) we require this strength to be,
	
	\begin{equation}
	\xi_c\gtrsim1
	\label{eq:IDM_strong_FOPT}
	\end{equation}
	
	\begin{figure}[H]
		\centering
		\includegraphics[width=0.3\textwidth]{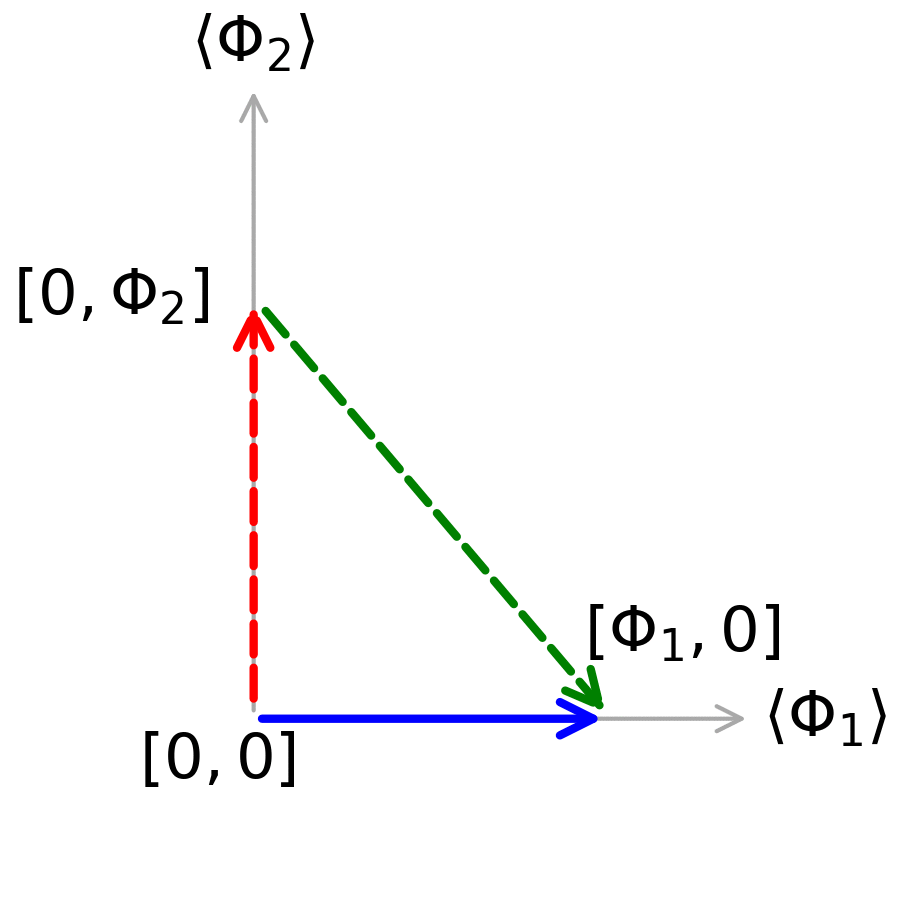}
		\caption{Schematic diagram of possible phase transition directions in case of IDM}
		\label{ptsteps}
	\end{figure}

	We have investigated the finite-temperature vacuum structures using \texttt{PhaseTracer} \cite{Athron:2020sbe}. We have looked for one-step and two-step transitions between the phases, which is shown schematically in \autoref{ptsteps}. The parameter we have used for the dark matter study explained in \autoref{DM} cannot produce strong first-order phase transitions as their mass spectra is very compressed and their couplings are also in a small range. That it why for the FOPT analysis we have used the following range of parameters without fixing any mass splitting for our scan and latter we shall convolute the two parameter regions in \autoref{results}:
	
	\begin{align}
	m_{H^0} &: [50,3000] \text{ GeV}, 
	&\qquad m_{A^0} &: [50,3000] \text{ GeV},
	&\qquad m_{H^\pm} &: [50,3000] \text{ GeV},\nonumber \\
	\lambda_1 &: 0.13,
	&\qquad \lambda_L &: [-1.47,\,4\pi],
	&\qquad \lambda_2 &: \left[0.001,\,\frac{4\pi}{3}\right]\nonumber
	\end{align}

	\begin{figure}[t]
		\centering
		\includegraphics[width=0.5\textwidth]{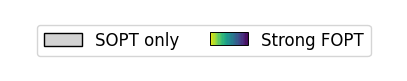}
		\mbox{
			\subfigure[]{\includegraphics[width=0.33\textwidth]{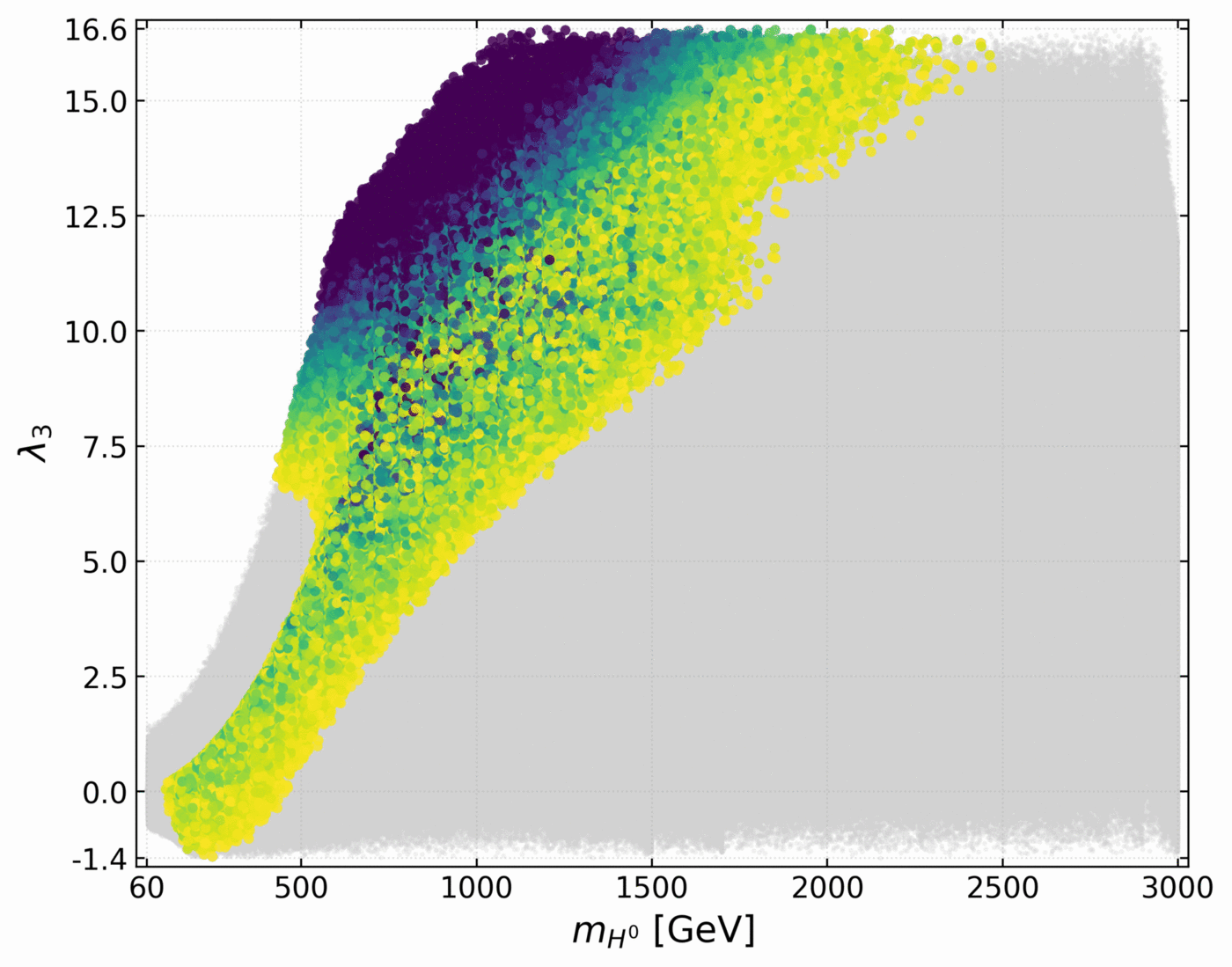}\label{FOPT-l3}}
			\quad
			\subfigure[]{\includegraphics[width=0.33\textwidth]{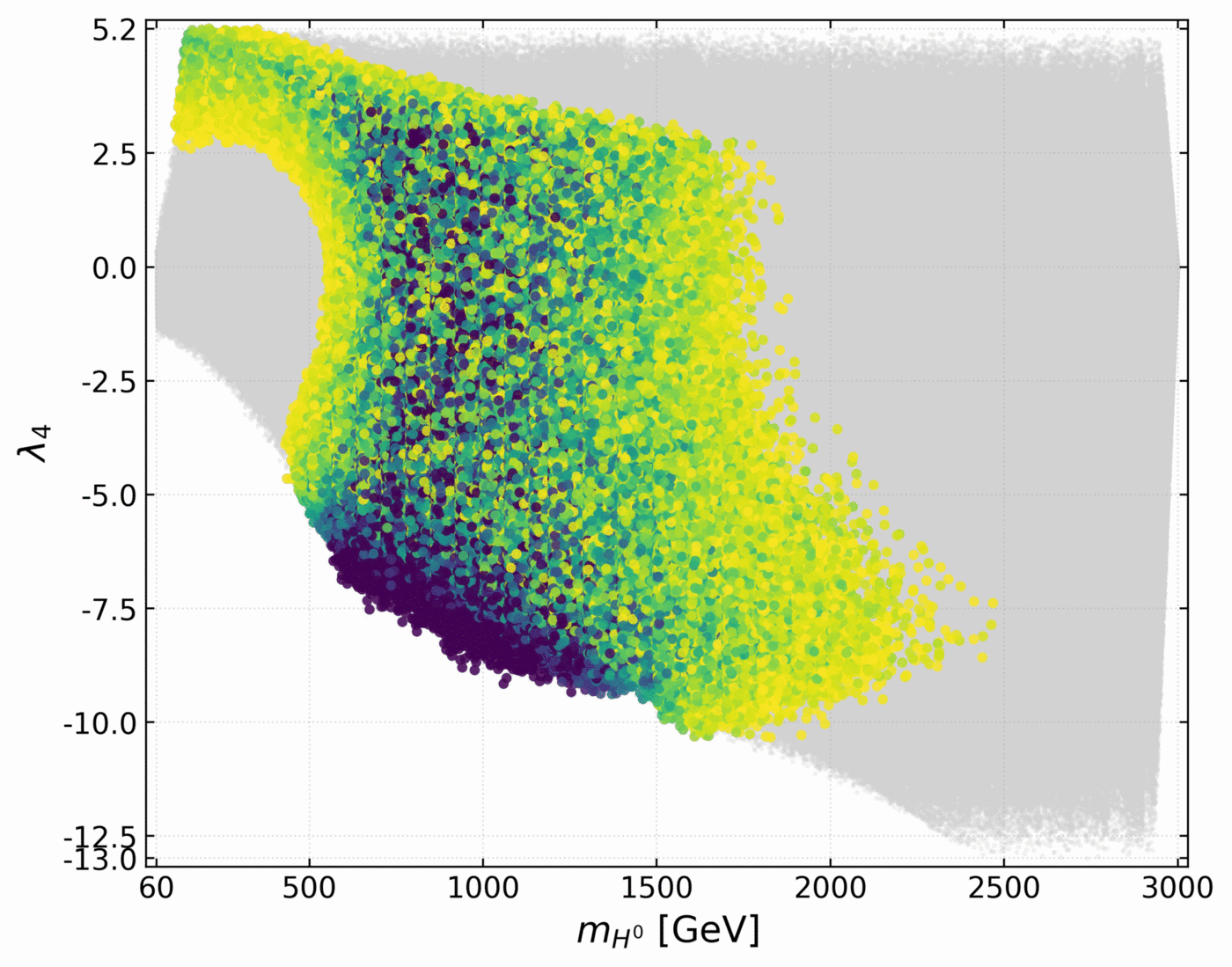}\label{FOPT-l4}}
			\quad
			\subfigure[]{\includegraphics[width=0.33\textwidth]{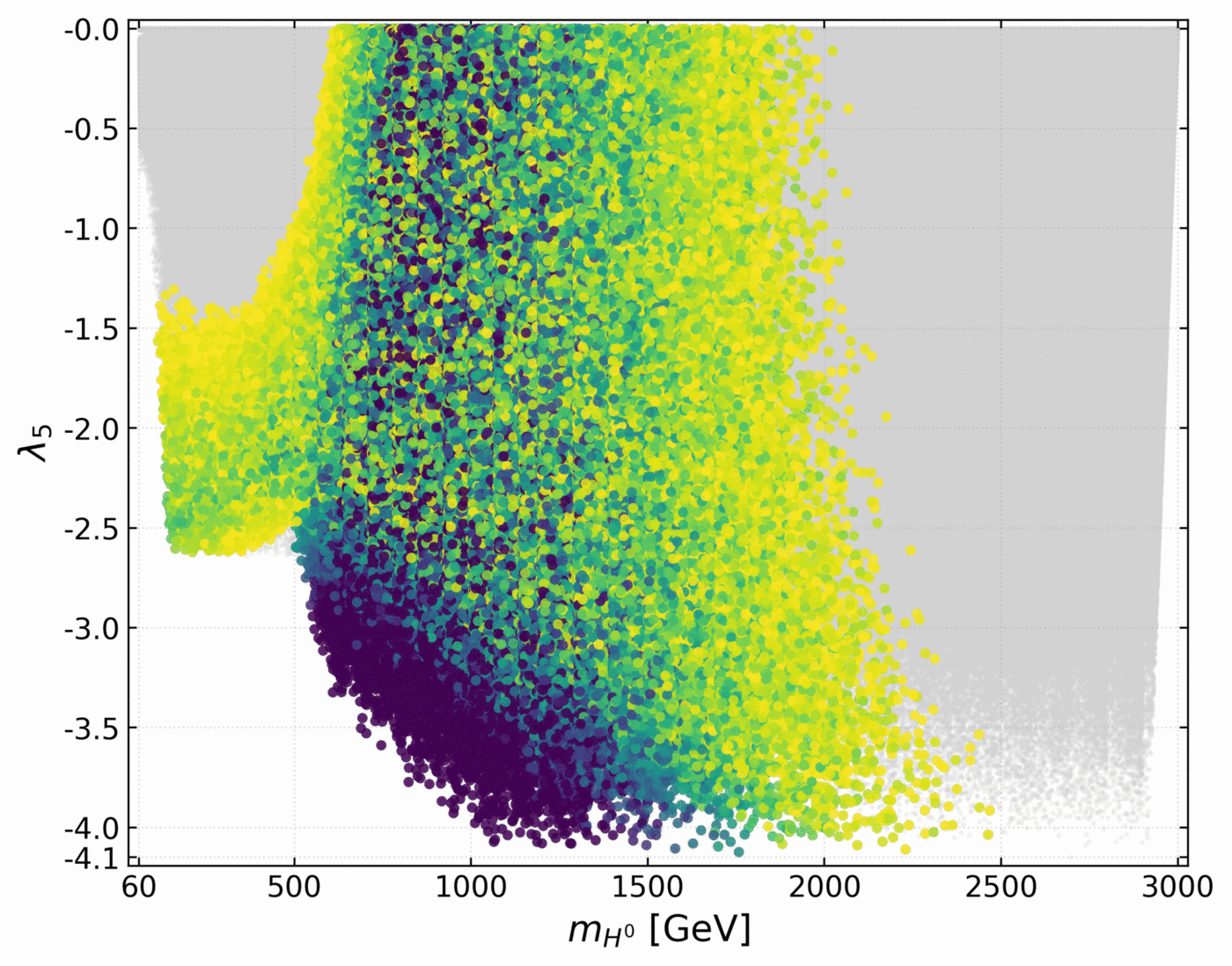}\label{FOPT-l5}}
		}
		\mbox{
			\subfigure[]{\includegraphics[width=0.35\textwidth]{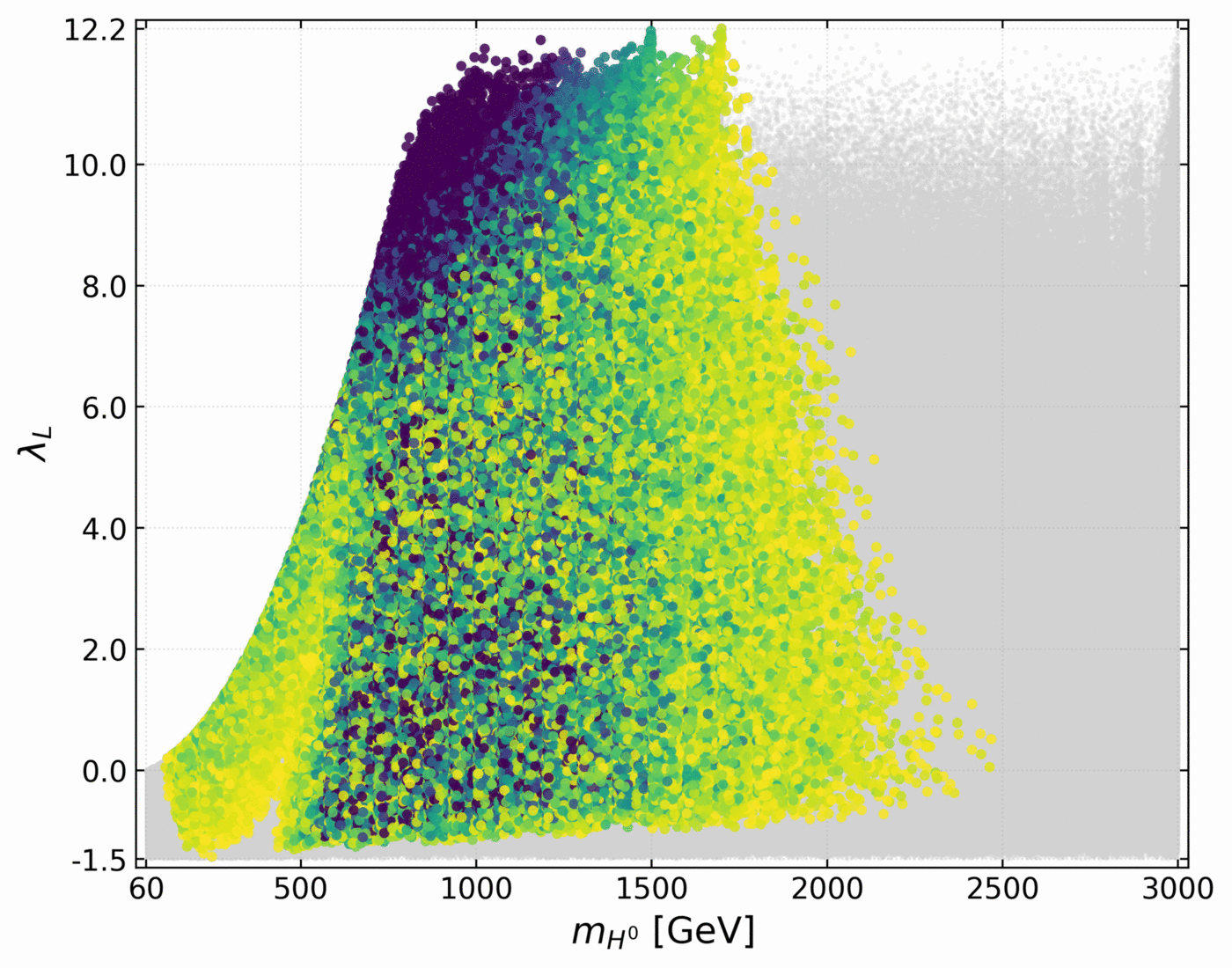}\label{FOPT-lL}}
			\hspace{0.5cm}
			\subfigure[]{\includegraphics[width=0.35\textwidth]{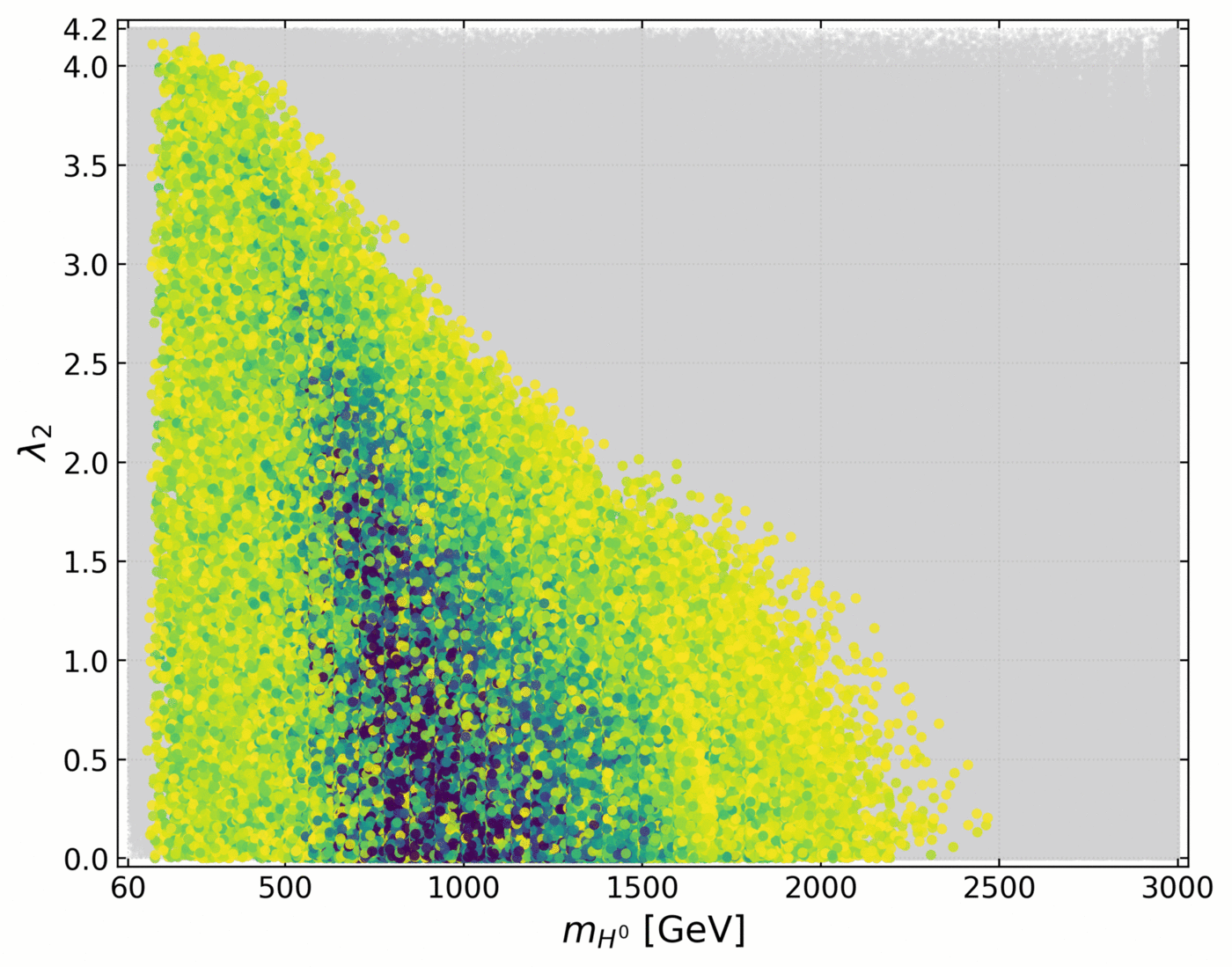}\label{FOPT-l2}}
			\hspace{0.7cm}
			\raisebox{0.01\textwidth}{
				\includegraphics[width=0.4\textwidth,height=0.3\textwidth,keepaspectratio]
				{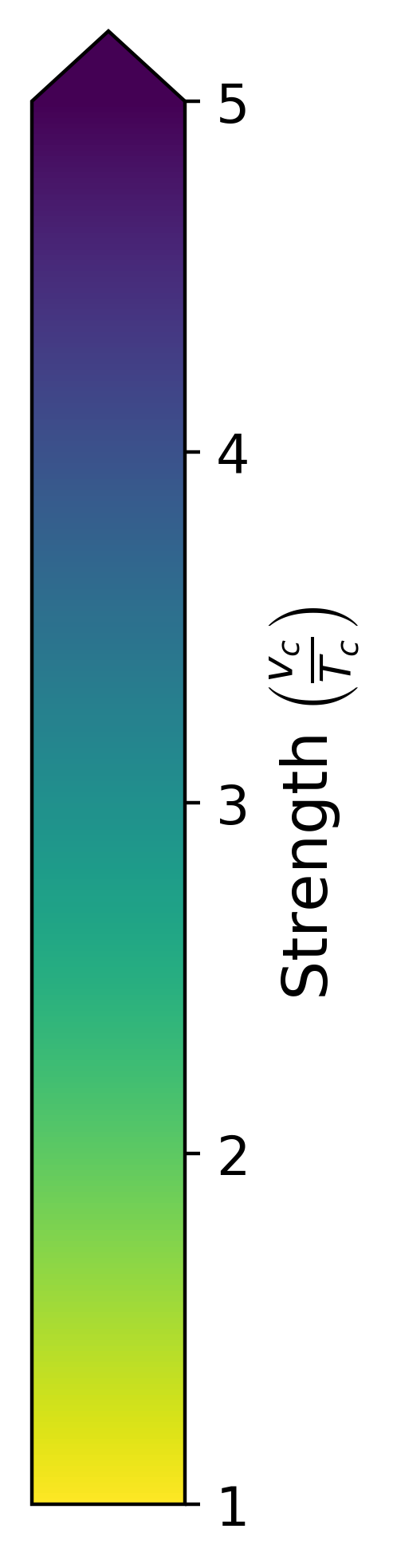}
			}
		}
		\caption{Points with a strong first-order electroweak phase transition, $v_c/T_c\geq1$, in the planes of $m_{H^0}$ versus (a) $\lambda_3$, (b) $\lambda_4$, (c) $\lambda_5$, (d) $\lambda_L=(\lambda_3+\lambda_4+2\lambda_5)$ and (e) $\lambda_2$, colour-coded by the transition strength $v_c/T_c$. Grey points (SOPT) have no strong first-order transition: a crossover, a second-order or a weak first-order transition with $v_c/T_c<1$. The phase structure is computed with \texttt{PhaseTracer}~\cite{Athron:2020sbe}.}
		\label{FOPT-plots}
	\end{figure}
	
	In \autoref{FOPT-plots} we have shown the strong FOPT points in the planes of $m_{H^0}$ versus $\lambda_3$, $\lambda_4$, $\lambda_5$, $\lambda_L$ and $\lambda_2$, colour-coded by $v_c/T_c$ (darker, blue-purple colours correspond to stronger transitions), on top of all other scanned points (a crossover, a second-order or a weak first-order transition with $v_c/T_c<1$) (grey). The strong FOPT points are below $m_{H^0}\lesssim2.5$~TeV with the strongest transition found for $m_{H^0}\simeq0.7$-$1.3$~TeV. Above $m_{H^0}\simeq 2.5$~TeV no strong FOPT is found. For such heavy states the inert scalars are Boltzmann suppressed in the plasma. Their thermal contribution scales as $(m/T)^{3/2}e^{-m/T}$ and becomes negligible for $m/T\gg 1$. Moreover, with the portal couplings bounded by perturbativity and unitarity, their masses are dominated by the field-independent term $m_{22}^2$, so they no longer generate the cubic term that produces the thermal barrier. The inert sector then decouples and the potential approaches that of the Standard Model, which does not support a strong FOPT. From \autoref{FOPT-l3} we can say that the strong FOPT points form a band whose lower edge rises steeply with $m_{H^0}$. As the $H^0$ becomes heavier larger the portal coupling needed to keep the inert contribution to the barrier. For a given mass, the transition is strongest at the largest $\lambda_3$ along the upper edge limit of the band. For fixed $\lambda_3$ the strength decreses with increase in mass. In \autoref{FOPT-l4} we can see that at low mass range the strong FOPT points lie at positive $\lambda_4$ while above $m_{H^0}\simeq500$ GeV they occur for larger negative values down to $\lambda_4\simeq -10$. The strongest transitions occur at the most negative $\lambda_4$ for $m_{H^0}\simeq 0.5-1.2$ TeV. \autoref{FOPT-l5} shows that all the strong FOPT points have $\lambda_5<0$ as $m_{A^0}>M_{H^0}$. At lower masses the strength is moderate, but at higher masses the strongest transitions are found at the most negative values of $\lambda_5$ corresponding to larger splitting between the neutral Higgs bosons. \autoref{FOPT-lL} shows that the DM-Higgs coupling $\lambda_L$ follows the pattern of $\lambda_3$ and we see strong FOPTs are preferring larger values $\lambda_L \simeq 8-12$ for $m_{H^0} \simeq 0.8-1.5$ TeV, which may be ruled out by the direct detection experiments like LZ \cite{ATLAS:2022tnm}. However, the strong transitions are also possible over the whole mass range with small $|\lambda_L|\lesssim1$ because of the cancellation between $\lambda_3$ and $\lambda_4 + 2 \lambda_5$. Finally, the \autoref{FOPT-l2} tells that for lower masses we need higher value of the inert self coupling for strong FOPT, whereas for high mass region small $\lambda_2$ is needed. The strongest transitions are found at small $\lambda_2 \lesssim 1.5$. A larger $\lambda_2$ increases the Debye masses of the inert scalars which screens their cubic contributions and weakens the transition. Hence, a strong electroweak phase transition in the IDM requires large portal couplings between the inert and the Higgs doublet, particularly large $\lambda_3$ and large negative $\lambda_{4,5}$ together with a small inert self coupling $\lambda_2$.

	
	\section{Bounds from the LHC}\label{Coli}
	
	We have scan total $\sim 4.4$ million parameter points, out of which $\sim 3$ lakh features a strong FOPT, with the run-2 searches at the LHC at $\sqrt{s}=13$ TeV. In the parameter region considered the neutral scalar $H^0$ is the lightest and the dark matter candidate while $A^0$ and $H^\pm$ decay through off-shell or on-shell gauge bosons, $A^0\to H^0 Z^{(*)}$ and $H^\pm\to H^0 W^{\pm(*)}$. The analysis combines a fast reinterpretation with \texttt{SModelS 3.2.1} \cite{Altakach:2024jwk} with a full detector-level recast with \texttt{CheckMATE2} \cite{Dercks:2016npn}. We have considered the seven pair-production modes,
	
	$$
	pp \to H^0A^0,\; H^0H^\pm,\; A^0H^\pm,\; H^+H^-,\; A^0A^0 .
	$$
	
\begin{figure}[htbp]
		\centering
		\subfigure[]{%
			\begin{tikzpicture}[scale=0.9, transform shape]
			\begin{feynman}
			\vertex (q1) at (0, 1.1) {$q$};
			\vertex (q2) at (0,-1.1) {$\bar q$};
			\vertex (v1) at (1.3, 0);
			\vertex (v2) at (2.9, 0);
			\vertex (s1) at (4.2, 1.1) {$H^0,\ H^+$};
			\vertex (s2) at (4.2,-1.1) {$A^0,\ H^-$};
			\diagram*{ (q1) -- [fermion] (v1) -- [fermion] (q2),
				(v1) -- [boson, edge label=$Z/\gamma$] (v2),
				(v2) -- [scalar] (s1), (v2) -- [scalar] (s2) };
			\end{feynman}
			\end{tikzpicture}\label{LHC-diag-Z}}
		\quad
		\subfigure[]{%
			\begin{tikzpicture}[scale=0.9, transform shape]
			\begin{feynman}
			\vertex (q1) at (0, 1.1) {$q$};
			\vertex (q2) at (0,-1.1) {$\bar q'$};
			\vertex (v1) at (1.3, 0);
			\vertex (v2) at (2.9, 0);
			\vertex (s1) at (4.2, 1.1) {$H^\pm$};
			\vertex (s2) at (4.2,-1.1) {$H^0,\ A^0$};
			\diagram*{ (q1) -- [fermion] (v1) -- [fermion] (q2),
				(v1) -- [boson, edge label=$W^\pm$] (v2),
				(v2) -- [scalar] (s1), (v2) -- [scalar] (s2) };
			\end{feynman}
			\end{tikzpicture}\label{LHC-diag-W}}
		\quad
		\subfigure[]{%
			\begin{tikzpicture}[scale=0.9, transform shape]
			\begin{feynman}
			\vertex (g1) at (0, 1.1) {$g$};
			\vertex (g2) at (0,-1.1) {$g$};
			\vertex [crossed dot] (v1) at (1.3, 0) {};
			\vertex (v2) at (2.9, 0);
			\vertex (s1) at (4.2, 1.1) {$H^+,\ A^0$};
			\vertex (s2) at (4.2,-1.1) {$H^-,\ A^0$};
			\diagram*{ (g1) -- [gluon] (v1) -- [gluon] (g2),
				(v1) -- [scalar, edge label=$h^{*}$] (v2),
				(v2) -- [scalar] (s1), (v2) -- [scalar] (s2) };
			\end{feynman}
			\end{tikzpicture}\label{LHC-diag-ggF}}
		\caption{Leading-order production of inert-scalar pairs at the LHC: (a) neutral-current and (b) charged-current Drell-Yan, which depend only on gauge couplings, and (c) gluon fusion through
			an off-shell Higgs boson proportional to $\lambda_3^2$ for $H^+H^-$ and $\lambda_S^2$ for $A^0A^0$.}
		\label{LHC-diagrams}
	\end{figure}
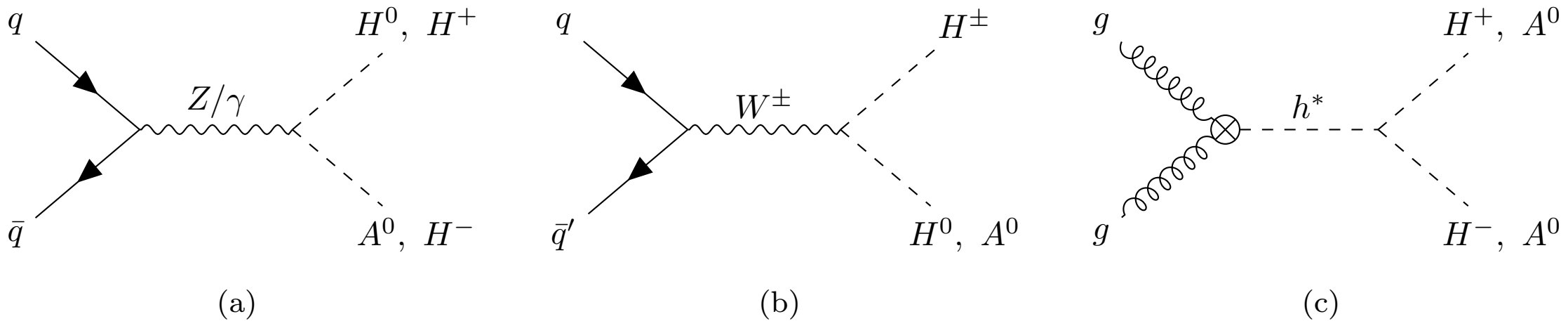

	The first three proceed through s-channel $Z/W/\gamma$ exchange (Drell-Yan) and at leading order depends only on the masses of the produced scalars. Additionally, gluon fusion through an off-shell Higgs boson contribute to $H^+H^-$ and it is the only source of $A^0A^0$, these contributions scale as $\lambda_3^2$ and $\lambda_S^2$,  respectively as shown in \autoref{LHC-diagrams}. 
	
	Leading order cross-sections were computed using \texttt{MadGraph\_aMC@NLO 2.9} \cite{Alwall:2014hca}. A point can only be probed by a run-2 search if its total production cross-section is sizeable. At $\mathcal{L}=139~\text{fb}^{-1}$, $\sigma_\text{tot}=0.1$~fb corresponds to about 14 produced events without the branching ratios and selection efficiencies, which is below the reach of any search considered here. So, the points with $\sigma_\text{tot}<0.1$ fb are classified as allowed without further simulations. Further, every reachable point was processed with \texttt{SModelS 3.2.1} and its official database \cite{Altakach:2024jwk}. The input SLHA files contain the cross-sections of all the production channels as well the decay tables of $A^0$ and $H^\pm$. When $H^\pm$ and $H^0$ are nearly degenerate, the decay $H^\pm\to H^0 W^{\pm *}$ proceeds through a far off-shell $W^\pm$, and the appropriate description of the final state depends on the mass splitting $\Delta m\equiv m_{H^\pm}-m_{H^0}$. Below we distinguish three regimes as follows:
	
	\begin{enumerate}
		\item[(i)] $\Delta m<m_{\pi^\pm}\simeq 139.6$~MeV : The hadronic channel is kinematically closed and only the three-body leptonic decays $H^\pm\to H^0\ell^\pm\nu_\ell$ are open, with $\ell=e,\mu$. In the limit $\Delta m\ll m_{H^0}$ the width per lepton flavour is,
		
		\begin{equation}
		\Gamma(H^\pm\to H^0\ell^\pm\nu_\ell)\simeq\frac{G_F^2\,\Delta m^5}{30\pi^3}\,,
		\label{eq:Gamma_lep}
		\end{equation}
		
		which is strongly suppressed. In this regime $H^\pm$ typically traverses the whole detector and is constrained by searches for heavy charged long-lived particles.
		
		\item[(ii)] $m_{\pi^\pm}<\Delta m\lesssim 1.5$~GeV : The invariant mass of the virtual $W$ is too small for a partonic description $W^*\to q\bar q'$, and the hadronic decay is dominated by the exclusive two-body mode $H^\pm\to H^0\pi^\pm$, with width, 
		
		\begin{equation}
		\Gamma(H^\pm\to H^0\pi^\pm)=\frac{G_F^2|V_{ud}|^2 f_\pi^2\,\big(m_{H^\pm}^2-m_{H^0}^2\big)^2}{8\pi\,m_{H^\pm}^2}\;p_\pi\,,
		\label{eq:Gamma_pi}
		\end{equation}
		
		where $f_\pi\simeq130.2$~MeV, $|V_{ud}|\simeq0.974$, and
		
		\begin{equation}
		p_\pi=\frac{\lambda^{1/2}\big(m_{H^\pm}^2,\,m_{H^0}^2,\,m_{\pi^\pm}^2\big)}{2\,m_{H^\pm}}
		\end{equation}
		
		is the pion momentum in the $H^\pm$ rest frame, with $\lambda(a,b,c)=a^2+b^2+c^2-2ab-2ac-2bc$. Since $p_\pi\to0$ at threshold, \autoref{eq:Gamma_pi} becomes zero continuously as
		$\Delta m\to m_{\pi^\pm}$. The lower part of this regime therefore gives rise to disappearing-track signatures, since the soft pion is not reconstructed.
		
		\item[(iii)] $\Delta m\gtrsim1.5$~GeV : Multi-hadron final states become accessible and their sum is well described by the inclusive partonic decay $W^*\to q\bar q'$, which we use together with the leptonic channels.
	\end{enumerate}
	
	The value of $1.5$ GeV is a matching point between two approximations, not a physical threshold. Below $\mathcal{O}(1)$~GeV the hadronic final state is dominated by a few exclusive channels. For $m_{H^\pm}-m_H^0 = 0.15,\,0.2,\,0.3$~GeV we obtain $c\tau \simeq 44,\,9.5,\,2.2$~cm. \texttt{SModelS} treats such states with its long lived particle results. A point is considered excluded by \texttt{SModelS} if the largest observed ratio $r_{\max}\geq 1$, where $r=\sigma\times\mathrm{BR}/\sigma_{95}$ for upper-limit results and
	$r=\sigma\times\mathrm{BR}\times\epsilon/\sigma^{\rm vis}_{95}$ for efficiency-map results, with $\epsilon$ the signal efficiency and $\sigma_{95}$ ($\sigma^{\rm vis}_{95}$) the observed 95\% CL upper limit on the (visible) cross section.
	
	But \texttt{SModelS} has limited coverage of the inert doublet topologies. It does not contain compressed spectra with off-shell decays. We therefore perform a full recast with \texttt{CheckMATE2} \cite{Dercks:2016npn} which uses \texttt{PYTHIA 8.2} \cite{Sjostrand:2014zea} for showering and hadronization and \texttt{DELPHES 3} \cite{deFavereau:2013fsa} for the detector simulation. For each point and signal region (SR) the expected signal is $N=\sum_i\sigma_i\,\varepsilon_i\,\mathcal{L}$, summed over the simulated processes $i$, with $\varepsilon_i$ the efficiency of the corresponding sample in the point's cell. In \texttt{CheckMATE}, each signal region (SR) is characterised by the ratios
	
	\begin{equation}
	r = \frac{N}{N_{95}^{\rm obs}}, \qquad
	r^{\rm exp} = \frac{N}{N_{95}^{\rm exp}},
	\label{eq:r_checkmate}
	\end{equation}
	
	where $N$ is the number of signal events predicted in that SR after all selection cuts, and $N_{95}^{\rm obs}$ ($N_{95}^{\rm exp}$) is the observed (expected) model-independent 95\%~C.L.\ upper limit on the number of signal events. For each analysis, the SR with the largest expected ratio $r^{\rm exp}$, i.e.\ the one with the best expected sensitivity, is selected. The point is then excluded if the observed ratio of this SR satisfies $r\geq1$, that is, if the predicted signal reaches or exceeds the observed upper limit $N_{95}^{\rm obs}$.
	
	We have also considered the bound on invisible Higgs decays, BR($h \rightarrow$ inv) $< 0.107$ \cite{ATLAS:2023tkt}, where $h \rightarrow H^0 H^0$ and $h \rightarrow A^0 A^0$ (when open) are counted as invisible. This excluded many points with $m_{H^0} < m_h/2$. We have considered much stronger  bound from ATLAS for the analysis compared to  much weaker bound from CMS  BR($h \rightarrow$ inv) $< 0.15$ \cite{CMS:2023sdw}. The final exclusion result and which analysis excludes how many points have been shown in \autoref{tab:lhc:analyses} and \autoref{tab:lhc:summary} respectively. A point is excluded if either tool excludes it, i.e.\ if $r_{\rm LHC}=\max(r_{\textsc{SModelS}},\,r_{\textsc{CheckMATE}})\geq1$. 
	
	\begin{table}[H]
		\centering
		\begin{tabular}{lrrrrrr}
			\toprule
			Class & Points & $h\to$ inv. excluded & Reachable & \multicolumn{3}{c}{LHC excluded} \\
			\cmidrule(lr){5-7}
			&        & (BR $<0.107$)\cite{ATLAS:2023tkt}    &  by LHC   & SModelS & CheckMATE & total \\
			\midrule
			All             & 4\,464\,839 & 3\,425 & 1\,036\,635 & 2\,202 & 264 & 2\,466 \\
			Strong FOPT     &   319\,955  &    638 &   130\,604  &    301 &   0 &    301 \\
			Not strong FOPT  & 4\,144\,884 & 2\,787 &   906\,031  & 1\,901 & 264 & 2\,165 \\
			\bottomrule
		\end{tabular}
		\caption{Effect of the collider constraints on the scan. Reachable denotes
			$\sigma_\text{tot}>0.1$~fb.}
		\label{tab:lhc:summary}
	\end{table}
	
	\begin{table}[H]
		\centering
		\begin{tabular}{llllrl}
			\toprule
			Experiment & Search & Ref. & Data & Excluded & $m_{H^0}$ [GeV] \\
			\midrule
			$^*$ATLAS & heavy long-lived charged particles & \cite{ATLAS:2019gqq} & 36.1~fb$^{-1}$ & 1\,725  & 144-602 \\
			$^*$ATLAS & disappearing tracks                & \cite{ATLAS:2017oal} & 36.1~fb$^{-1}$ &   477    & 100-245 \\
			$^\#$ATLAS & 3 leptons $+\,E_T^\text{miss}$     & \cite{ATLAS:2021moa} & 139~fb$^{-1}$  &   132    & 50-69 \\
			$^\#$ATLAS & compressed, soft leptons $+\,E_T^\text{miss}$ & \cite{ATLAS:2019lng} & 139~fb$^{-1}$ & 128 & 50-92 \\
			$^\#$ATLAS & monojet                            & \cite{ATLAS:2021kxv} & 139~fb$^{-1}$  &     1    & 51 \\
			$^\#$CMS   & monojet / mono-$V$                 & \cite{CMS:2021snz}   & 137~fb$^{-1}$  &     3    & 53-83 \\
			\bottomrule
		\end{tabular}
		\caption{Analyses responsible for the exclusions, with the number of excluded points and the range of $m_{H^0}$ they cover. * are excluded from \texttt{SModelS} and \# excluded from \texttt{CheckMATE}}
		\label{tab:lhc:analyses}
	\end{table}

	Two distinct regions are excluded. The first consists of nearly degenerate $H^\pm$ and $H^0$. For $\Delta m=m_{H^\pm}-m_{H^0}<m_{\pi^\pm}$ the charged scalar traverses the detector and these points are excluded up to $m_{H^0}\simeq600$~GeV by the ATLAS search for heavy charged long-lived particles~\cite{ATLAS:2019gqq}. For $m_{\pi^\pm}<\Delta m\lesssim0.4$~GeV, $H^\pm$ decays inside the tracker and these points are excluded by the disappearing-track search~\cite{ATLAS:2017oal}. The second region consists of light, compressed spectra with $m_{H^0}\simeq50$-$90$~GeV, excluded by trilepton~\cite{ATLAS:2021moa}, soft-lepton~\cite{ATLAS:2019lng} and monojet searches \cite{ATLAS:2021kxv,CMS:2021snz}. Points with $m_{H^0}\simeq60$~GeV that satisfy both the strong-FOPT and the dark-matter constraints (as explained in \autoref{results}) nevertheless remain allowed. They lie in the Higgs-funnel region, $m_{H^0}\simeq m_h/2$, where resonant annihilation through $s$-channel Higgs exchange gives observed relic abundance for very small $|\lambda_L|$. Unlike the excluded compressed points, these points have $A^0$ and $H^\pm$ substantially heavier than $H^0$, as required by the large portal couplings that drive the strong transition. Their Drell-Yan production cross sections are therefore small, and their decay products are too energetic to fall into the signal regions of the soft-lepton and compressed-spectrum searches that constrain the light region.
	
	
	\section{Combined analysis and results}\label{results}
	
\begin{figure}[H]
		\centering
		\includegraphics[width=0.45\textwidth]{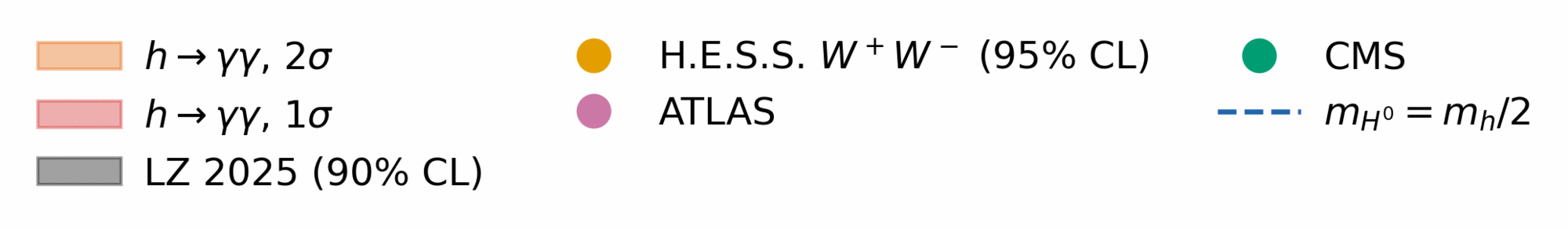}\\[2pt]
		\subfigure[]{\includegraphics[width=0.49\textwidth]{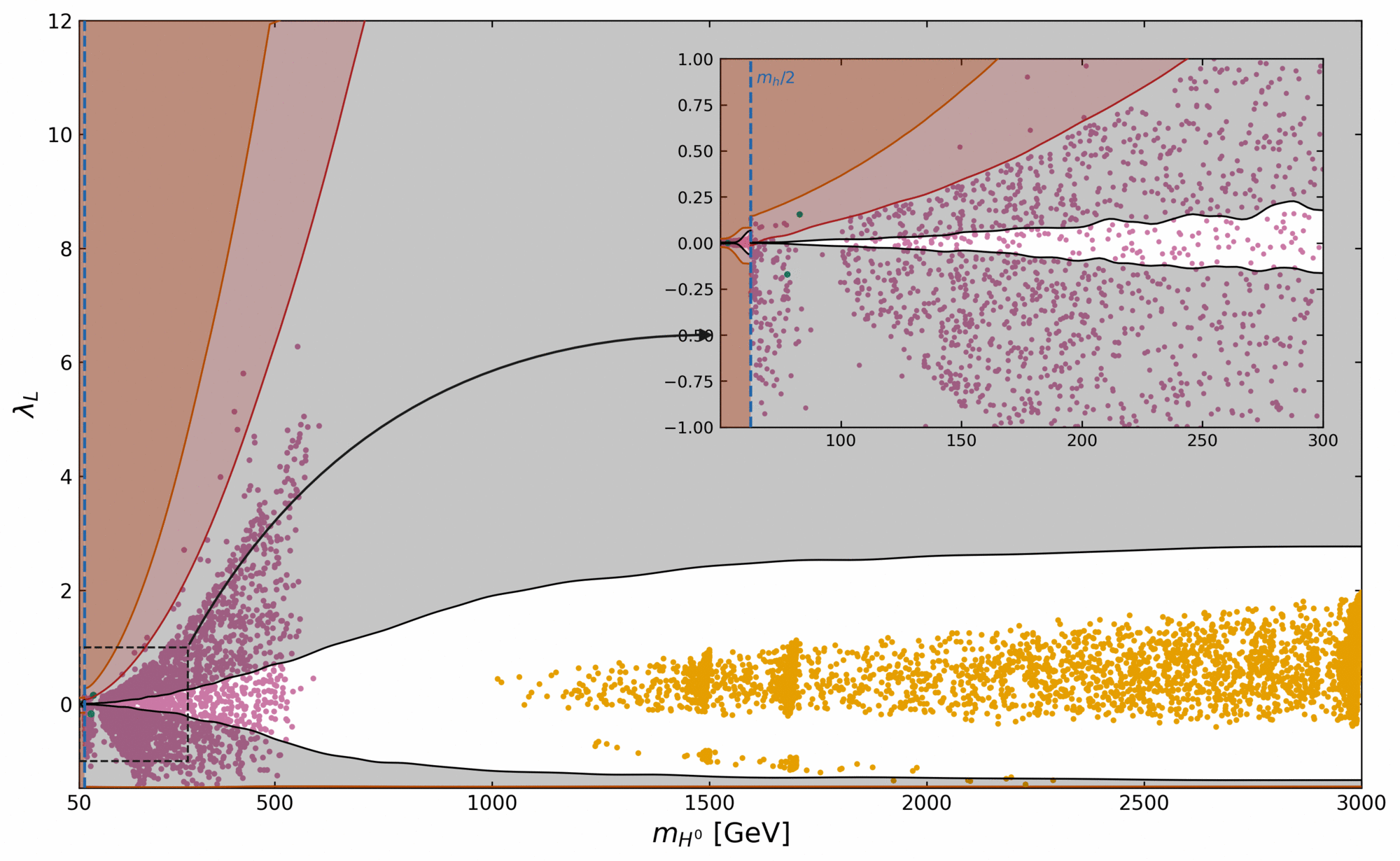}\label{Combined-relic}}
		\hfill
		\subfigure[]{\includegraphics[width=0.49\textwidth]{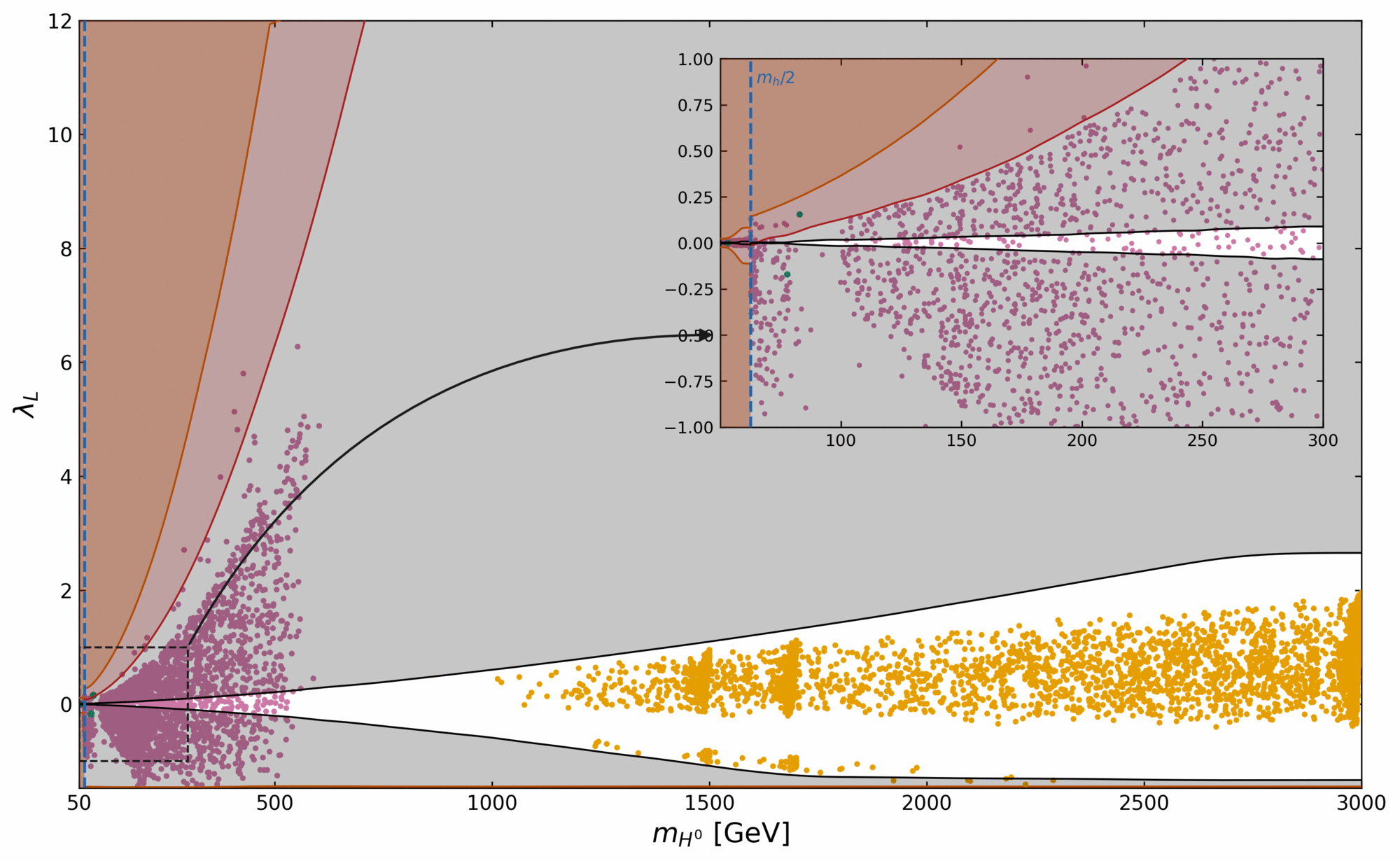}\label{Combined-min1}}
		\caption{Combined constraints in the $(m_{H^0},\lambda_L)$ plane. Shaded regions are excluded by the ATLAS measurement of the $h\to\gamma\gamma$ signal strength at $1\sigma$ (red) and $2\sigma$ (orange) and by LZ 2025 (90\% C.L., grey), applied to $\xi_H\,\sigma_{\rm SI}$. Amber points are excluded by H.E.S.S.\ ($W^+W^-$), applied to $\xi_H^2\langle\sigma v\rangle$; Fermi-LAT excludes no point. Points excluded by the LHC searches are shown in pink (ATLAS) and green (CMS). The dashed blue line marks $m_{H^0}=m_h/2$, below which the decay $h\to H^0H^0$ is open, and the inset zooms into the low-mass region. Both panels use the thermal relic fraction $\xi_H=\min(\Omega_{H^0}h^2/0.120,\,1)$. (a)~All points. (b)~Only points for which $H^0$ makes up at least $1\%$ of the dark matter, $\xi_H\geq0.01$, i.e.\ $\Omega_{H^0}h^2\geq1.2\times10^{-3}$. The LZ bound on $\lambda_L$ is considerably stronger in (b)}
		\label{Combined-plot}
	\end{figure}

	Now, we have applied all the constraints discussed above simultaneously on the parameter space and identify the regions of parameter space that survive. \autoref{Combined-plot} shows the allowed parameter space in the $m_{H^0}$-$\lambda_L$ plane after imposing the dark-matter relic abundance, direct and indirect detection limits, and collider bounds, over the full scanned range $m_{H^0}=50$~GeV-$3$~TeV. Here $\lambda_L$ is the effective coupling of the dark matter to the SM-like Higgs boson. It controls the dark-matter annihilation and direct-detection rates and, for $m_{H^0}<m_h/2$, the invisible Higgs decay $h\to H^0H^0$, whose width scales as $\lambda_L^2$. The red and orange regions correspond to points whose $h\to\gamma\gamma$ signal strength lies outside the $1\sigma$ and $2\sigma$ ranges of the ATLAS measurement, respectively. Since the diphoton rate is modified by the charged-scalar loop through the $hH^+H^-$ coupling $\lambda_3$, rather than by $\lambda_L$, these regions are a projection onto this plane. The grey shaded region is the constraint from LZ 2025 90\% limit on the spin independent scattering cross-section rescaled by the relic fraction $\xi_H$. The indirect detection and collider constraints depend on several parameters at once so they cannot be translated into a single boundary in this plane. So they are shown as excluded points: amber points are excluded by H.E.S.S. $W^+W^-$ 95\% CL, while pink and green points are excluded by ATLAS and CMS searches at the LHC, respectively. None of the points are excluded by FermiLAT data. The two panels differ only in the treatment of the relic fraction: in \autoref{Combined-relic} every point carries its thermal fraction $\xi_H$ and $H^0$ can at least make up 0.1\% of the total dark matter, whereas in \autoref{Combined-min1} $H^0$ is assumed to make up atleast 1\% of the dark matter. For the second case the LZ gives more constraint which is expected. This also conveys that if we demand $100\%$ dark matter most of the parameter space will be ruled out by LZ.
	
	One of the most important feature of both panels is the abrupt change of the allowed region at $m_{H^0} = m_h/2$, marked by the dashed blue line and showed in the insets. Below this mass the $h \rightarrow H^0 H^0$ decay is kinematically allowed, but Higgs to invisible decay constraints it with upper bound on branching ratio and confines $\lambda_L$ to a very narrow strip around zero, $|\lambda_L|\lesssim 10^{-2}$. Above $m_h/2 \simeq 62$ GeV this channel is closed and the allowed range of $\lambda_L$ expands. The charged scalar $H^\pm$ contributes to the loop induced $h \rightarrow \gamma \gamma$ decay which depends on the coupling $\lambda_3$ as we have already shown in \autoref{hggATLAS} of \autoref{hgg} and also reflected in \autoref{Combined-plot} in $\lambda_L-m_{H^0}$ plane with $1\sigma$ (red) and $2\sigma$ (orange) constraints. As, $\lambda_L$ depends on $\lambda_3$ the measured signal strength constraints the allowed value of $\lambda_L$ for a given $m_{H^0}$. The effect is maximum in the low mass region where $H^\pm$ is light and its contribution to the loop is large and it weakens as $m_{H^0}$ and hence $m_{H^\pm}$ grows. The $1 \sigma$ constraints is more restrictive than the $2\sigma$ one and removes a significant part of the low-mass region. Whereas, the LZ limit excludes large values of $|\lambda_L|$ and it is the most dominant constraint over most of the mass range. It is strongest where the relic abundance reached the correct relic density ($\Omega_{\rm H^0} h^2=\Omega_{\rm DM}$), which for IDM near the Higgs resonance mass and for heavy nearly degenerate inert scalar masses. The comparison of the two panels illustrates how sensitive the direct detection bound on $\lambda_L$ is to the assumption of the abundance of the dark matter below the observed value. The H.E.S.S. search excludes only a tiny fraction of our points and that also at high mass range. FermiLAT which is sensitive to the low mass range does not exclude any of our points. Indirect detection hence play a minor role once the relic fraction is taken into account. For the case where $H^0$ makes up most of the dark matter it gives maximum constraint. If we consider $H^0$ makes up the whole dark matter then the strongest constraint from LZ gives the allowed range $|\lambda_L|\leq 0.29$, which is very much relaxed for our case which will be discussed in \autoref{tab:fopt_ranges}. The points excluded by the other LHC searches (pink for ATLAS and green for CMS) fall into two regions already explained in \autoref{Coli}.
	
	\begin{figure}[H]
		\centering
		\mbox{
			\subfigure[]{\includegraphics[width=0.43\textwidth]{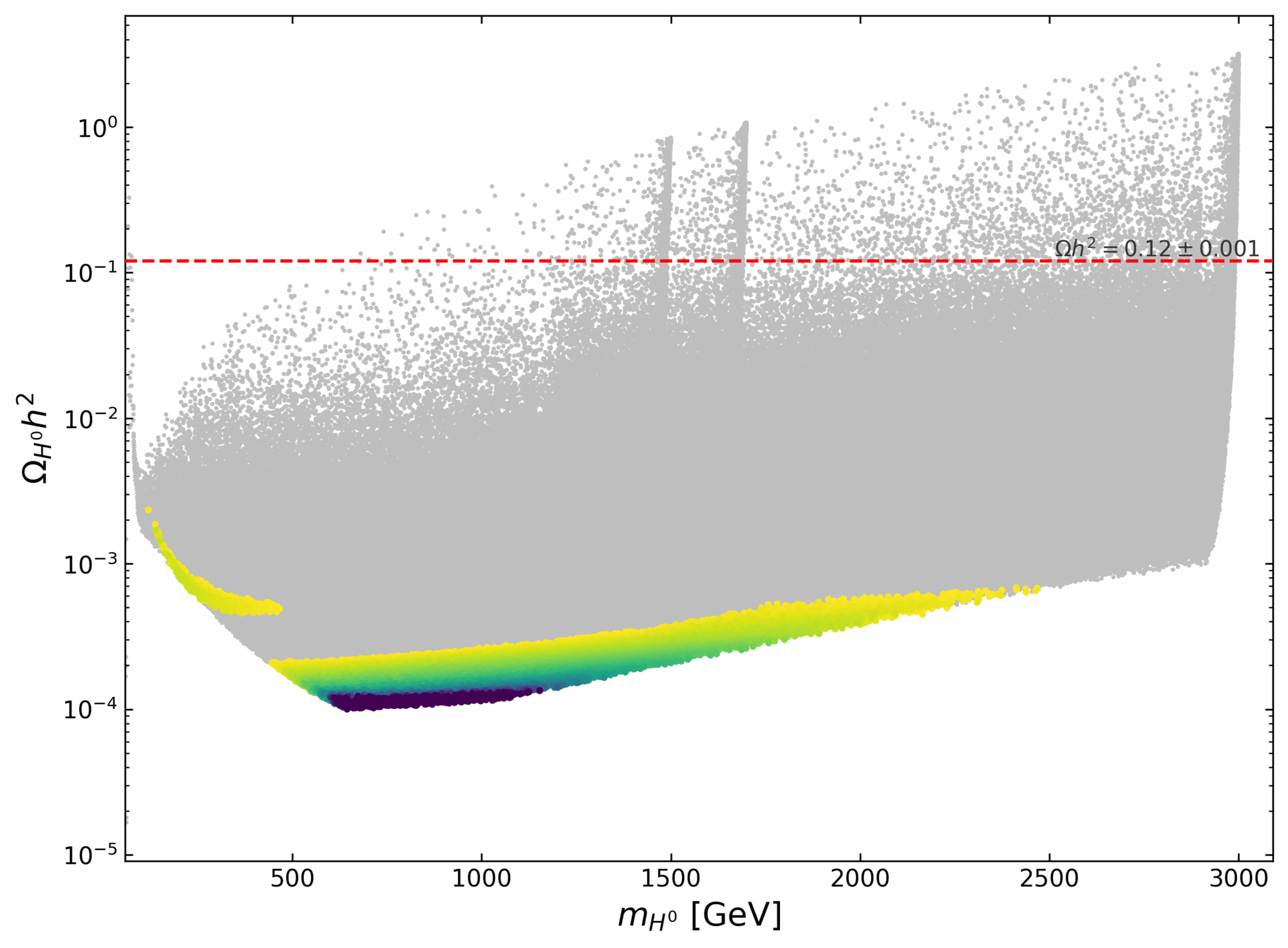}\label{Relic-hgg1sig}}
			\quad
			\subfigure[]{\includegraphics[width=0.43\textwidth]{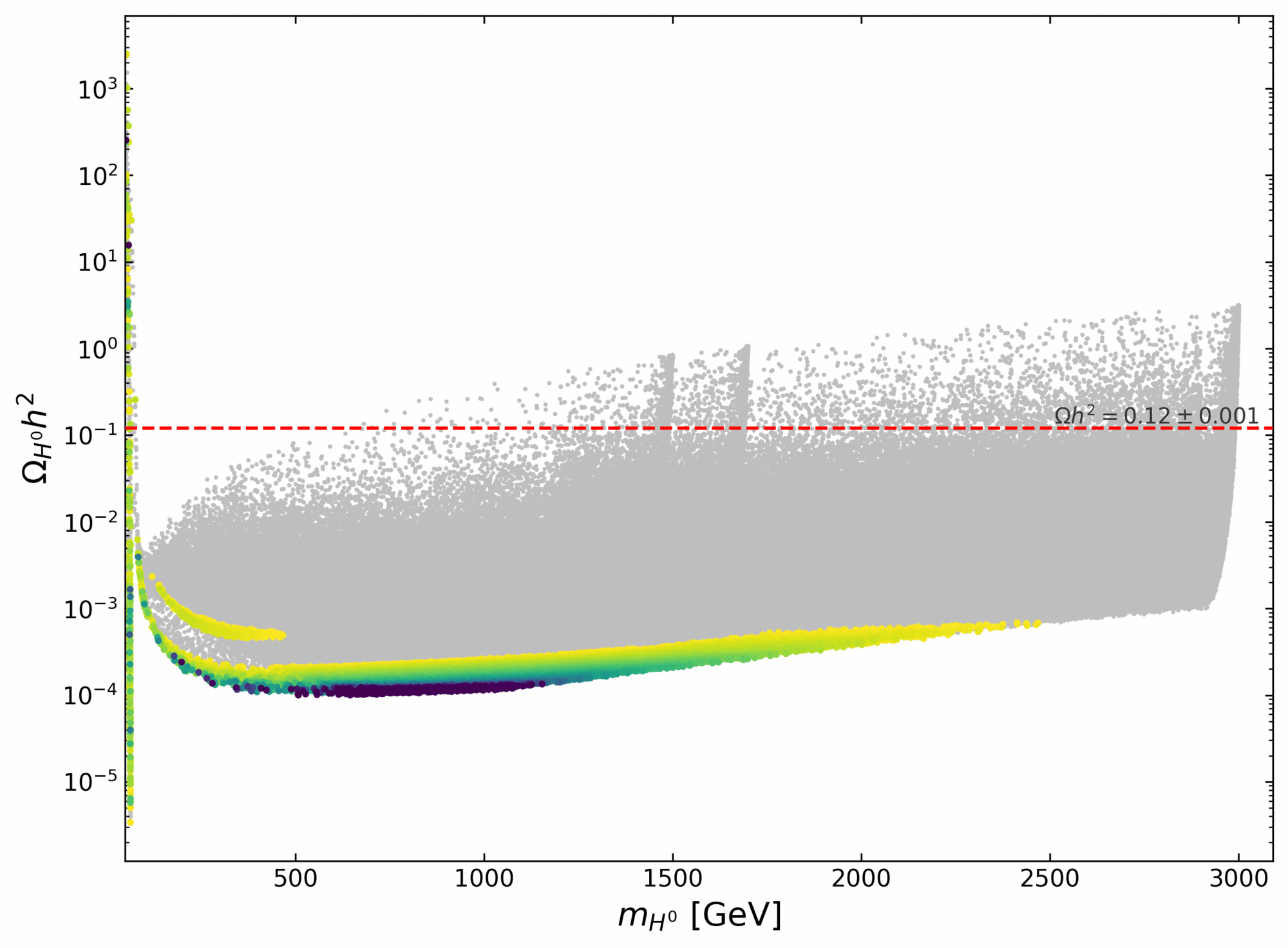}\label{Relic-hgg2sig}}
			\quad
			\raisebox{0.01\textwidth}{
				\includegraphics[width=0.1\textwidth,height=0.3\textwidth,keepaspectratio]
				{Plots/FOPTcolorbar.png}
			}
		}
		\caption{Relic density $\Omega_{H^0}h^2$ versus $m_{H^0}$ for the points allowed by all constraints (theoretical, LEP, $h\to{\rm inv}$, LZ, H.E.S.S., Fermi-LAT and LHC, with $H^0$ as a sub-dominant dark-matter component), using the $h\to\gamma\gamma$ signal strength at (a)~$1\sigma$ and (b)~$2\sigma$. Points with a strong first-order phase transition are colour-coded by $v_c/T_c$. Grey points (SOPT) have no strong first order transition. The horizontal line marks the observed relic density, $\Omega_{\rm DM}h^2=0.120 \pm 0.001$. At $1\sigma$, the $h\to\gamma\gamma$ constraint removes most of the low-mass points around the Higgs resonance, $m_{H^0}\simeq m_h/2$, which remain allowed at $2\sigma$.}
		\label{Relic-allowed-plots}
	\end{figure}

	\autoref{Relic-allowed-plots} shows the relic density of $H^0$ as a function of its mass for the points that survive all constraints, with the $h\to\gamma\gamma$ signal strength imposed at $1\sigma$ (\autoref{Relic-hgg1sig}) and at $2\sigma$ (\autoref{Relic-hgg2sig}). Points with a strong first-order phase transition are colour-coded by their strength $v_c/T_c$, and all other allowed (second order and first order but not strong enough phase transition) points are shown in grey. The horizontal line marks the observed relic density. The coloured points show that a strong FOPT and a good relic abundance are largely incompatible as also observed for other minimal multiplets \cite{Beniwal:2017eik,Bandyopadhyay:2025jlg}. A strong FOPT requires large portal couplings between the inert scalar and the Higgs boson and a large mass spitting, which enhance the annihilation of $H^0$, hence diminish relic abundance, which are absent in naturally degenerate scenarios like Triplet \cite{Bandyopadhyay:2025jlg}. The strong FOPT points therefore lie well below the observed relic density typically at $\Omega_{H^0}h^2\sim10^{-4}$-$10^{-3}$ in the TeV scale. Strong FOPT points with a larger relic abundance are found mainly close to the Higgs resonance region which are allowed at $2 \sigma$ of the Higgs to di-photon measurement, but highly constrained at $1 \sigma $.
	
	
	\subsection{Best-fit parameter points}\label{chi2}
	
	In this section we have performed best fit on the points which are allowed by vacuum stability, perturbative unitarity and Higgs to di-photon strength within the $2\sigma$ range of ATLAS measurement, the LEP-II constraints as given in \autoref{LEP-II}, the bound on the invisible Higgs width via BR($h \rightarrow inv$) $<0.107$, the direct dark matter detection bound of LZ 2025 at 90\% CL \cite{LZ:2025DM} on the rescaled cross section $\xi_H\,\sigma_{\rm SI}$, and the indirect detection bounds from  H.E.S.S.~\cite{HESS:2022ygk} and Fermi-LAT \cite{Boddy:2024MADHATv2,McDaniel:2024FermiLAT} as limits on $\xi_H^2\langle\sigma v\rangle$ and finally not excluded by other LHC searches as shown in \autoref{Coli}. We have combined all observables into a global $\chi^2$ which quantifies how well each point describes the measurements and allows us to identify the preffered region of the parameter space. For $i^{\rm th}$ parameter point we have computed the total $\chi^2$ as follows,
	 
	\begin{equation}
	\chi{^2}(i) = \chi^2_{ST}(i) + \chi^2_{\gamma\gamma}(i) + \chi^2_{\rm relic}(i)
	+ \chi^2_{\rm LZ}(i) + \chi^2_{\rm H.E.S.S.}(i) + \chi^2_{\rm Fermi}(i) + \chi^2_{\rm LHC}(i) .
	\label{eq:chi2tot}
	\end{equation}
	
	For all points with a valid result from  each term enter the fit calculation, the point with a term failing this is discarded from the calculation. The individual terms are defined below. 
	
	The contributions of the inert scalars to the oblique parameters $S$ and $T$ are compared with the electroweak fit of the Particle Data Group with $U=0$, $S_0=0.008\pm0.071$ and $T_0=0.021\pm0.055$ with correlation $\rho=0.92$ \cite{PDG2026},
		
	\begin{equation}
	\chi^2_{ST} = \frac{1}{1-\rho^2}\left[x_S^2+x_T^2-2\rho\,x_S\,x_T\right],
	\qquad x_S=\frac{S-S_0}{\sigma_S},\quad x_T=\frac{T-T_0}{\sigma_T}, \quad \text{ (for $i^{\rm th}$ point) }
	\label{eq:chi2ST}
	\end{equation}
	
	where $\sigma_S= 0.071$ and  $\sigma_T=0.055$.

	The contribution of the charged Higgs boson to the loop induced decay $h \rightarrow \gamma \gamma$ is via the coupling $\lambda_3$. The signal strength is calculated taking account of the invisible Higgs decay in the low mass region for all the points (The uncertainty from the invisible decay is not taken into account as it is already an upper bound). It is compared with the ATLAS measurement $\mu_{\gamma\gamma}^{\rm exp}=1.04^{+0.10}_{-0.09}$~\cite{ATLAS:2022tnm} through an asymmetric Gaussian,
	
	\begin{equation}
	\chi^2_{\gamma\gamma}=\left(\frac{\mu_{\gamma\gamma}-\mu_{\gamma\gamma}^{\rm exp}}{\sigma_\pm}\right)^2,
	\qquad \sigma_+=0.10\ (\mu_{\gamma\gamma}\geq\mu_{\gamma\gamma}^{\rm exp}),\quad \sigma_-=0.09\ (\mu_{\gamma\gamma}<\mu_{\gamma\gamma}^{\rm exp}). \quad \text{ (for $i^{\rm th}$ point) }
	\label{eq:chi2gg}
	\end{equation}
	
	Since, $H^0$ may contribute only a fraction of the total dark matter, we have computed the $\chi^2(i)$ in the following way to consider the contribution of the under and over abundant points,
	
	\begin{equation}
	\chi^2_{\rm relic}=
	\begin{cases}
	0, & \Omega_{H^0}h^2\leq\Omega_{\rm DM}h^2,\\[4pt]
	\dfrac{\left(\Omega_{H^0}h^2-\Omega_{\rm DM}h^2\right)^2}{\sigma_{\rm exp}^2+\sigma_{\rm th}^2}, & \Omega_{H^0}h^2>\Omega_{\rm DM}h^2, \quad \text{ (for $i^{\rm th}$ point) }
	\end{cases}
	\label{eq:chi2relic}
	\end{equation}
	
	where, $\sigma_{\rm exp}=0.0012$ and  $\sigma_{\rm th}=0.1\,\Omega_{H^0}h^2$ is a theoretical uncertainty of the relic-density calculation with \texttt{micrOMEGAs}. The overabundant points are excluded by the observed value $\Omega_{\rm DM}h^2=0.1200\pm0.0012$~\cite{Planck:2018vyg}. The direct and indirect dark matter searches provide upper limits which we have converted into a $\chi^2$ assuming a one sided Gaussian likelihood. For a predicted rate $R$ and a limit $L$ at confidence level CL,
	
	\begin{equation}
	\chi^2 = z_{\rm CL}^2\left(\frac{R}{L}\right)^2,
	\qquad z_{90\%}=1.2816,\quad z_{95\%}=1.6449, \quad \text{ (for $i^{\rm th}$ point) }
	\label{eq:chi2limit}
	\end{equation}
	
	so, a point lying exactly on a limit receives the $\Delta\chi^2(i)$ corresponding to the confidence level of that limit (e.g, $1.64$ for 90\% and $2.71$ for 95\%). As discussed in \autoref{DDM} and \autoref{IDDM}, the rates are rescaled with the relic fraction $\xi_H=\min(\Omega_{H^0}h^2/0.120,1)$. For LZ 2025 (90\% C.L.) $R=\xi_H\,\sigma_{\rm SI}$ and for H.E.S.S. and Fermi-LAT $R=\xi_H^2\langle\sigma v\rangle\,{\rm BR}(H^0H^0\to VV)$ for $VV=W^+W^-$ and $ZZ$. As, for H.E.S.S. both channels are contributing adding then would count the data twice so we use the larger of the two, $\chi^2_{\rm H.E.S.S.}(i)=\max(\chi^2_{WW}(i),\chi^2_{ZZ}(i))$. 
	
	Apart from the $h\to \gamma \gamma$ data we also considered $\chi^2(i)$ coming from the various final states summarised in \autoref{tab:lhc:summary}. The collider contribution is obtained from the likelihoods for each points using the result of the tools with the larger expected sensitivity,
	
	\begin{equation}
	\chi^2_{\rm LHC}=\max\!\left(\Delta\chi^2_{\rm LHC},\,0\right),\qquad
	\Delta\chi^2_{\rm LHC}=-2\ln\frac{\mathcal{L}(\rm IDM)}{\mathcal{L}(\rm SM)}. \quad \text{ (for $i^{\rm th}$ point) }
	\label{eq:chi2LHC}
	\end{equation}
	
	For \texttt{SModelS} and \texttt{CheckMATE}, $\mathcal{L}$ is the Poission likelihood of the signal region with the largest expected $r$ as defined in \autoref{eq:r_checkmate}, with the background uncertainty treated as a Gaussian nuisance parameter. Points with total production cross-section below $0.1$ fb cannot be probed with the run-2 data and hence receive $\Delta \chi^2_{\rm LHC}(i) = 0$.
	
	Using the above mentioned methods we have calculated the $\chi^2(i)$ for $i^{\rm th}$ point and the point with the minimum value of $\chi^2$,i.e, $\chi^2_{\rm min} = \text{min} (\{\chi^2(i)\}_{i \in \mathbb{N}})$, is the best fit point and the differences $\Delta\chi^2(i)=\chi^2(i)-\chi^2_{\rm min}$. The 68\% and 95\% C.L.\ regions for two parameters are bounded by $\Delta\chi^2=2.30$ and $5.99$, respectively. We perform the fit twice: firstly, for all points (including SOPT and FOPT), and secondly, for the points with a strong first order phase transition only, with $\Delta\chi^2$ measured from their own minimum. The second fit shows which part of the strong FOPT parameter space is preferred by the data. Several term of \autoref{eq:chi2tot} are upper limits so the $\chi^2_{\rm min}$ for many points is small and its absolute value does not measure the goodness of the fit. For our case the points within small $\Delta \chi^2$ matter the most and  we focus on these points as summarized in \autoref{tab:bestfit}.
	
	\begin{table}[H]
		\centering
		\renewcommand{\arraystretch}{1.15}
		\begin{tabular}{lcc}
			\toprule
			& All points & Strong FOPT only \\
			\midrule
			$m_{H^0}$ [GeV]          & 2949.21 & 2437.16 \\
			$m_{A^0}$ [GeV]          & 2978.56 & 2523.55 \\
			$m_{H^\pm}$ [GeV]        & 2996.39 & 2532.59 \\
			$\lambda_2$              & 2.389   & 0.226 \\
			$\lambda_3$              & 9.074   & 16.251 \\
			$\lambda_4$              & $-6.385$ & $-8.579$ \\
			$\lambda_5$              & $-1.435$ & $-3.535$ \\
			$\lambda_L$              & $-0.181$ & 0.602 \\
			$\lambda_S$              & 5.558   & 14.742 \\
			\midrule
			$\Omega_{H^0}h^2$        & $4.64\times10^{-3}$ & $6.7\times10^{-4}$ \\
			$\xi_H$                  & 3.9\%  & 0.56\% \\
			$\mu_{\gamma\gamma}$     & 0.997   & 0.992 \\
			$S$                      & $-0.0006$ & $-0.0011$ \\
			$T$                      & 0.0150  & 0.0154 \\
			Strong FOPT              & no      & yes \\
			LHC                      & not reachable & not reachable \\
			\midrule
			$\chi^2_{ST}$            & 0.0146  & 0.0180 \\
			$\chi^2_{\gamma\gamma}$  & 0.2297  & 0.2827 \\
			$\chi^2_{\rm relic}$     & 0       & 0 \\
			$\chi^2_{\rm LZ}$        & 0.0004  & 0.0031 \\
			$\chi^2_{\rm H.E.S.S.}$  & 0.0043  & 0 \\
			$\chi^2_{\rm Fermi}$     & 0       & 0 \\
			$\chi^2_{\rm LHC}$       & 0       & 0 \\
			\midrule
			$\chi^2_{\rm min}$       & 0.2491  & 0.3039 \\
			\bottomrule
		\end{tabular}
		\caption{Best-fit points for all points and for the points with a strong first order phase transition only: masses, quartic couplings, relic density and relic fraction $\xi_H=\Omega_{H^0}h^2/0.120$, Higgs di-photon signal strength, oblique parameters and the individual contributions to $\chi^2_{\rm tot}$. 'Not reachable' means a total production cross section below $0.1$~fb, beyond the sensitivity of the run-2 searches.}
		\label{tab:bestfit}
	\end{table}

	The best fit of all points, lies at $m_{H^0}\simeq2.95$~TeV with $\chi^2_{\rm min}=0.249$, it does not feature a strong first order phase transition. The best strong-FOPT point lies at $m_{H^0}\simeq2.44$~TeV with $\chi^2_{\rm min}=0.304$. The difference between the two types of points, $(\chi^2_{\rm min}(m_{H^0}\simeq2.44 \text{ TeV })-\chi^2_{\rm min}(m_{H^0}\simeq2.95 \text{ TeV }))=0.055$, is far below the 68\% C.L.\ threshold of $2.30$, so a strong phase transition does not worsen the description of the data. Both the points lie in the heavy mass region with nearly degenerate inert scalars. Their total production cross-sections at LHC are below $0.1$ fb, so they are not constrained by collider searches. $H^0$ is strongly under abundant in both cases, making up to $3.9\%$ and $0.56\%$ of the dark matter, respectively, so the relic density contributes nothing to $\chi^2$. The direct and indirect detection terms are tiny despite the sizeable $\lambda_L$, because the rates are suppressed by $\xi_H$ and $\xi_H^2$. In both cases $\chi^2_{\rm min}$ is dominated by the di-photon signal strength $\chi^2_{\gamma\gamma}\simeq0.23$-$0.28$. Both points predict $\mu_{\gamma\gamma}$ slightly below unity, while the measured central value lies above it. The oblique parameters are well within the measured range, with $S\simeq0$ and $T\simeq0.015$ close to the central value $T_0=0.021$. The two points differ mainly in the size of the portal couplings. The strong FOPT best fit has large negative $\lambda_3$ and $\lambda_4$ with large positive $\lambda_3$ while keeping the $\lambda_L$ within the LZ bound and small self coupling $\lambda_2$ which is preferable for strong FOPT as discussed in \autoref{FOPT}. $\chi^2$ best fit point for strong FOPT corresponds to nearly degenerate points and fails to generate detectable gravitational wave signal strength as described in \autoref{GWV} and we have to differ from the best fit points to look for the GW signature of the allowed parameter space.
	
	\begin{figure}[H]
		\centering
		\includegraphics[width=0.8\textwidth]{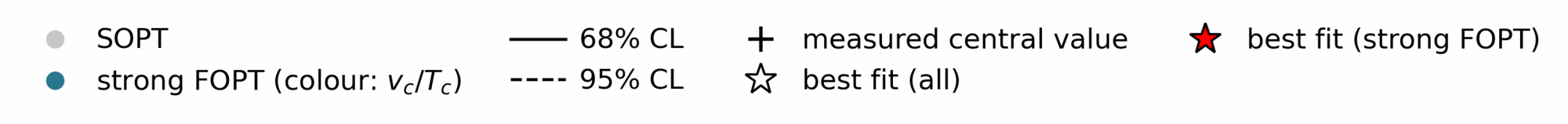}\\[2pt]
		\mbox{
			\subfigure[]{\includegraphics[width=0.3\textwidth]{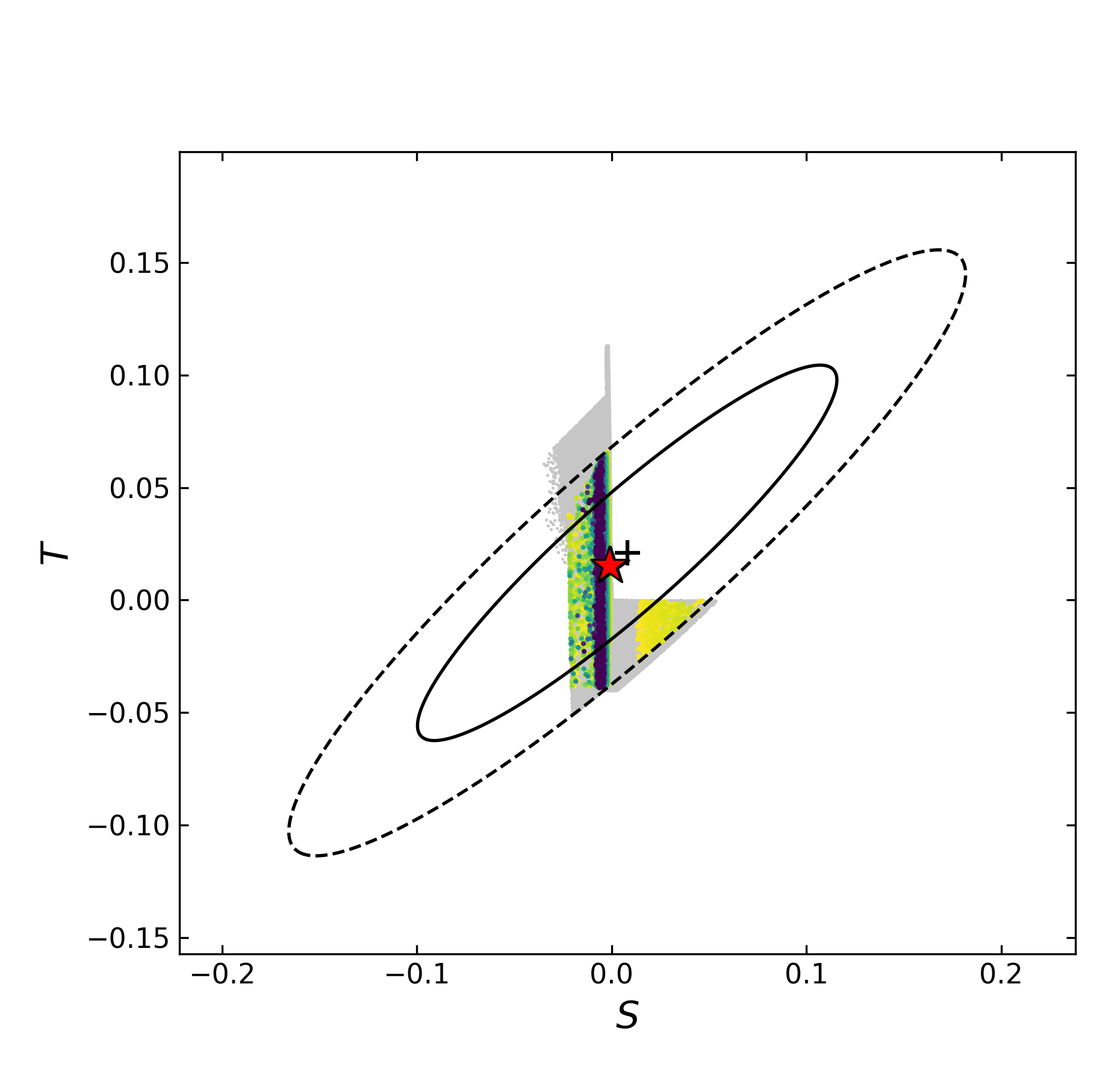}\label{ST-plane}}
			\subfigure[]{\includegraphics[width=0.3\textwidth]{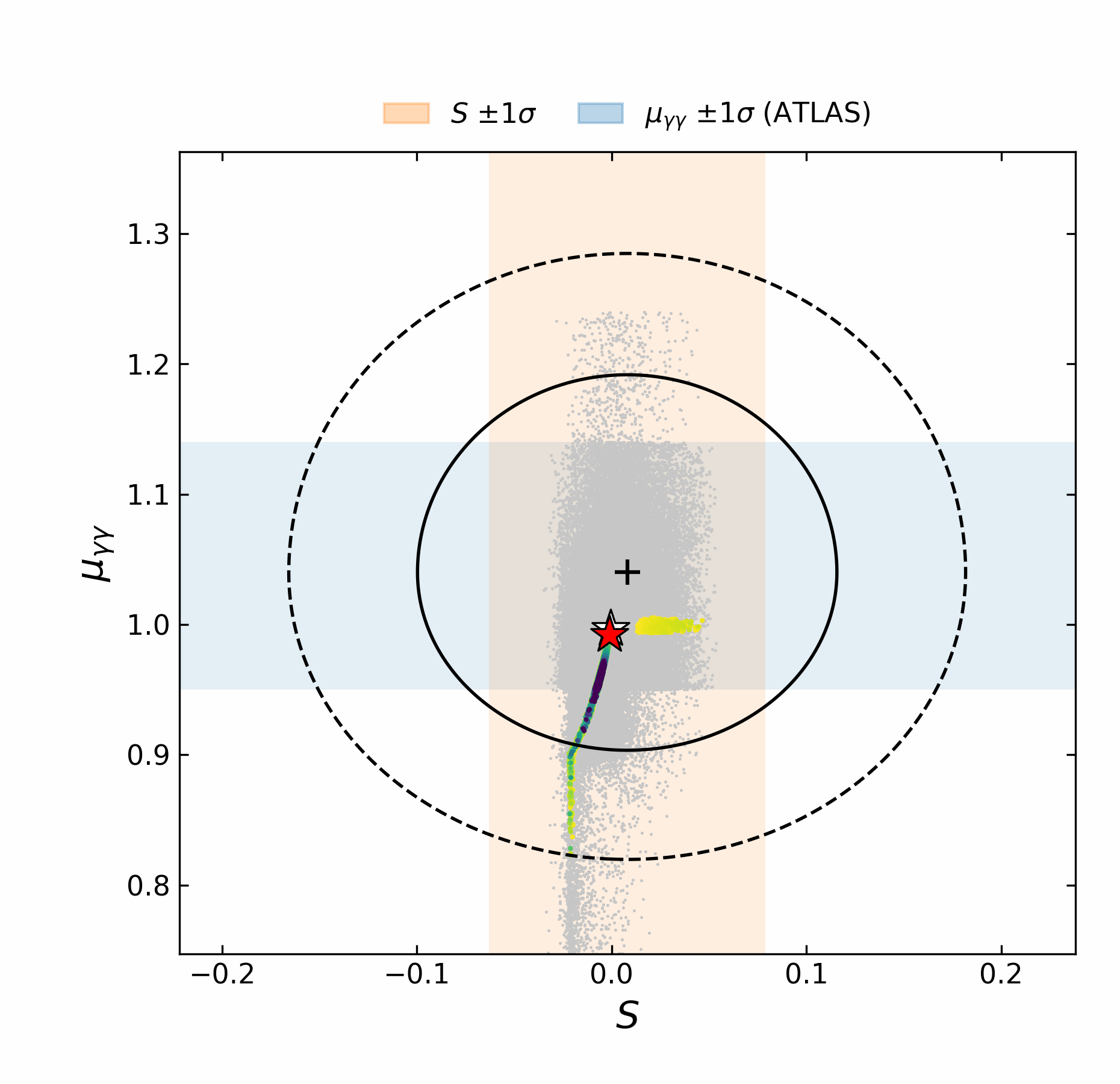}\label{Smu-plane}}
			\subfigure[]{\includegraphics[width=0.3\textwidth]{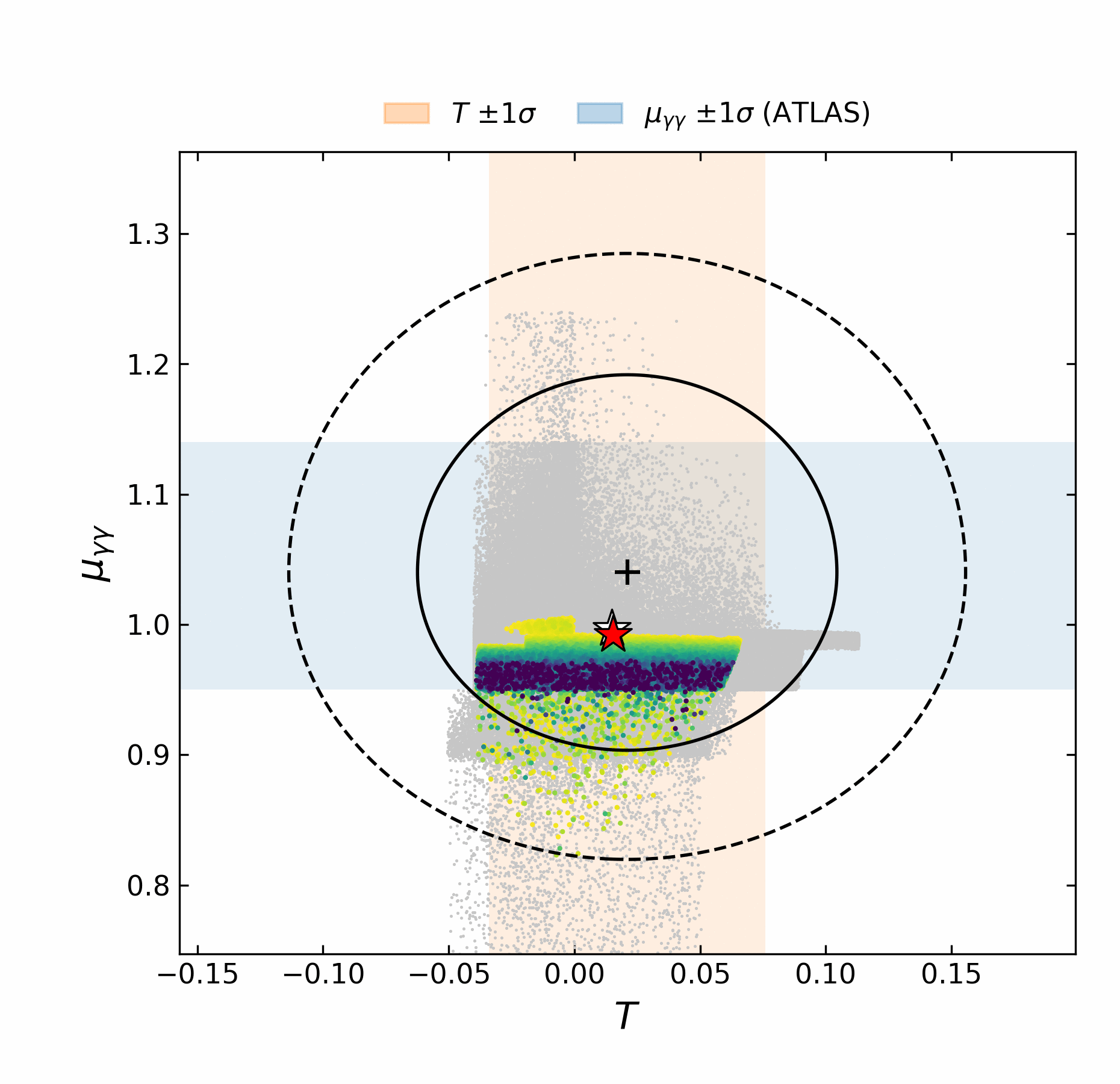}\label{Tmu-plane}}
			\raisebox{0.01\textwidth}{
				\includegraphics[width=0.1\textwidth,height=0.25\textwidth,keepaspectratio]
				{Plots/FOPTcolorbar.png}
			}
		}
		\caption{Correlations of the oblique parameters $S$ and $T$ and the Higgs diphoton signal strength $\mu_{\gamma\gamma}$ in the global fit, whose $\chi^2$ combines $S$ and $T$ (with $U=0$), $\mu_{\gamma\gamma}$, the relic density (with $H^0$ allowed to be a sub-dominant dark-matter component), direct detection (LZ), indirect detection (H.E.S.S., Fermi-LAT) and the LHC searches for all the allowed points. We have shown the planes (a)~$S$-$T$, (b)~$S$-$\mu_{\gamma\gamma}$ and (c)~$T$-$\mu_{\gamma\gamma}$. Grey points are all points of the fit. Coloured points are those with a strong first-order phase transition and $\Delta\chi^2=\chi^2-\chi^2_{\rm min}\leq5.99$, colour-coded by the transition strength $v_c/T_c$. The solid (dashed) black lines enclose the 68\% (95\%) C.L.\ regions of the measurements for two parameters ($\Delta\chi^2=2.30$, $5.99$): $S=0.008\pm0.071$ and $T=0.021\pm0.055$ with correlation $\rho=0.92$~\cite{PDG2026}, and $\mu_{\gamma\gamma}=1.04^{+0.10}_{-0.09}$ (ATLAS)~\cite{ATLAS:2022tnm}. The cross marks the measured central values. In (b) and (c) the shaded bands show the $1\sigma$ ranges of $S$ or $T$ (orange) and of $\mu_{\gamma\gamma}$ (blue). The white and red stars mark the best-fit points of all points and of the strong FOPT points, respectively.}
		\label{ST-mugg-plots}
	\end{figure}
	
	We have shown the fit in the planes of $S$, $T$ and $\mu_{\gamma \gamma}$ in the \autoref{ST-mugg-plots}. The grey points are all the allowed points, whereas the coloured  points correspond to strong FOPT. Both the best fit points, red (white) stars depict  strong FOPT (all points), are close to the measured central values as expected from their large masses. The solid (dashed) black lines enclose the 68\% (95\%) C.L.\ regions of the measurements for two parameters ($\Delta\chi^2=2.30$, $5.99$): $S=0.008\pm0.071$ and $T=0.021\pm0.055$ with correlation $\rho=0.92$~\cite{PDG2026}, and $\mu_{\gamma\gamma}=1.04^{+0.10}_{-0.09}$ (ATLAS)~\cite{ATLAS:2022tnm}.

\begin{figure}[H]
		\centering
		\includegraphics[width=0.95\textwidth]{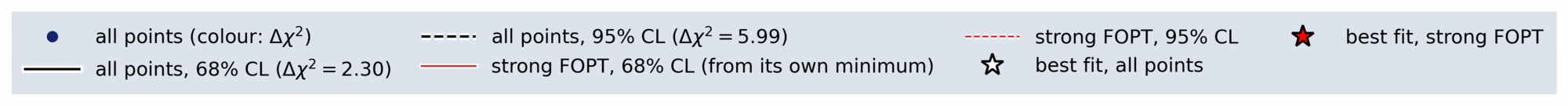}\\[2pt]
		\mbox{%
			\subfigure[]{\includegraphics[width=0.32\textwidth]{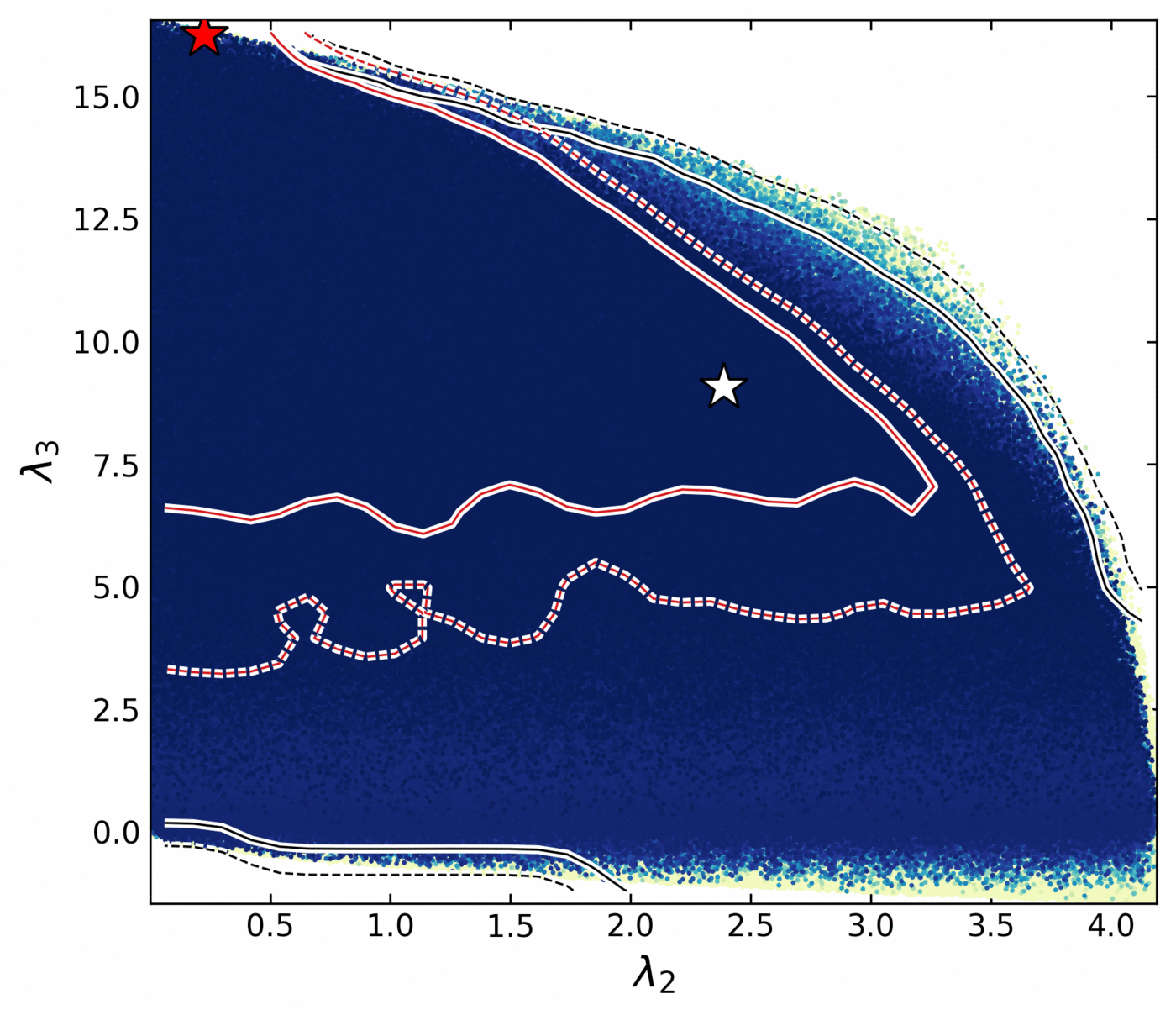}\label{lam23}}%
			\subfigure[]{\includegraphics[width=0.32\textwidth]{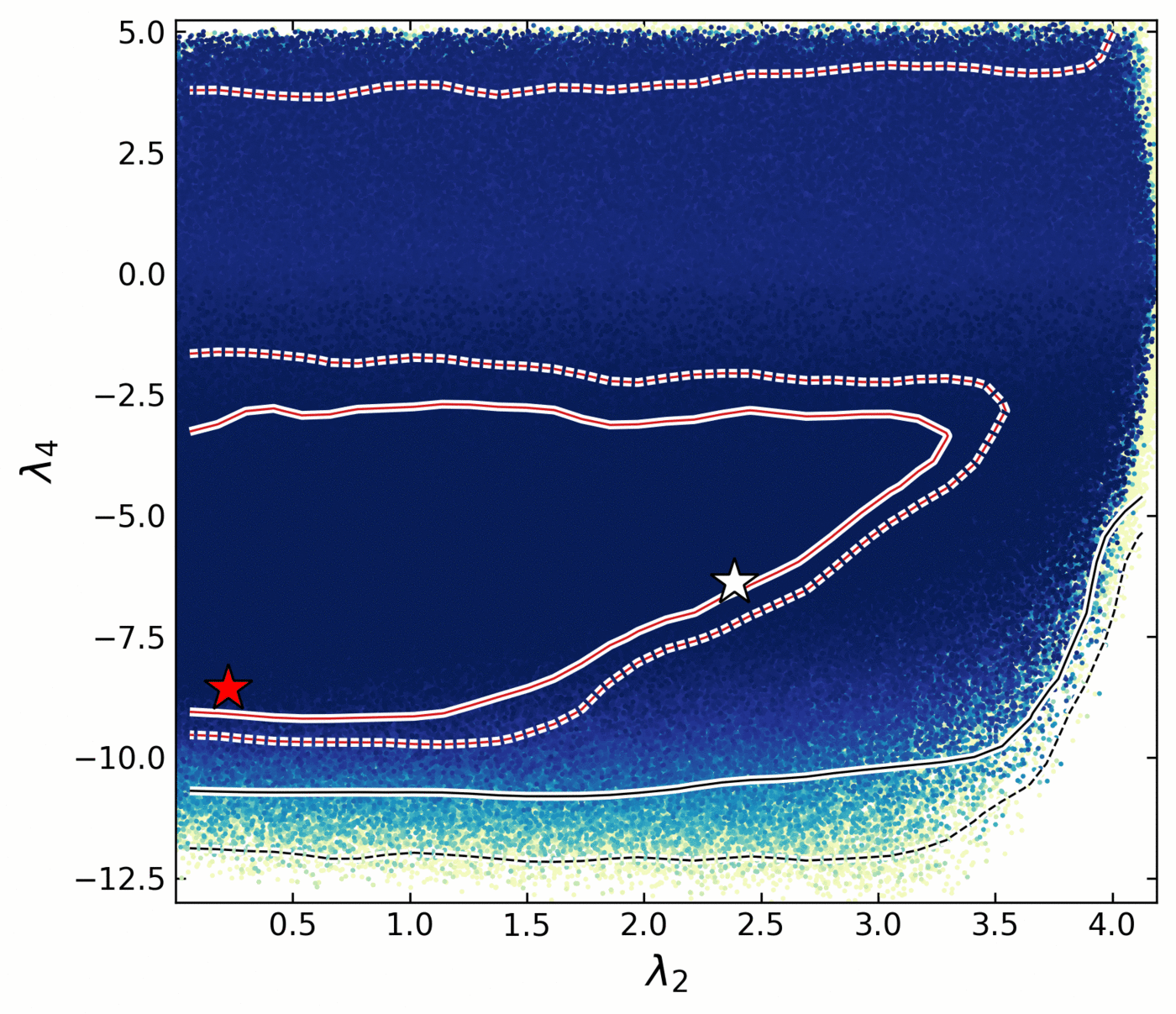}\label{lam24}}%
			\subfigure[]{\includegraphics[width=0.32\textwidth]{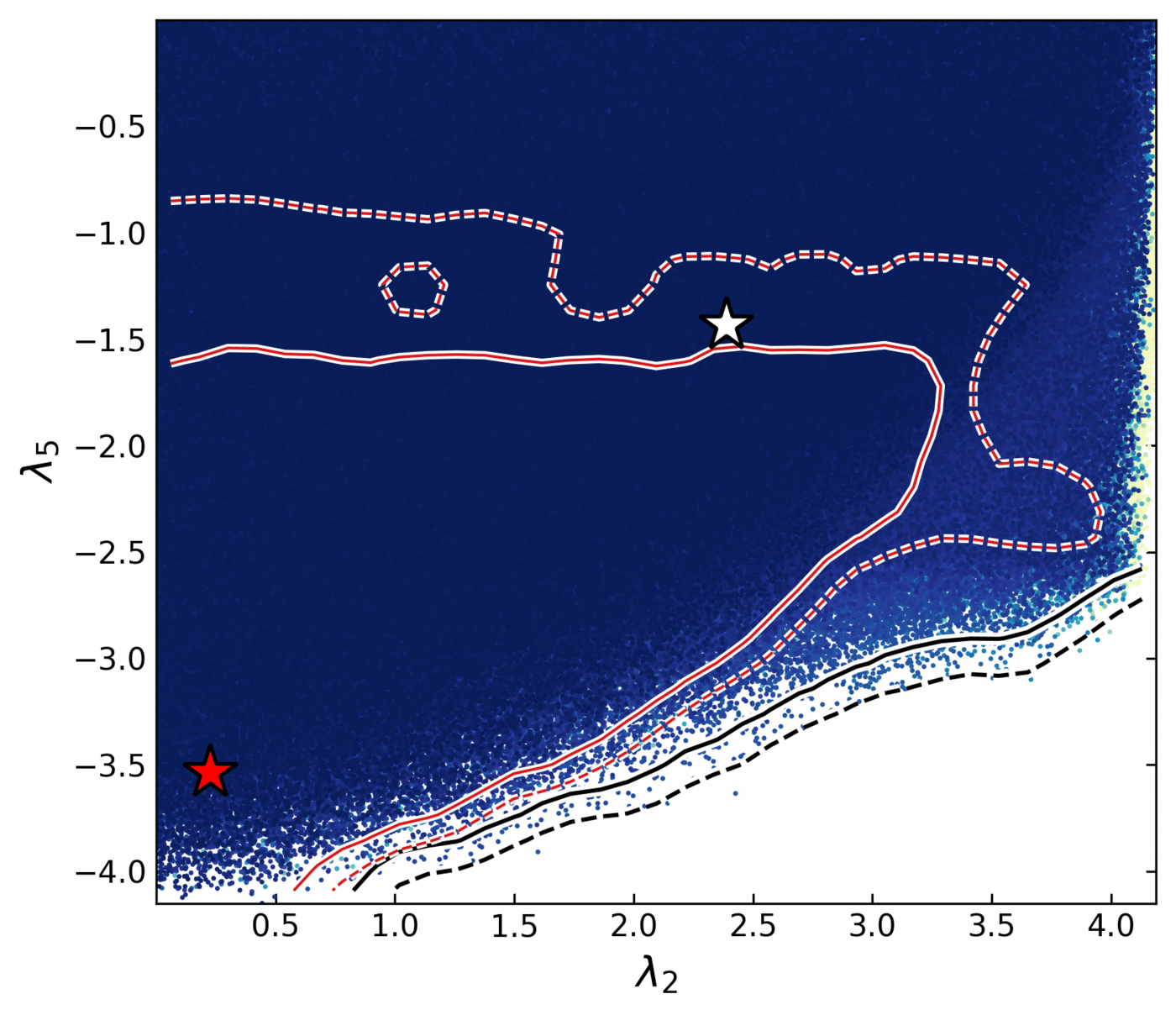}\label{lam25}}%
		}\\
		\mbox{%
			\subfigure[]{\includegraphics[width=0.32\textwidth]{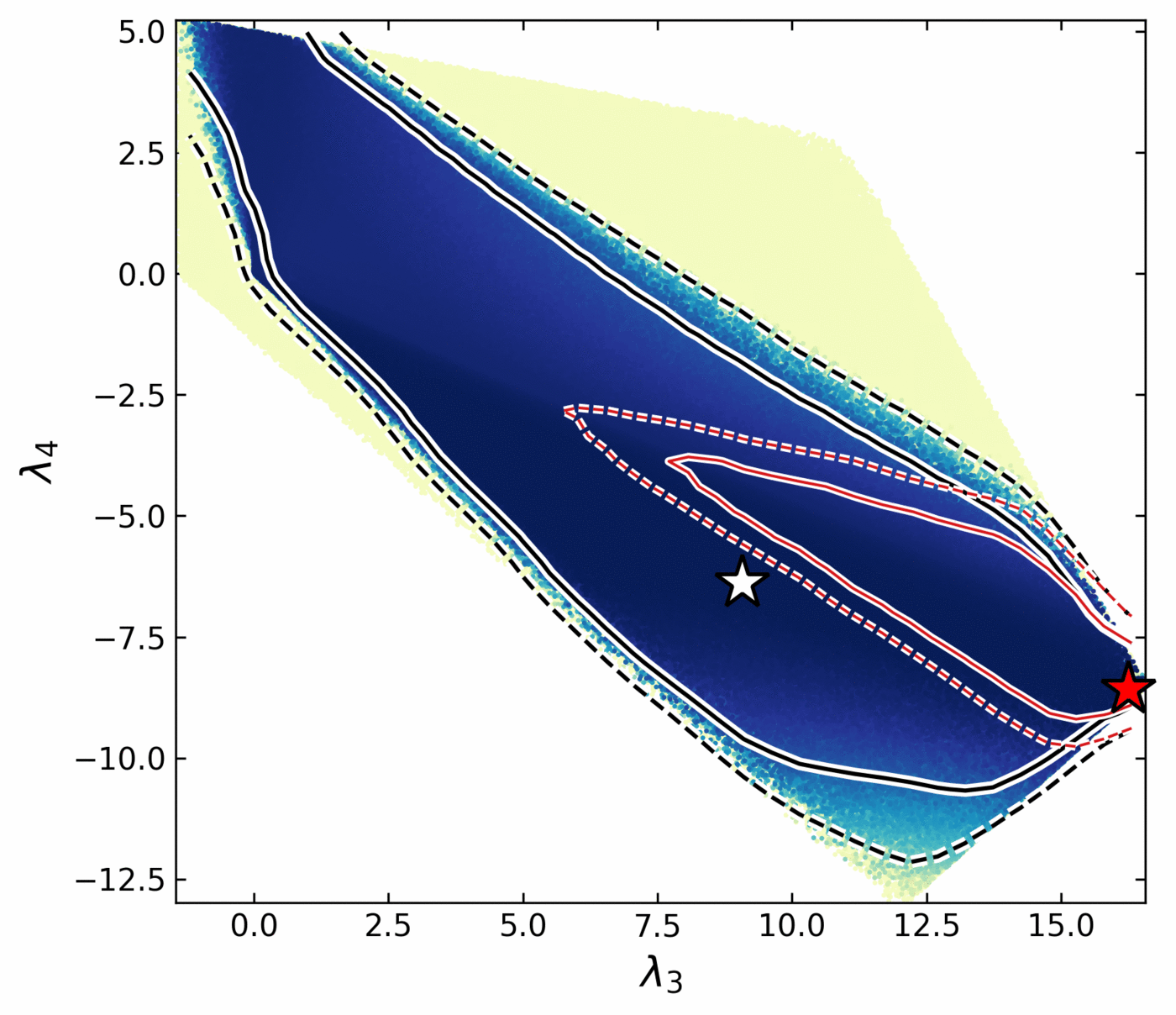}\label{lam34}}%
			\subfigure[]{\includegraphics[width=0.32\textwidth]{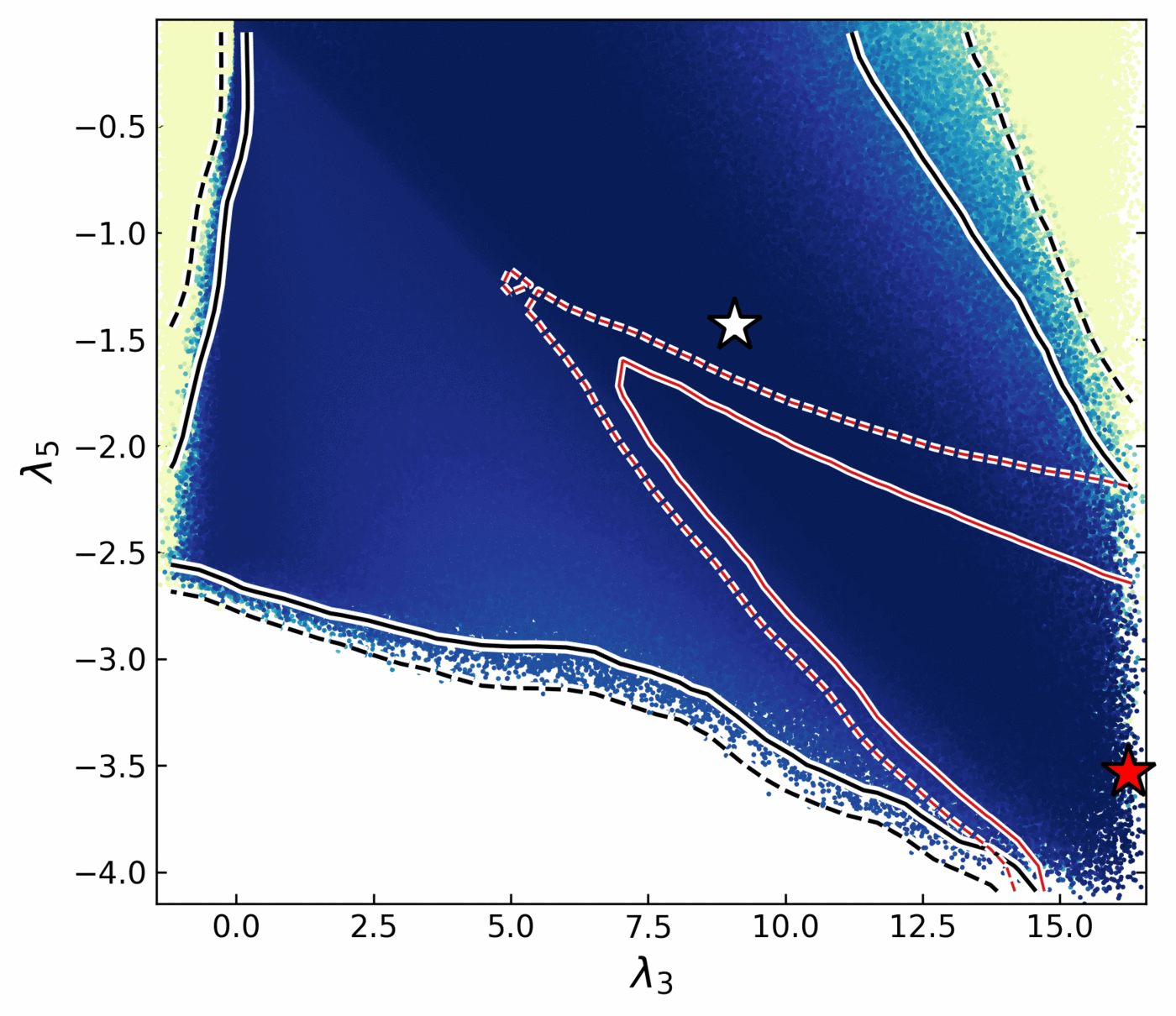}\label{lam35}}%
			\subfigure[]{\includegraphics[width=0.32\textwidth]{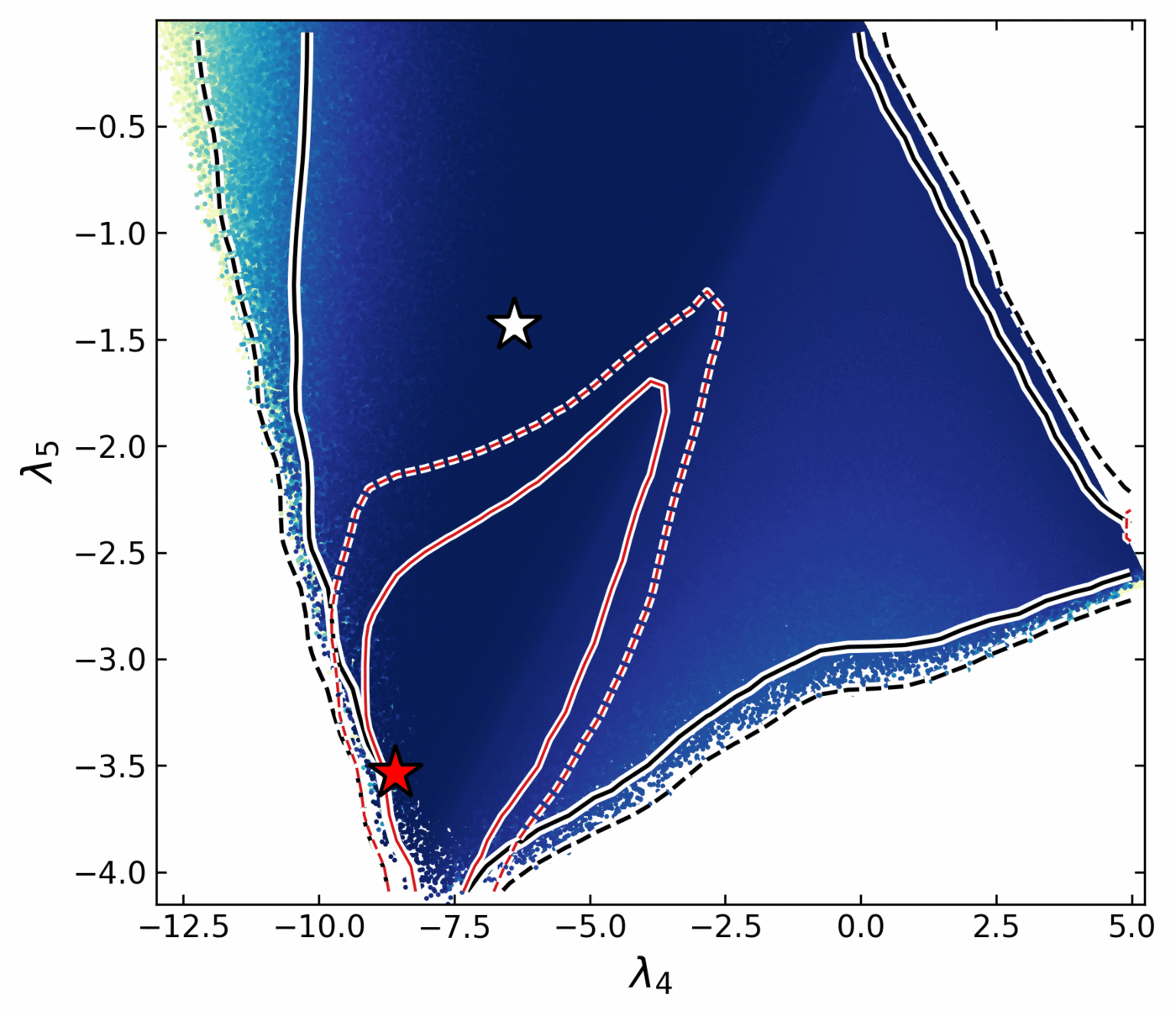}\label{lam45}}%
		}\\
		\mbox{%
			\subfigure[]{\includegraphics[width=0.32\textwidth]{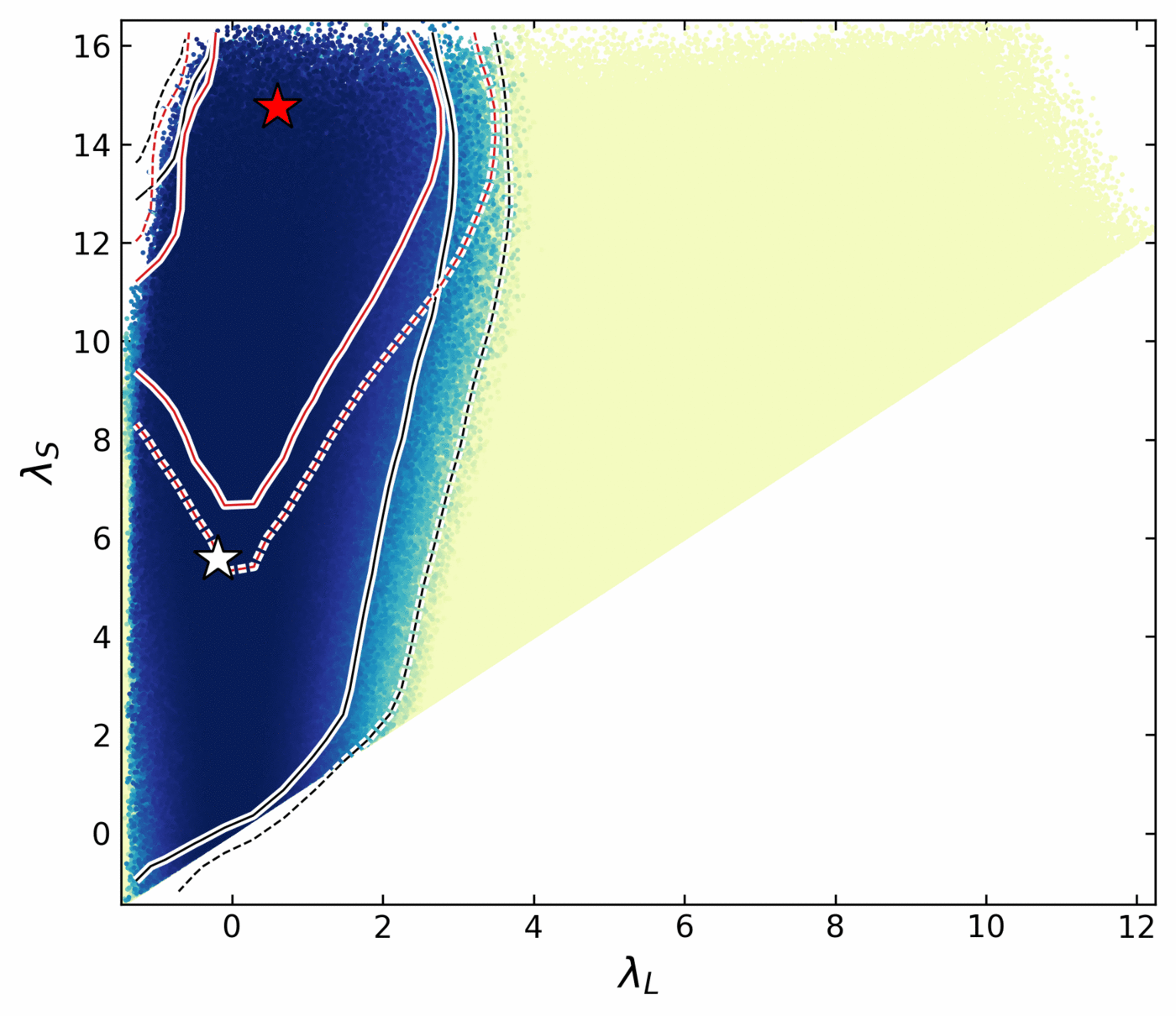}\label{lamLS}}%
			\hspace{0.5cm}%
			\raisebox{0.02\textwidth}{%
				\includegraphics[width=0.1\textwidth,height=0.26\textwidth,keepaspectratio]{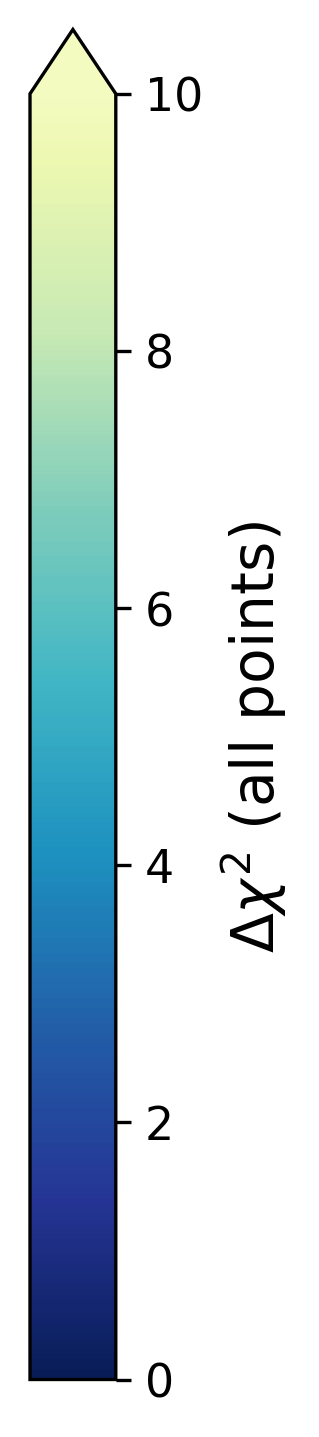}%
			}%
		}
		\caption{Two-dimensional profile-likelihood regions in the planes of the quartic couplings (a) $\lambda_2$-$\lambda_3$, (b) $\lambda_2$-$\lambda_4$, (c) $\lambda_2$-$\lambda_5$, (d) $\lambda_3$-$\lambda_4$, (e) $\lambda_3$-$\lambda_5$, (f) $\lambda_4$-$\lambda_5$ and (g) $\lambda_L$-$\lambda_S$. The $\chi^2$ combines $S$, $T$, $\mu_{\gamma\gamma}$, the relic density ($H^0$ as a possibly sub-dominant dark-matter component), LZ, H.E.S.S., Fermi-LAT and the LHC searches. Every point of the scan is colour-coded by $\Delta\chi^2=$ with respect to the global minimum. The black contours enclose the 68\% (solid, $\Delta\chi^2=2.30$) and 95\% (dashed, $\Delta\chi^2=5.99$) C.L.\ regions of all points. The red contours show the same regions for the points with a strong first-order phase transition only, measured from their own minimum. The white star marks the best fit of all points and the red star the best fit of the strong FOPT points.}
		\label{lambda-pairs}
	\end{figure}

	We have present the profile likelihood regions in the planes of  the quartic couplings in \autoref{lambda-pairs}. The colour coding by  $\Delta\chi^2$ is for all the allowed points. The black contours are the 68\% (solid, $\Delta\chi^2=2.30$) and 95\% (dashed, $\Delta\chi^2=5.99$) C.L.\ regions of all points. The red contours shows the same regions but for the points wth a strong FOPT only measured from their own minimum. The white and red star are the best fit points for all and strong FOPT points, respectively.
	
	The $\chi^2$ surface is flat and the 68\% and 95\% C.L.\ regions of all points (black contours) run almost along the edges of the region covered by our scan. This is because, when $H^0$ is a sub-dominant dark matter, the direct and indirect detection rates of most points are suppressed by $\xi_H$ and $\xi_H^2$ and thus they are less constraining. The combinations of the couplings provide more constraints rather than the individual couplings. Among these combinations the coupling to the dark matter candidate to the Higgs boson i.e., $\lambda_L$ plays the crucial role, as it is  evident from $\lambda_L$-$\lambda_S$ plane in \autoref{lamLS}. The preferred region is a narrow vertically within $-1\lesssim\lambda_L\lesssim2.5$. Because $\lambda_L$ has to stay small, the individual couplings cannot vary independently, a large $\lambda_3$ must be compensated by negative values of $\lambda_4$ and $\lambda_5$, and similar structures follows in the remaining panels as well. It produces the diagonal shape of the allowed region in the $\lambda_3$-$\lambda_4$ plane (\autoref{lam34}), where $\lambda_4$ falls from about $+5$ to $-12$ as $\lambda_3$ increases, and it explains the correlated regions in the $\lambda_3$-$\lambda_5$ and $\lambda_4$-$\lambda_5$ planes (\autoref{lam35} and \autoref{lam45}). The planes involving $\lambda_2$ (\autoref{lam23}-\autoref{lam25}) behave differently,  as the self coupling of the inert doublet does not enter any of the observables of the fit, so the shape of the allowed region is set entirely by the theoretical constraints. So, any value of $\lambda_2$ within the scanned region is equally acceptable. 
	
	The picture changes when we restrict the fit to the points with a strong FOPT (red contours). These points do not spread over the whole parameter space but occupy a well defined corner. For  selecting the benchmark points latter for GW signals, we lists the full range of each coupling covered by the strong FOPT points within $\Delta\chi^2\leq2.30$ and $\Delta\chi^2\leq5.99$ of the strong-FOPT minimum, i.e.\ the extent of the 68\% and 95\% C.L.\ regions of the strong-FOPT fit in \autoref{tab:fopt_ranges}.

	\begin{table}[htbp]
		\centering
		\renewcommand{\arraystretch}{1.2}
		\begin{tabular}{lcc}
			\toprule
			Coupling & 68\% C.L. & 95\% C.L. \\
			\midrule
			$\lambda_2$ & [$0.00$, $3.66$]      & [$0.00$, $4.03$] \\
			$\lambda_3$ & [$-0.10$, $16.54$]    & [$-0.21$, $16.54$] \\
			$\lambda_4$ & [$-9.52$ , $4.95$]     & [$-10.04$, $5.01$] \\
			$\lambda_5$ & [$-4.12$, $-1.07$]    & [$-4.12$ , $-0.79$] \\
			$\lambda_L$ & [$-1.12$, $2.73$]     & [$-1.18$, $3.41$] \\
			$\lambda_S$ & [$4.29$, $16.45$]     & [$3.18$, $16.45$] \\
			\bottomrule
		\end{tabular}
		\caption{Ranges of the quartic couplings covered by the points with a strong first order phase transition within $\Delta\chi^2\leq2.30$ (68\% C.L.) and $\Delta\chi^2\leq5.99$ (95\% C.L.) of the strong-FOPT minimum. The ranges combine the two branches of the strong-FOPT parameter space: the heavy branch, which populates the large values of $\lambda_3$ and $\lambda_S$ and the negative values of $\lambda_4$, and the light branch at $\lambda_3\simeq0$ and positive $\lambda_4$. The upper limit of $\lambda_3$ and the lower limit of $\lambda_5$ coincide with the boundaries of the scanned range.}
		\label{tab:fopt_ranges}
	\end{table}	

	It can be seen from \autoref{tab:fopt_ranges} there are two possible branches of the strong-FOPT parameter space: the heavy branch, which populates the large values of $\lambda_3$ and $\lambda_S$ and the negative values of $\lambda_4$, and the light branch at $\lambda_3\simeq0$ and positive $\lambda_4$. In the heavy branch, a strong transition requires a large $\lambda_3$, typically $\lambda_3\gtrsim6$, together with negative $\lambda_4$ and $\lambda_5$. Large values of these couplings leads to large mass splitting between $H^0$ and the heavier states. In contrast, $\lambda_L$ remains small, $-1.1\lesssim\lambda_L\lesssim2.7$ at 68\% C.L., even though all three couplings can be individually large. The strong FOPT points also show clear preference for a small self coupling $\lambda_2\lesssim3.7$ at 68\% CL. The unitarity conditions discussed above provides a complementarity between $\lambda_2$ and $\lambda_3$, such that a large $\lambda_3$ needed  for a strong transition can only be reached at small $\lambda_2$ and vice-versa. The light branch at $\lambda_3\simeq0$ and positive $\lambda_4$ appears in the planes as a thin strip. Here, the inert scalars are light and the transition is driven by much smaller couplings. It is less populated than the heavy branch. The best strong-FOPT point (red star) sits right in the corner of maximal portal couplings and minimal self-coupling: $\lambda_3\simeq16.3$, at the upper end of our scan, with $\lambda_2\simeq0.23$, $\lambda_4\simeq-8.6$, $\lambda_5\simeq-3.5$, $\lambda_L\simeq0.6$ and $\lambda_S\simeq14.7$. The best fit of all points (white star), which does not feature a strong transition, lies well inside the allowed region, at moderate couplings $\lambda_3\simeq9.1$, $\lambda_4\simeq-6.4$, $\lambda_5\simeq-1.4$ and $\lambda_L\simeq-0.2$.

	\subsection{Gravitational Waves}\label{GWV}
	A first-order phase transition (FOPT) can generate a background of stochastic gravitational waves (GW) through the neucleation and expansion of bubbles of the energetically favourable phase \cite{Apreda:2001us}. Below the critical temperature, the broken phase has the lower free energy, but the Universe can remain temporarily in the symmetric phase, which is now a metastable
	(false) vacuum, because the two phases are separated by a potential barrier. The transition proceeds through the nucleation of bubbles of the broken phase, whose expansion converts the false
	vacuum into the true vacuum. At finite temperature the bubble nucleation rate per unit volume is given by,
	\begin{equation}
	\Gamma(T) = 
	A(T)
	\exp\left[-\frac{S_3(T)}{T}\right],
	\label{eq:GW_nucleation_rate}
	\end{equation}
	where $A(T)$ is typically of order $T^4$ and $S_3(T)$ is the three dimensional Euclidean bounce action. For an $O(3)$ symmetric bubble in the two-field background the bounce action is given by,
	\begin{equation}
	S_3(T)
	=
	4\pi\int_0^\infty dr\,r^2
	\Bigg[
	\frac{1}{2}
	\sum_{i=1}^{2}
	\left(
	\frac{d\phi_i}{dr}
	\right)^2
	+
	V_{\mathrm{eff}}
	(\boldsymbol{\phi},T)
	-
	V_{\mathrm{eff}}
	(\boldsymbol{\phi}_{f},T)
	\Bigg],
	\label{eq:GW_bounce_action}
	\end{equation}
	where $\phi_f$ is the false vacuum field value. The corresponding bounce equations are,
	\begin{equation}
	\frac{d^2\phi_i}{dr^2}
	+
	\frac{2}{r}\frac{d\phi_i}{dr}
	=
	\frac{\partial V_{\mathrm{eff}}}
	{\partial\phi_i},
	\qquad i=1,2,
	\label{eq:GW_bounce_EOM}
	\end{equation}
	subject to,
	\begin{equation}
	\left.
	\frac{d\phi_i}{dr}
	\right|_{r=0}=0,
	\qquad
	\lim_{r\rightarrow\infty}
	\phi_i(r)=\phi_i^f.
	\label{eq:GW_bounce_BC}
	\end{equation}
	The neucleation temperature $T_n$ can be obtained by imposing the following condition:
	\begin{equation}
	\frac{S_3(T_n)}{T_n}\simeq140.
	\label{eq:GW_nucleation_condition}
	\end{equation}
	This way we can calculate the bubble nucleation in radiation dominated Universe. The strength parameter, $\alpha$ which characterizes the energy available for expanding the bubbles relative to the energy density of the surrounding thermal plasma, is given by,
	\begin{equation}
	\alpha=
	\frac{\rho_{\mathrm{vac}}}
	{\rho_{\mathrm{rad}}(T_n)},
	\label{eq:GW_alpha}
	\end{equation}
	where, $\rho_{\mathrm{vac}}$ is the energy released during phase transition, given by,
	\begin{equation}
	\rho_{\mathrm{vac}}
	=
	\left[
	\Delta V(T)
	-
	\frac{T}{4}
	\frac{d\Delta V(T)}{dT}
	\right]_{T=T_n},
	\label{eq:GW_vacuum_energy}
	\end{equation}
	where,
	\begin{equation}
	\Delta V(T)
	=
	V_{\mathrm{eff}}(\boldsymbol{\phi}_f,T)
	-
	V_{\mathrm{eff}}(\boldsymbol{\phi}_t,T)
	\label{eq:GW_potential_difference}
	\end{equation}
	is the free-energy difference between the false and true vacua. The radiation energy density is,
	\begin{equation}
	\rho_{\mathrm{rad}}(T_n)
	=
	\frac{\pi^2}{30}g_*T_n^4,
	\label{eq:GW_radiation}
	\end{equation}
	where $g_*$ is the effective relativistic degrees of freedom. The inverse duration parameter $\beta$ charecterizes the rate of bubble nucleation. Assuming adiabatic cooling in a radiation-dominated Universe, the dimensionless inverse duration is approximately \cite{Chao:2017vrq},
	\begin{equation}
	\frac{\beta}{H_n}
	=
	\left.
	T\frac{d}{dT}
	\left(
	\frac{S_3(T)}{T}
	\right)
	\right|_{T=T_n}.
	\label{eq:GW_beta_H}
	\end{equation}
	Here $H_n$ is the Hubble expansion rate at the transition temperature,
	\begin{equation}
	H_n
	\simeq
	1.66\sqrt{g_*}
	\frac{T_n^2}{M_{\mathrm{Pl}}},
	\label{eq:GW_Hubble}
	\end{equation}
	where $M_{\mathrm{Pl}}$ denotes the non-reduced Planck mass. The expansion speed of the bubbles os determined by the bubble wall velocity \cite{Kamionkowski:1993fg},
	\begin{equation}
	v_w =
	\frac{
		\frac{1}{\sqrt{\alpha}}+
		\sqrt{\alpha^2+\frac{2\alpha}{3}}
	}{
		1+\alpha
	}.
	\label{eq:bubble_wall_velocity}
	\end{equation}
	For this calculations we have considered the wall velocity as $v_w = 0.9$. The energy density per logarithmic frequency interval is defined by,
	\begin{equation}
	\Omega_{\mathrm{GW}}(f)
	=
	\frac{1}{\rho_{c,0}}
	\frac{d\rho_{\mathrm{GW},0}}{d\ln f},
	\label{eq:GW_omega_definition}
	\end{equation}
	where $\rho_{c,0}=3H_0^2/(8\pi G)$ is the present critical energy density. The total GW background generated by a FOPT have three contributions \cite{Caprini2020,Caprini2024},
	\begin{equation}
	h^2\Omega_{\mathrm{GW}}(f)
	=
	h^2\Omega_{\mathrm{sw}}(f)
	+
	h^2\Omega_{\mathrm{turb}}(f)
	+
	h^2\Omega_{\mathrm{col}}(f),
	\label{eq:GW_total}
	\end{equation}
	where, $\Omega_{\mathrm{col}}$ arise from the collisions of the bubbles, $\Omega_{\mathrm{sw}}$ arise from the sound waves in the thermal plasma and $\Omega_{\mathrm{turb}}$ arise from magneto-hydrodynamic turbulances. We have used \texttt{BubbleProfiler} \cite{Athron2019BubbleProfiler} to determine the spectrum of GW.
	
\begin{figure}[H]
		\centering
		\includegraphics[width=0.7\textwidth]{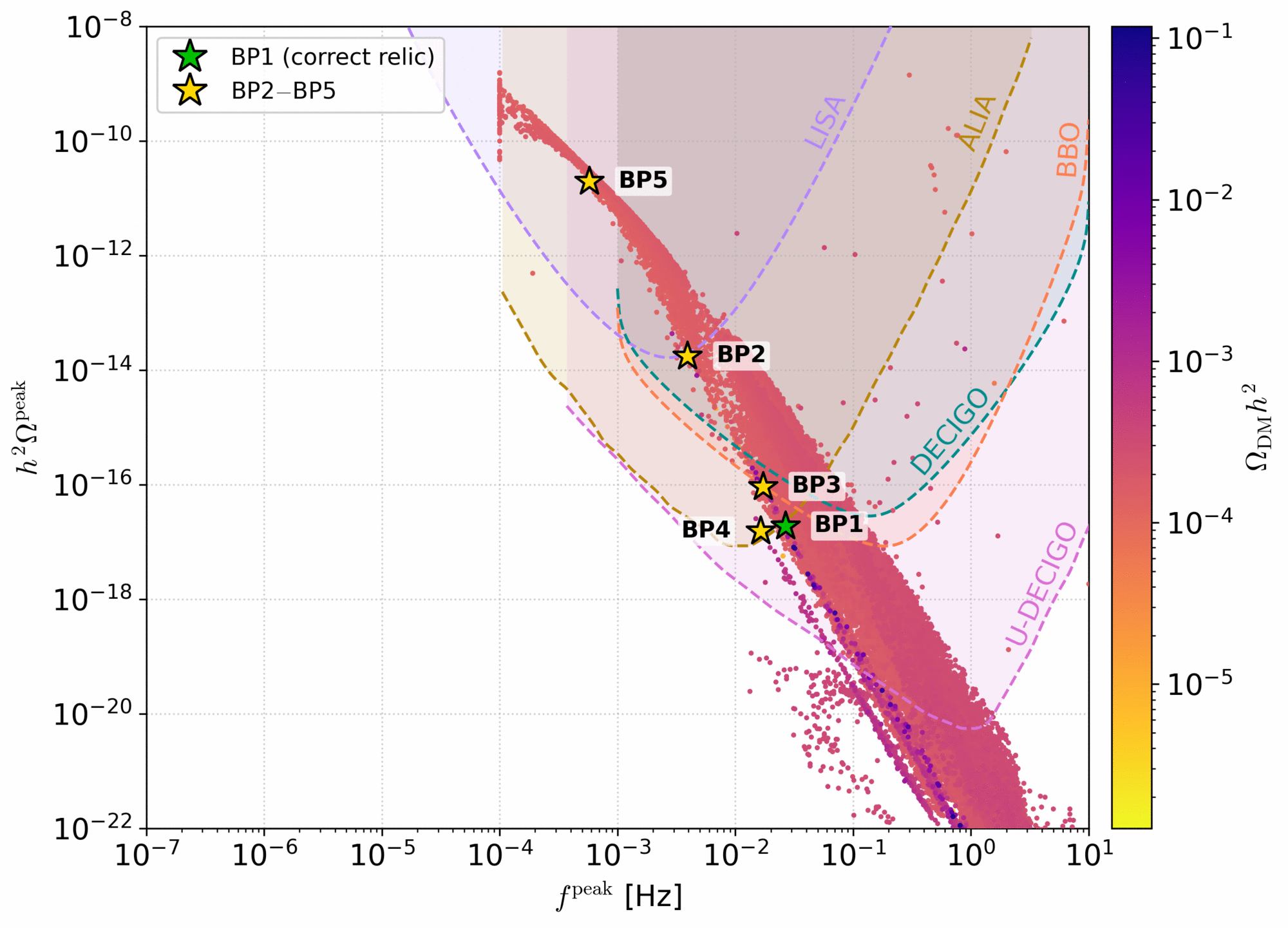}
		\caption{Peak amplitude $h^2\Omega_{\rm GW}^{\rm peak}$ versus peak frequency $f^{\rm peak}$ of the gravitational-wave spectrum for all points with a strong first-order phase transition that complete the transition and are not over-abundant ($\Omega_{H^0}h^2\leq0.121$). The spectra are computed with \texttt{PhaseTracer}~\cite{PhaseTracer2} with a bubble-wall velocity $v_w=0.9$. The colour shows the relic density $\Omega_{H^0}h^2$. The dashed lines are the power-law-integrated sensitivity curves~\cite{Thrane:2013oya,Schmitz:2020syl} of LISA, ALIA, DECIGO, BBO and U-DECIGO, and the shaded regions above them are accessible to the respective detector. The green star marks the benchmark point with the correct relic density (BP1), and the yellow stars the benchmark points BP2-BP5.}
		\label{GW-peaks}
	\end{figure}

	For every points with a strong first order phase transition that successfully completes the transition we have computed the full gravitational wave spectrum and extract its peak, i.e, the frequency $f^{\rm peak}$ at which the spectrum is maximum and the corresponding amplitude $h^2\Omega_{\rm GW}^{\rm peak}$.The over-abundant points are discarded and the parameter space defined in \autoref{tab:fopt_ranges} give rise to the GW peaks as shown in \autoref{GW-peaks}. The power-law-integrated sensitivity curves of the planned space-based interferometers LISA~\cite{LISA:2017pwj}, ALIA~\cite{Crowder:2005nr}, DECIGO~\cite{Seto:2001qf}, BBO~\cite{Crowder:2005nr} and U-DECIGO~\cite{Kudoh:2005as} are also shown. A signal whose peak lies inside the shaded regions would be observed by the corresponding detector. The colour of the points shows the relic density of $H^0$. Almost all the points that produce an observable signal are strongly under abundant with $\Omega_{H^0}h^2\sim10^{-4}$-$10^{-3}$, i.e., $H^0$ makes up only a small fraction of the dark matter. This is the same tension already seen in the global fit, a strong phase transition requires large couplings between the inert and the SM Higgs doublet, which at the same time make the annihilation of $H^0$ in the early Universe very efficient. In our scan, only points in which $H^0$ makes up less than about $0.5\%$ of the dark matter reach a signal-to-noise (SNR) ratio above ten at LISA. Points with a larger relic abundance, including those with the correct relic density, generate signals that are several orders of magnitude weaker and fall in the frequency range of DECIGO, BBO and U-DECIGO.    
	
	\begin{table}[htbp]
		\centering
		\small
		\renewcommand{\arraystretch}{1.18}
		\setlength{\tabcolsep}{4.5pt}
		\begin{tabular}{lccccc}
			\toprule
			& BP1 & BP2 & BP3 & BP4 & BP5 \\
			\midrule
			$m_{H^0}$ [GeV]                 & 59.65  & 60.60  & 60.52  & 195.58 & 629.87 \\
			$m_{A^0}$ [GeV]                 & 415.63 & 431.64 & 423.85 & 584.64 & 829.70 \\
			$m_{H^\pm}$ [GeV]               & 408.44 & 434.59 & 419.47 & 196.16 & 834.29 \\
			$\lambda_2$                     & 0.185  & 1.057  & 0.689  & 0.368  & 0.765 \\
			$\lambda_L$                     & $-7.5\times10^{-4}$ & $-1.4\times10^{-3}$ & $-6.5\times10^{-3}$ & $-0.018$ & 0.631 \\
			\midrule
			$\Omega_{H^0}h^2$               & 0.118  & 0.0179 & 0.0011 & $9.1\times10^{-4}$ & $1.3\times10^{-4}$ \\
			\midrule
			$T_C$ [GeV]                     & 93.37  & 83.15  & 89.71  & 100.10 & 55.26 \\
			$T_N$ [GeV]                     & 79.06  & 54.41  & 72.16  & 89.19  & 32.03 \\
			$v_N/T_N$                       & 2.88   & 4.40   & 3.21   & 2.46   & 7.45 \\
			$\alpha$                        & 0.035  & 0.141  & 0.048  & 0.020  & 0.980 \\
			$\beta/H_n$                     & 1129   & 239    & 790    & 1851   & 183 \\
			\bottomrule
		\end{tabular}
		\caption{Benchmark points: masses of the inert scalars $H^0$, $A^0$ and $H^\pm$, the quartic couplings $\lambda_2$ and $\lambda_L$, the relic density, and the parameters of the phase transition: critical temperature $T_C$, nucleation temperature $T_N$, order parameter $v_N/T_N$ at nucleation, transition strength $\alpha$ and inverse duration $\beta/H_n$.}
		\label{tab:BP}
	\end{table}
	
\begin{figure}[H]
		\centering
		\includegraphics[width=0.7\textwidth]{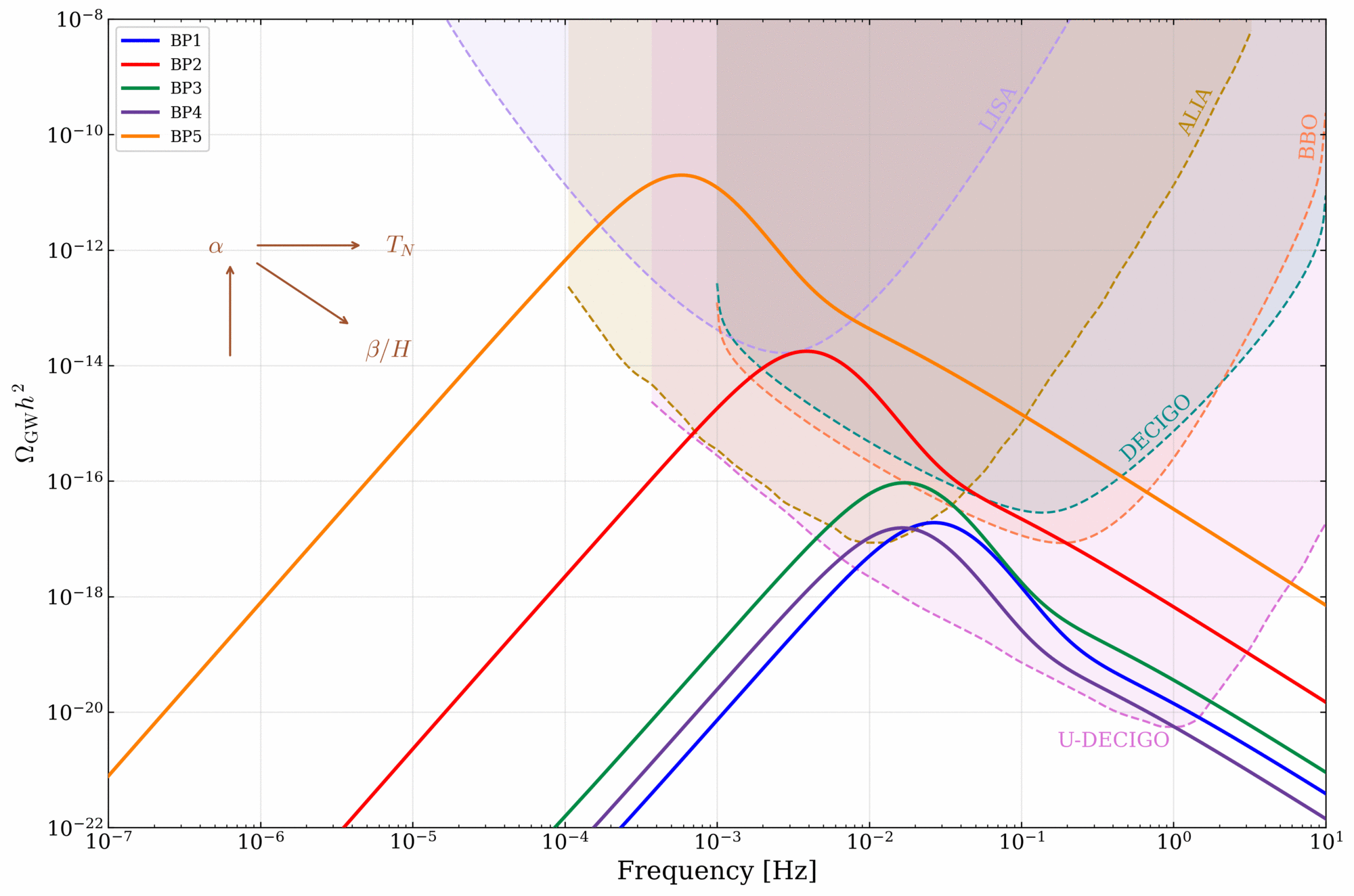}
		\caption{Gravitational-wave spectra $\Omega_{\rm GW}h^2(f)$ of the benchmark points BP1-BP5, computed using \texttt{PhaseTracer} with $v_w=0.9$, together with the power-law-integrated sensitivity curves of LISA, ALIA, DECIGO, BBO and U-DECIGO (dashed lines, shaded regions above them accessible). The arrows indicate how the peak of the spectrum moves when the transition strength $\alpha$, the nucleation temperature $T_N$ or the inverse duration $\beta/H$ increases. The parameters of the benchmark points are given in \autoref{tab:BP}.}
		\label{GW-spectra}
	\end{figure}

	To illustrate different regions of the parameter space we have selected five benchmark points, marked by star in \autoref{GW-peaks} and also detailed  in \autoref{tab:BP}. The GW signal strength of these benchmark points are presented  in \autoref{GW-spectra}. Here, BP1 has the correct relic density (shown with green star in \autoref{GW-peaks}) $\Omega_{H^0}h^2=0.118$, so that $H^0$ makes up $98\%$ of the dark matter. BP2 has $\Omega_{H^0}h^2=0.018$, so $H^0$ accounts for about $15\%$ of the dark matter. BP3 had $\Omega_{H^0}h^2=0.0011$, corresponding to about $1\%$ of the dark matter. BP4 is one of the point with a critical temperature above $100$ GeV and BP5 is the point with loudest signal-to-noise ratio at LISA as can be seen from \autoref{GW-spectra}.

	For the first three benchmark points $H^0$ sits just below the Higgs resonance region. At the resonance annihilation gets more prominent with a tiny portal coupling $|\lambda_L|\simeq 10^{-2}$, and the observed relic density is achieved for BP1, but as we increase $|\lambda_L|$ a little more, it becomes under abundant as can be seen in BP2 and BP3. The phase transition on the other hand is driven by the heavier inert states $A^0$ and $H^\pm$. That is why, BP1 can produce observed correct relic density and strong FOPT but with weaker signal strength as can be seen from \autoref{GW-spectra}. All three BPs have a small inert self coupling, as expected for a strong FOPT. BP4 has the critical temperature around $100$ GeV and its DM mass is around $195$ GeV which is above the SM Higgs mass, with a very small relic abundance, $\Omega_{H^0}h^2\simeq9.1\times10^{-4}$. BP5 has the most strong transition and thus reaches out to the most sensitive band of LISA, but with a very small relic abundance, $\Omega_{H^0}h^2\simeq1.3\times10^{-4}$. The schematic arrows in the \autoref{GW-spectra} indicates how the peaks move when the transition parameters change. A larger $\alpha$ moves it upwards, since more energy is released into the plasma, and a higher $T_N$ moves it to higher frequencies. Finally, a large $\beta/H_n$, i.e, a faster transition moves the point  towards higher frequency with lower amplitudes.
	
	So, IDM can accommodate both a strong electroweak phase transition and the observed dark matter abundance. But, such transitions release very little energy and get completed fast. Such signals are only sensitive to the next generation detectors such as DECIGO \cite{Seto:2001qf} and BBO \cite{Crowder:2005nr}. On the other hand, a sensitivity of LISA \cite{LISA:2017pwj}, requires strongly supercooled transitions with $\alpha \sim 1$, which is only possible when $H^0$ contributes as a very sub-dominant component of the total dark matter of the Universe.
	
	The recent LZ nuclear-recoil event at $E_R\simeq248$~keV \cite{LZ:2026axp} can be interpreted in the IDM as endothermic inelastic scattering $H^0N\to A^0N$, which requires a splitting $\delta=m_{A^0}-m_{H^0}$ of a few hundred of keV, with a best fit of $\delta\simeq369$~keV at $m_{H^0}\simeq1080$~GeV~\cite{Wang:2026ytg}. Our main scan contains no point with such a small splitting (the smallest is $\delta\simeq0.73$~MeV), and we therefore performed a dedicated scan with $\delta=200$-$700$~keV, $m_{H^0}=500$-$1500$~GeV and $m_{H^\pm}-m_{H^0}=0.5$-$10$~GeV, subject to the same theoretical and experimental constraints as before. Points with the observed relic abundance that satisfy all direct- and indirect-detection limits are found throughout this mass range. At $m_{H^0}\simeq1050$~GeV they require $m_{H^\pm}-m_{H^0}\simeq8.5$~GeV, in good agreement with ~\cite{Wang:2026ytg}. However, none of these points exhibits a strong first-order phase transition. This is a direct consequence of the couplings required by the keV-scale splitting, $|\lambda_5|\sim10^{-5}$ and $|\lambda_{3,4}|\lesssim1$, which are far from the large portal couplings needed for a strong phase transition.

	\section{Conclusion and Discussions}\label{concl}
	
	Various minimal models with inert multiplet studied dark matter and first order phase transitions viz. inert singlet and inert triplet, where there is only one Higgs portal coupling. It is observed that with direct detection bound of LUX-ZEPLIN many of such models are ruled out \cite{Bandyopadhyay:2021ipw, Bandyopadhyay:2025jlg}. This is due to the fact that FOPT requires large portal coupling, whereas direct detection of DM demands it be very small. In contrast, the inert doublet model has three portal couplings which can provide us possibility of strong FOPT by making a few of the couplings large while keeping the effective dark matter-Higgs portal coupling $\lambda_L=(\lambda_3 +\lambda_4 +2\lambda_5)$ to be very small and allowed by the LUX-ZEPLIN \cite{LZ:2025DM}. There are some studies earlier on IDM that did not consider all the collider or the direct detection bounds properly \cite{Benincasa:2022elt,Blinov:2015vma}. Apart from these it is also important that we should consider the recent Higgs to di-photon from ATLAS \cite{ATLAS:2022tnm} and other constraints from the LHC and LEP-II \cite{Lundstrom:2008ai} searches.

	In this article we consider if the inert doublet model can give us a dark matter candidate and a strong first order electroweak phase transition at the same time surviving all theoritical and experimental constraints. For this purpose we scanned a large part of the parameter space and took every point through the same steps of calculations. We first put theoretical bounds of stability, perturbative unitarity and experimental constraints from electroweak precision data, LEP-II searches and Higgs to di-photon signal. With the allowed parameter space, we then investigated the thermal history with \texttt{PhaseTracer}, and computed the dark matter properties with \texttt{micrOMEGAs}, recast the LHC run-2 searches with \texttt{SModelS} and \texttt{CheckMATE}. Finally, a combined analysis is performed considering  these observables in a global $\chi^2$ fit. The remaining parameter space within $68\%$ and $95\%$ CL was then considered for the search of points with a strong transition and for those points we computed the gravitational wave background that they would leave behind. The results are summarise below. 
	
	Roughly $7\%$ of our scan has a strong FOPT and they are not scattered randomly. The strong FOPT points have a large dark matter-Higgs portal coupling, i.e, large $\lambda_L$ and $\lambda_3$ along with sizeable negative $\lambda_4$ and $\lambda_5$. They also exhibit small self coupling $\lambda_2\lesssim3.7$, because a large $\lambda_2$ increases the thermal masses of the inert scalars and screens their effect on the barrier. The strong FOPT region reaches up to $m_{H^0}\simeq2.5$~TeV, with the strongest transitions around $0.7$-$1.3$~TeV. Beyond this point the inert scalars are Boltzmann suppressed at the time of transition and decouple from the Higgs potential.

	The large Higgs portal couplings which help achieving strong FOPT, also enhances the dark matter ($H^0$) annihilation to SM particles in the early Universe, which results in small $\Omega_{H^0}h^2\sim 10^{-3}$ compared to the observed value. To consider this, we have treated $H^0$ as a possible sub-dominant dark matter component. The LZ limit constrains the effective dark matter-Higgs portal coupling within $-1\lesssim\lambda_L\lesssim2.5$. The LZ bound is strongest where $H^0$ makes up much of the dark matter. So, keeping only points with atleast $1\%$ of the dark matter shows how sensitive the bound is to this choice. Indirect detection also become less significant, with H.E.S.S. excluding  only a handful of points and FermiLAT none. However, below the Higgs resonance region we can still find points with correct dark matter relic with a tiny $\lambda_L\lesssim10^{-2}$, while $A^0$ and $H^\pm$ of about $400$~GeV drive the strong FOPT as shown in BP1 of \autoref{tab:BP}.

	Amongst the collider bounds, one of the important constraint comes from the Higgs to invisible decay width, which restricts the $|\lambda_L|\lesssim10^{-2}$ for $m_{H^0} <m_h/2$. The next crucial constraint comes from the Higgs to di-photon decay rate measured at the ATLAS \cite{ATLAS:2022tnm}, which is sensitive to the charged scalar loop and hence restricts $\lambda_3$. The $1 \sigma$ measurement certainly rules out many parameter points consistent with the DM relic and strong FOPT, so we have considered the $2 \sigma$ limit. Finally, the electroweak precision parameters constraint the mass splitting further which are more effective below TeV DM mass scale.
	
	The detailed analysis is summarised in \autoref{tab:lhc:summary} with the most relevant LHC run-2 searches that can affect the inert doublet scenario. Firstly, the light compressed region with $m_{H^0}\simeq50$-$90$~GeV, probed by soft leptons\cite{ATLAS:2019lng}, tri-lepton \cite{ATLAS:2021moa} and mono-jet \cite{ATLAS:2021kxv, CMS:2021snz} searches. Secondly, the region with nearly degenerate mass spectra which predicts long-lived charged Higgs which can provide displaced charged pion or disappearing charged tracks via $H^\pm\to H^0\pi^\pm$ decay. This phenomenology  is  already studied at the LHC and muon collider  for various compress spectrums \cite{Bandyopadhyay:2024plc,Bandyopadhyay:2023joz,Bandyopadhyay:2020otm,Jangid:2020qgo,Robin:2026suu,Chun:2009mh,Franceschini:2008pz, Bandyopadhyay:2010wp, Sen:2021fha}.
	
	Combining all these theoretical and experimental constraints we perform a global $\chi^2$ fit for the allowed parameter space, we have presented them in 2D-correlated planes of the portal and self couplings with  68\% C.L. and 95\% C.L.,and we found out most of the scanned space describes the data equally well and the disfavoured regions appear only at the edges, most notably at large $\lambda_L$. The best fit of all points lies at $m_{H^0}\simeq2.95$~TeV without a strong FOPT, and the best strong-FOPT point lies around $m_{H^0}\simeq2.44$~TeV, with $\lambda_3\simeq16.3$ with an sub-dominant DM that covers only $0.6\%$ of the total observed DM relic. The two minima differ by only $\Delta\chi^2_{\rm min}=0.055$, all point best fit lies within 68\% C.L.\ region of the strong-FOPT fit making the departure under control. Within the 68\% C.L.\ region of the strong-FOPT fit we find $0\lesssim\lambda_2\lesssim3.7$, $-4.1\lesssim\lambda_5\lesssim-1.1$, $-1.1\lesssim\lambda_L\lesssim2.7$ and $4.3\lesssim\lambda_S\lesssim16.5$, while $\lambda_3$ and $\lambda_4$ split into two branches: a heavy one with large $\lambda_3$ and negative $\lambda_4$, which holds most of the points, and a light one with $\lambda_3\simeq0$ and positive $\lambda_4$.
	
	Eventually, we select some benchmark points with detectable signal strength of the gravitational wave spectra by the future interferometer. The peaks of the GW spectra from the strong FOPT form a narrow band in the frequency-amplitude plane. Slow strong transitions with small $\beta/H_n$ and large $\alpha$, produce the loud low-frequency end. Only the top of this band is within the reach of LISA \cite{LISA:2017pwj}. Only BP5, with $m_{H^0}\simeq630$~GeV, a nucleation temperature of only $32$~GeV and $\alpha\simeq0.98$, reaches a signal-to-noise ratio of about $70$ at LISA, but only $0.1\%$ of the total dark matter density.  But, transitions compatible with a sizeable relic abundance, such as BP1 with  correct DM-relic, are weaker and faster. Their signals, with $h^2\Omega_{\rm GW}^{\rm peak}\sim10^{-17}$-$10^{-14}$, would need DECIGO or BBO like future detectors. The heavy region favoured by the global fit, with transitions just above $v_c/T_c\simeq1$, is far below the reach of any planned detector. Thus, GW can probe the parameter space with strongly supercooled transitions with a very sub-dominant dark matter. 
	
	Finally, we investigate the most recent LZ high recoil event with a nuclear recoil of about $248$ keV which has been interpreted as inelastic scattering $H^0N\to A^0N$~\cite{Wang:2026ytg}, especially the question if this can have a strong FOPT. In our dedicated scan in this compressed parameter region we find our best fit  as $m_{A^0}-m_{H^0}\sim 369$~keV at $m_{H^0}\simeq1080$~GeV and $m_{H^\pm}-m_{H^0}\simeq8.5$~GeV. Though, this point satisfy all the theoretical and experimental constraints considered in the best fit, it fails to provide a strong FOPT.  This attributes to the small portal coupling $|\lambda_5|\sim10^{-5}$, and the GeV-scale charged-scalar splitting keeps $|\lambda_{3,4}|\lesssim1$. Thus, LZ high recoil interpretation and a strong electroweak phase transition are mutually exclusive.

	We also want to comment on the approximations of our analysis.  The phase transition is computed from the one-loop effective potential with thermal resummation, a perturbative treatment of the phase transition, which can carry uncertainties especially for strong transition and large couplings. A non-perturbative study of the most interesting points would be valuable \cite{Andersen:2017ika}. For heavy $H^0$, with $m_{H^0}\gtrsim25\,T_N$, freeze-out ($T_f\simeq m_{H^0}/25$) occurs before the electroweak transition, when the inert states are still degenerate, so the zero-temperature calculation of the relic abundance is accurate only up to factors of order one. Since these points are under-abundant by two to three orders of magnitude, this does not affect our conclusions much.

	The IDM with a strong electroweak phase transition is far from ruled out. It can be tested on several fronts in the coming years. Next-generation direct-detection experiments will be more sensitive to the DM-Higgs coupling, especially where $H^0$ makes up a significant percentage of the dark matter. Space-based interferometers will explore the strongly supercooled part of the parameter space, LISA the loudest signals and DECIGO and BBO the weaker transitions that come with a sizeable relic abundance. And a future high-energy hadron collider could finally produce the heavy inert scalars that are out of reach today. Taken together, these probes give a realistic chance of finding out whether the inert doublet is behind both the dark matter and a strong electroweak phase transition in the early Universe.

	\section{Acknowledgements}
	DG thanks MoE, Government of India for PhD funding. PB and DG thank Snehashis Parashar for useful discussions during the project. PB and DG also thank Phoenix 2025.

	\bibliography{ref_IDM}
	
\end{document}